\documentclass[11pt,a4paper]{article}
\usepackage{jheppub}
\usepackage{tikz}
\usepackage{float}
\usepackage{amsfonts}
\usepackage{amsmath}
\usepackage{xcolor}

\newcommand{\AdS}{\text{AdS}}
\newcommand{\Sphere}{\mathrm{S}}
\newcommand{\Torus}{\mathrm{T}}
\newcommand{\AdSST}{\ensuremath{\AdS_3\times \Sphere^3\times \Torus^4}}
\newcommand{\CFT}{\ensuremath{\text{CFT}_2}}

\newcommand{\alg}[1]{\mathfrak{#1}}
\newcommand{\algPSU}{\alg{psu}}
\tikzset{
 shortcut/.style={line width=0.7pt,blue!75!black},
 longcut/.style={line width=3pt},
 longleft/.style={longcut,red!70!black},
 longright/.style={longcut,green!45!black},
 glueline/.style={line width=0.7pt,gray,densely dotted},
 edge/.style={line width=1pt,blue!75!black,dashed},
 edgeleft/.style={edge,red!70!black},
 edgeright/.style={edge,green!45!black},
 hidden/.style={circle,draw=gray,fill=white,inner sep=1.2pt}
}

\title{The AdS$_3$ Mixed-Flux Quantum Spectral Curve}

\author[a]{Andrea Cavaglià,}
\author[b]{Simon Ekhammar,}
\author[b]{Nikolay Gromov,}
\author[a]{Nicolò Primi,}
\author[d]{Bogdan Stefański, jr.}
\author[d]{and Charles Thull}
\affiliation[a]{Dipartimento di Fisica, Università di Torino and INFN, Sezione di Torino,\\ Via Pietro Giuria 1, I-10125 Torino, Italy}
\affiliation[b]{Department of Mathematics, King's College London, Strand, London WC2R 2LS, UK}
\affiliation[d]{Centre for Mathematics Innovation, City St George's, University of London,\\ Northampton Square, London EC1V 0HB, UK}

\abstract{We propose the Quantum Spectral Curve for free strings on \AdSST{} with a mixture of Ramond--Ramond (R-R) and Neveu--Schwarz--Neveu--Schwarz (NS-NS) flux. The mixed flux changes significantly the analytic properties of the QSC. The Q-function cuts now extend to infinity, and the left- and right-copies are glued with a spectral parameter shift proportional to the NS-NS level $k$. We argue that the resulting equations are compatible only if $k$ is an integer, so that the QSC knows about the quantisation of the flux. We solve the QSC numerically from small to large R-R coupling $h$. For $h\to0$ we find energies of the Wess--Zumino--Witten model together with their leading corrections in $h$. At large $h$ our results agree with string field theory, and we conjecture the coefficients of several further orders of the expansion. At the point of pure NS-NS flux we compute these coefficients independently from the solution at small $h$, and they agree.}

\begin{document}
\maketitle
\flushbottom
\section{Introduction}

Given a consistent string theory background, computing its free-string spectrum is an important outstanding question. In certain Anti-de Sitter (\AdS{}) spacetimes with Ramond--Ramond (R-R) flux, integrability has been successfully used to determine the energies of low-lying non-protected string states at any value of the radius~\cite{QSC,QSCfull,ABJM,ABJMfull}. The background \AdSST{} is distinguished among these spacetimes, because it can be supported by R-R charges, by Neveu--Schwarz--Neveu--Schwarz (NS-NS) charges, or by a mixture of them. It has long been believed to be integrable in all these cases. The worldsheet theory is classically integrable~\cite{BSZ,CZ}, and the S-matrix of the gauge-fixed Green--Schwarz action satisfies the Yang--Baxter equation at any value of the radius~\cite{BOSS,BOSST,Hoare:2013ida,Lloyd}.

These backgrounds are specified by their quantised charges and by the values of $20$ moduli~\cite{LM,OSS,AU}. For free strings with no winding or momentum on T$^4$ the dependence on the moduli is simple. As shown in~\cite{OSS}, only four of them change the energies, and they do so through a single coupling $h$. The spectrum then depends on $h$, which is continuous, and on the NS-NS flux $k$, which is an integer. 
In a background with only NS-NS charges, $h$ is a  function of the R-R moduli~\cite{OSS}. Its exact form is not known, but it is proportional to the moduli at large radius and vanishes when they do. At $h=0$ the worldsheet theory is a Wess--Zumino--Witten (WZW) model, and its spectrum is known~\cite{MO}.
Once we turn on $h$, there is R-R flux even though there are no R-R charges~\cite{OSS}, and the standard methods of two-dimensional conformal field theory are difficult to apply because of the usual complications with R-R vertex operators. How does the energy of a string state then depend on $h$ and $k$? This is the question which we address in this paper.

Integrability can in principle answer this question for any $h$ and $k$. However, since the theory contains massless modes, wrapping effects are much less suppressed than in higher-dimensional models~\cite{Abbott:2015pps} and as a result one cannot use the Asymptotic Bethe Ansatz (ABA) reliably. Instead, for pure R-R flux we proposed a Quantum Spectral Curve (QSC)~\cite{CGST,EV}, which incorporates all wrapping effects. As in AdS$_5$~\cite{QSC,QSCfull} and AdS$_4$~\cite{ABJM,ABJMfull}, it describes the spectrum through a small number of $Q$-functions with simple analytic properties. At large volume it reproduces the Bethe equations, including the massless excitations, and fixes the dressing factors~\cite{EGS}.\footnote{In the R-R case, the dressing factor for two massless excitations which was proposed in~\cite{FS1} and used in the TBA of~\cite{FS2} contains a factor which the analytic properties of the QSC do not allow~\cite{EGS}. The necessity to remove this factor was later also observed in \cite{CPPST1} from the perspective of reducing the TBA to the QSC. For mixed flux, the dressing factors were found with the S-matrix bootstrap~\cite{ORS,FPS1,FPS2,FPS3}, and the QSC provides an independent way to test them.} It has been solved numerically with high precision~\cite{CEGR,EGST}, and was recently derived from the Thermodynamic Bethe Ansatz (TBA)~\cite{CPPST1,CPPST2}. For mixed flux the QSC has so far been missing.

In this paper we propose the mixed-flux QSC. The symmetry of the theory does not depend on the flux, and the algebraic relations between the Q-functions are therefore the same as in the R-R case. The flux enters only through the significantly more complicated analytic properties~\cite{ORS}. The QSC consists of two halves, one for each factor of the symmetry algebra $\algPSU(1,1|2)^2$ of the dual \CFT{}. In the R-R QSC the functions of both halves have the same cut $[-2h,2h]$ in the plane of the spectral parameter $u$, and the two halves are glued along it. With mixed flux the cuts extend to infinity, in opposite directions for the two halves, and behind the cut of one half we find the other one only after a shift of $u$ by $\frac{ik}2$~\cite{ORS}. Naively, there is then no common cut along which we could glue them. In section~\ref{sec:QSC} we explain how to overcome this initial difficulty, see \eqref{eq:gluing0}.

In our QSC, $k$ enters as a parameter, which could in principle take any real value. We argue that our equations are compatible only if $k$ is an integer, and we find evidence for this numerically, see \eqref{eq:floor}. The QSC thus knows about the quantisation of the NS-NS flux, without us having to put it in. 

We test our proposal at both ends of the range of $h$. For $h\to0$ we recover the WZW energy of the simplest P-state analytically, although nothing in the curve refers to this model. For large $h$ our results agree with string field theory~\cite{ACNZ}, and we conjecture the coefficients of several further orders of the expansion. At the point of pure NS-NS flux we compute these coefficients independently from the solution at small $h$, and they agree. Between the two limits we solve the curve numerically, and figure~\ref{fig:deltah} shows how the energy of a string state goes from one to the other.

This paper is organised as follows. In section~\ref{sec:QSC} we present the mixed-flux QSC. In section~\ref{sec:solving} we explain how to solve it numerically, and in section~\ref{sec:weakstrong} we follow the energies from small to large $h$ and compare them with string field theory. In section~\ref{sec:WZW} we sketch the solution for the simplest P-state at small $h$ and propose an identification of the P-states with WZW multiplets. We conclude in section~\ref{sec:conclusions}. The appendices contain the more technical derivations and the details of the numerical method.

\section{The mixed-flux quantum spectral curve}\label{sec:QSC}
In this section we propose the mixed-flux \AdSST{} Quantum Spectral Curve. We first introduce the kinematic variables \(x(u)\) and \(\dot x(u)\) associated with the two types of massive excitations and discuss their analytic structure, which motivates our choice of branch cuts for the Q-functions. We then present the Q-system and formulate the analyticity and gluing conditions for the two wings.

\subsection{Dispersion relations and Zhukovsky variables}
The integrable S-matrix for the mixed-flux \AdSST{} theory is well known~\cite{Hoare:2013ida,Lloyd}. The vacuum-preserving part of the symmetry algebra is $\algPSU(1|1)^4$, which admits Beisert-type central extensions~\cite{Beisert,BOSST} that determine the S-matrix up to four independent dressing
phases, whose crossing relations are also known~\cite{Lloyd}. This S-matrix describes the string at large volume, and its kinematics will tell us how the NS-NS flux enters the curve. 

{ The worldsheet theory contains two types of massive excitations, one for each \(\mathfrak{psu}(1,1|2)\) factor of the symmetry algebra, and we use a dot to denote the second type. We parametrise their energy and momentum in terms of the Zhukovsky variables \(x^\pm\) and \(\dot x^\pm\), respectively. For the undotted excitations we have
\[
e^{ip}=\frac{x^+}{x^-},\qquad
E=-ih\left(x^+-\frac1{x^+}-x^-+\frac1{x^-}\right),
\]
and similarly for the dotted ones with \(x^\pm\) replaced by \(\dot x^\pm\).

In the pure R-R theory the two types of excitations obey the same dispersion relation. In particular, both sets of Zhukovsky variables satisfy the same shortening condition
\[
h\left(x^++\frac1{x^+}-x^--\frac1{x^-}\right)=i,
\]
which gives \(E^2=1+16h^2\sin^2\tfrac p2\). Introducing the rapidity \(u\), we can solve the shortening conditions by
\[
x^\pm=x(u\pm\tfrac i2),\qquad
\dot x^\pm=\dot x(u\pm\tfrac i2),
\]
where, for pure R-R flux, the two Zhukovsky maps $x$ and $\dot x$ coincide and are defined by
\[
u=h\left(x+\frac1x\right)=h\left(\dot x + \frac{ 1}{\dot{x}} \right).
\]
The Zhukovsky map has two sheets, related by \(x\to1/x\), with square-root branch points at \(u=\pm2h\). For physical kinematics we choose the branch with \(|x|>1\), which has a single short cut \([-2h,2h]\). 
The main object of the pure R-R QSC, the \(\mathbf P\)-functions, have a single short cut on their defining sheet, with the same branch points as these Zhukovsky variables~\cite{CGST,EV}. The nature of these branch points is however quite different: While \(x(u)\) has quadratic branch points, the \(\mathbf P\)-functions generically have branch points of infinite order~\cite{CGST,CEGR}.

Turning on \(k\) units of NS-NS flux lifts the degeneracy between the dispersion relations of the two massive excitations. The central charge which takes the values \(+1\) and \(-1\) in the pure R-R theory acquires a momentum-dependent contribution \(\frac{k}{2\pi}p\)~\cite{HST,Lloyd}, giving
\[
E^2=\left(1\pm\frac{k}{2\pi}p\right)^2
+16h^2\sin^2\frac p2,
\]
where the upper sign corresponds to the undotted excitations. The shortening conditions now read}
\begin{equation}\label{eq:shortening}
 h\Big(x^++\frac1{x^+}-x^--\frac1{x^-}\Big)=i\Big(1+\frac{k}{2\pi}p\Big) ,\qquad\qquad
 h\Big(\dot x^++\frac1{\dot x^+}-\dot x^--\frac1{\dot x^-}\Big)=i\Big(1-\frac{k}{2\pi}p\Big) .
\end{equation}
As $ip=\log x^+-\log x^-$ and $ip=\log(-\dot x^+)-\log(-\dot x^-)$, both conditions are solved by $x^\pm=x(u\pm\tfrac i2)$ and $\dot x^\pm=\dot x(u\pm\tfrac i2)$ if we define~\cite{ORS}\footnote{Our conventions are related to those of~\cite{ORS} by $h_{\rm there}=2h$, $u_{\rm there}=u/h$ and $s_{\rm there}=\xi$, with $\xi$ defined in \eqref{eq:branchpoints}. The L and R excitations there are our undotted and dotted ones. For the R excitations~\cite{ORS} uses $\log x_{\rm R}$ instead of $\log(-\dot x)$, which shifts $u$ by $\pm\tfrac{ik}2$.}
\begin{equation}\label{eq:zhukovsky}
 u=h\Big(x+\frac1x\Big)-\frac{k}{2\pi}\log x ,\qquad\qquad
 u=h\Big(\dot x+\frac1{\dot x}\Big)+\frac{k}{2\pi}\log(-\dot x) .
\end{equation}
The two functions are related by $\dot x(u)=-x(-u)$, and coincide at $k=0$. For $k\neq0$ the energy is not periodic in $p$. Real $u$ gives $0<p<2\pi$ for the undotted and $-2\pi<p<0$ for the dotted excitations, and other momenta are reached on other sheets~\cite{ORS}.

Let us now describe the analytic structure of $x(u)$ and $\dot x(u)$. The
branch points of $x(u)$ are the zeros of $du/dx$. They lie at $x=\xi$ and
$x=-1/\xi$, with
\begin{equation}\label{eq:branchpoints}
 \xi-\frac1\xi=\frac{k}{2\pi h},\qquad \xi>1. 
\end{equation}
In the rapidity $u$ plane,  $x = \xi$ is mapped to $u=B$, with
\begin{equation}\label{eq:Bdef}
 B\equiv h\Big(\xi+\frac1\xi\Big)-\frac{k}{2\pi}\log\xi ,
\end{equation}
and $x = -1/\xi$ to $u=-B\mp\tfrac{ik}2$, where 
the sign  depends on the branch of $\log(-1/\xi)$. Furthermore, due to the multi-valuedness of the logarithm, other branch points will appear on the second sheet, at positions shifted in steps of $ i k$: this structure is described in detail below. 
The branch points at finite $u$ are all of square-root type, while $u=\infty$ is a branch point of infinite order because of the logarithm. A cut therefore has to connect $u=B$ to infinity. 

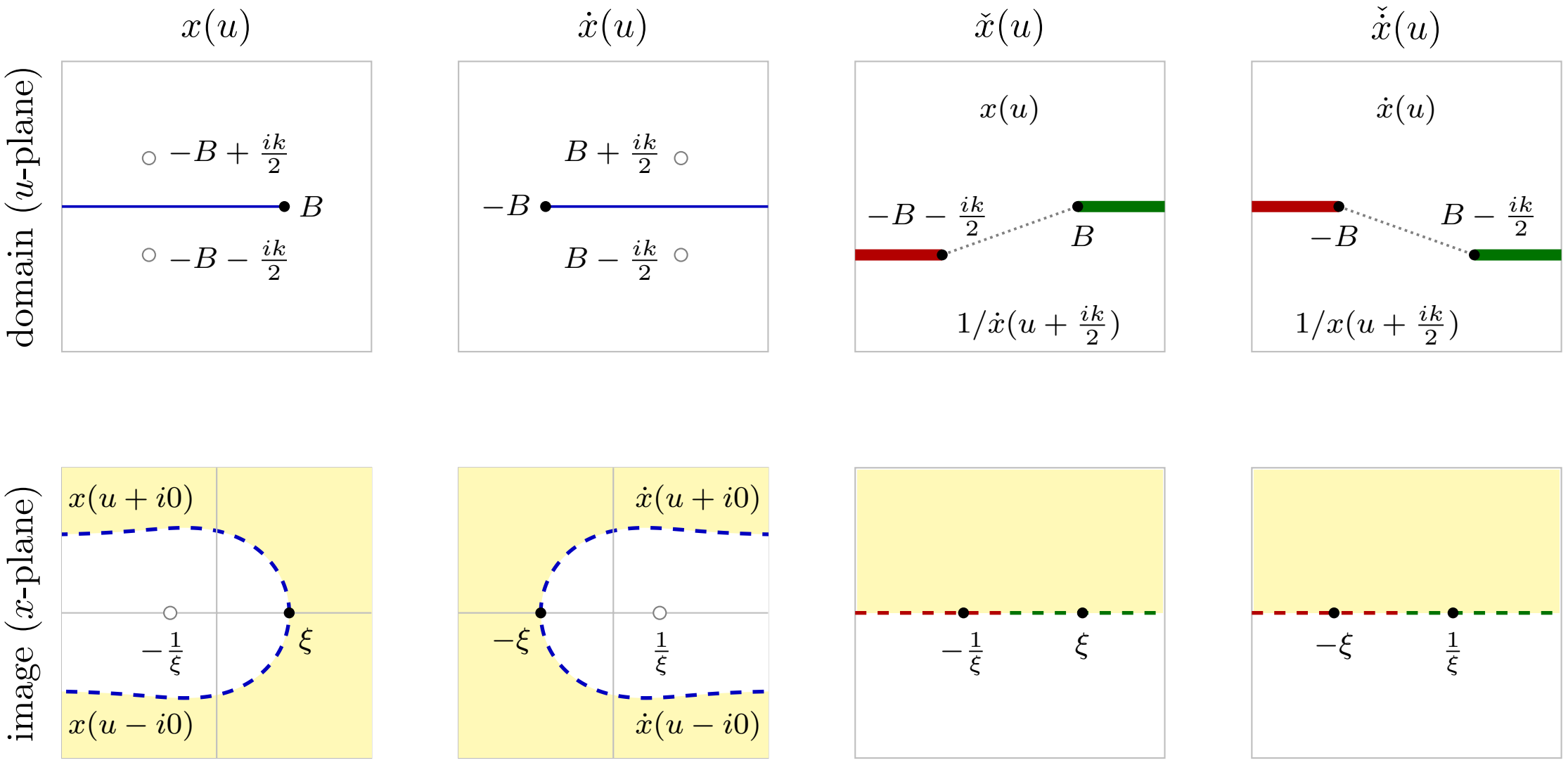
\begin{figure}[t]
\centering
\begin{tikzpicture}[scale=0.91]
\newcommand{\pan}[1]{\draw[gray!50] (-1.6,-1.5) rectangle (1.6,1.5); \node at (0,1.85) {\small #1};}
\newcommand{\fat}[2]{\draw[glueline] (-.7,#1)--(.7,#2); \draw[longleft] (-1.6,#1)--(-.7,#1); \draw[longright] (.7,#2)--(1.6,#2); \fill (-.7,#1) circle (1.6pt) (.7,#2) circle (1.6pt);}
\newcommand{\rr}{(0.45*\t*pi/180/(2*sin(\t))+sqrt((0.45*\t*pi/180/(2*sin(\t)))^2+1))}
\node[rotate=90] at (-2.0,0) {\small domain ($u$-plane)}; \node[rotate=90] at (-2.0,-4.2) {\small image ($x$-plane)};
\begin{scope} \pan{$x(u)$}
  \draw[shortcut] (-1.6,0)--(.7,0); \fill (.7,0) circle (1.6pt); \node[hidden] at (-.7,.5) {}; \node[hidden] at (-.7,-.5) {};
 \node[right] at (.7,0) {\scriptsize $B$}; \node[right] at (-.65,.55) {\scriptsize $-B+\frac{ik}2$}; \node[right] at (-.65,-.55) {\scriptsize $-B-\frac{ik}2$}; \end{scope}
\begin{scope}[xshift=4.1cm] \pan{$\dot x(u)$}
  \draw[shortcut] (-.7,0)--(1.6,0); \fill (-.7,0) circle (1.6pt); \node[hidden] at (.7,.5) {}; \node[hidden] at (.7,-.5) {};
 \node[left] at (-.7,0) {\scriptsize $-B$}; \node[left] at (.65,.55) {\scriptsize $B+\frac{ik}2$}; \node[left] at (.65,-.55) {\scriptsize $B-\frac{ik}2$}; \end{scope}
\begin{scope}[xshift=8.2cm] \pan{$\check x(u)$}
  \fat{-.5}{0} \node[above] at (-.85,-.45) {\scriptsize $-B-\frac{ik}2$}; \node[below] at (.75,-.05) {\scriptsize $B$}; \node at (0,1) {\scriptsize $x(u)$}; \node at (.3,-1.22) {\scriptsize $1/\dot x(u+\frac{ik}2)$}; \end{scope}
\begin{scope}[xshift=12.3cm] \pan{$\check{\dot x}(u)$}
  \fat{0}{-.5} \node[below] at (-.75,-.05) {\scriptsize $-B$}; \node[above] at (.85,-.45) {\scriptsize $B-\frac{ik}2$}; \node at (0,1) {\scriptsize $\dot x(u)$}; \node at (-.3,-1.22) {\scriptsize $1/x(u+\frac{ik}2)$}; \end{scope}
\begin{scope}[yshift=-4.2cm]
 \begin{scope} \pan{}
  \begin{scope} \clip (-1.6,-1.5) rectangle (1.6,1.5); \fill[yellow!35] (-1.6,-1.5) rectangle (1.6,1.5);
   \filldraw[edge,fill=white] plot[domain=172:1,samples=80,variable=\t] ({.6*\rr*cos(\t)},{.6*\rr*sin(\t)}) -- plot[domain=1:172,samples=80,variable=\t] ({.6*\rr*cos(\t)},{-.6*\rr*sin(\t)}); \end{scope}
  \draw[gray!50] (-1.6,0)--(1.6,0) (0,-1.5)--(0,1.5); \fill (.75,0) circle (1.6pt); \node[hidden] at (-.48,0) {}; \node[below right] at (.7,0) {\scriptsize $\xi$}; \node[below] at (-.55,-.05) {\scriptsize $-\frac1\xi$}; \node at (-.88,1.17) {\scriptsize $x(u+i0)$}; \node at (-.88,-1.17) {\scriptsize $x(u-i0)$}; \end{scope}
 \begin{scope}[xshift=4.1cm] \pan{}
  \begin{scope} \clip (-1.6,-1.5) rectangle (1.6,1.5); \fill[yellow!35] (-1.6,-1.5) rectangle (1.6,1.5);
   \filldraw[edge,fill=white] plot[domain=172:1,samples=80,variable=\t] ({-.6*\rr*cos(\t)},{.6*\rr*sin(\t)}) -- plot[domain=1:172,samples=80,variable=\t] ({-.6*\rr*cos(\t)},{-.6*\rr*sin(\t)}); \end{scope}
  \draw[gray!50] (-1.6,0)--(1.6,0) (0,-1.5)--(0,1.5); \fill (-.75,0) circle (1.6pt); \node[hidden] at (.48,0) {}; \node[below left] at (-.7,0) {\scriptsize $-\xi$}; \node[below] at (.5,-.05) {\scriptsize $\frac1\xi$}; \node at (.88,1.17) {\scriptsize $\dot x(u+i0)$}; \node at (.88,-1.17) {\scriptsize $\dot x(u-i0)$}; \end{scope}
 \begin{scope}[xshift=8.2cm] \pan{}
  \fill[yellow!35] (-1.58,0) rectangle (1.58,1.48); \draw[edgeleft] (-1.6,0)--(0,0); \draw[edgeright] (0,0)--(1.6,0); \fill (-.48,0) circle (1.6pt) (.75,0) circle (1.6pt); \node[below] at (-.48,-.05) {\scriptsize $-\frac1\xi$}; \node[below] at (.75,-.05) {\scriptsize $\xi$}; \end{scope}
 \begin{scope}[xshift=12.3cm] \pan{}
  \fill[yellow!35] (-1.58,0) rectangle (1.58,1.48); \draw[edgeleft] (-1.6,0)--(0,0); \draw[edgeright] (0,0)--(1.6,0); \fill (-.75,0) circle (1.6pt) (.48,0) circle (1.6pt); \node[below] at (-.75,-.05) {\scriptsize $-\xi$}; \node[below] at (.48,-.05) {\scriptsize $\frac1\xi$}; \end{scope}
\end{scope}
\end{tikzpicture}
\caption{The functions $x$, $\dot x$ with short cuts and $\check x$,
$\check{\dot x}$ with long cuts, defined in \eqref{eq:xcheck}, for $k>0$
(schematic). Top: the first sheet of
each function, with its cuts as solid lines. Bottom: its image (yellow), with
the boundary dashed. For $x$ and $\dot x$ the boundary, the L and R scallion of~\cite{ORS}, is given by the values at $u\pm i0$ on the two sides of the cut. The open circles are branch points on
the sheet behind the cut (depending on the way we continue past them, there may be further branch points, see figure \ref{fig:xtilde}). For $\check x$ and $\check{\dot x}$ the image is the
upper half-plane, bounded by the real axis. The dotted line joins the two
branch points and is not a cut. We call it a ``gluing line'', since this is where we will impose the gluing conditions of the two wings of the QSC.}
\label{fig:xcuts}
\end{figure}

\paragraph{The ``physical'' section. }
To define \emph{physical kinematics}, we want real $u$ to describe excitations with real momentum and positive energy. Then $x^-$ must be the complex conjugate of $x^+$, so that $x(\bar u)=\overline{x(u)}$, and $x(u)$ has to be real wherever there is no cut on the real axis. By \eqref{eq:zhukovsky} real positive $x$ gives $u\ge B$, while for real negative $x$ the rapidity $u$ is not real. The analogue of the short cut $[-2h,2h]$ in the R-R theory is therefore the half-line $(-\infty,B]$. We will refer to this as \emph{short cut} to signal the role it plays. For $k\to0$ the discontinuity at $u<-2h$ vanishes, and we recover the short cut of the pure R-R theory.
From now on, $x(u)$
denotes the function with this cut and with $x(u)\simeq u/h$ at large $u$.
The points $-B\mp\tfrac{ik}2$ are not on this sheet, but on the sheet
behind the cut. In the same way, $\dot x(u)=-x(-u)$ has the
short cut $[-B,\infty)$, see figure~\ref{fig:xcuts}.
In the figures we take $B>0$, which holds for $h\gtrsim 0.053\,k$ and includes
the pure R-R limit $k\to0$.

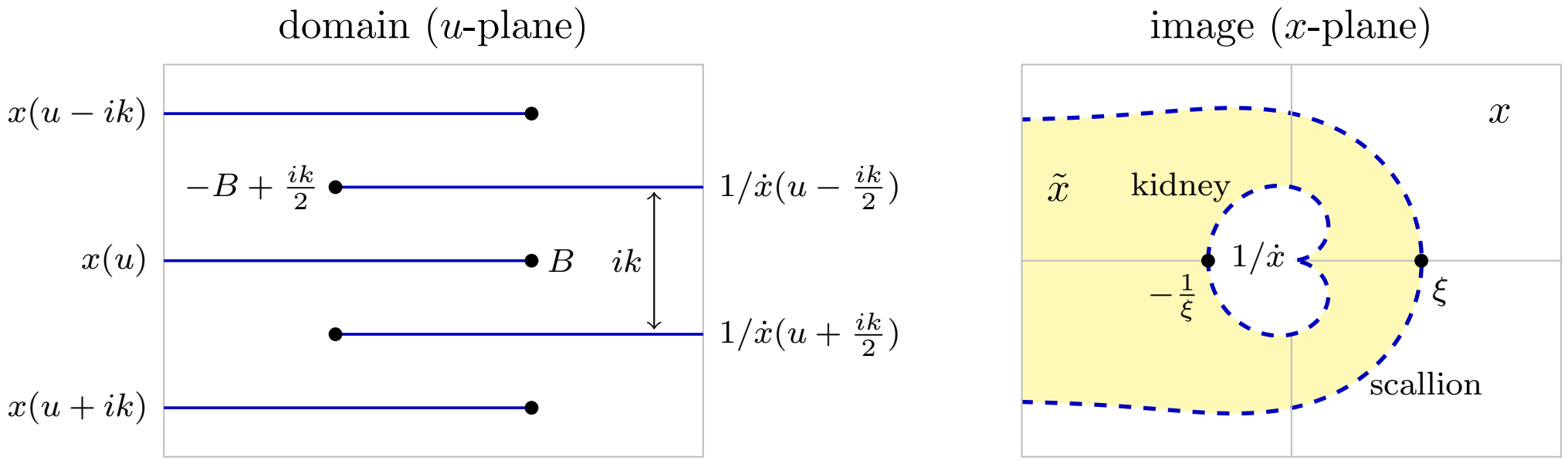
\begin{figure}[t]
\centering
\begin{tikzpicture}[scale=1.05]
\newcommand{\rr}{(0.45*\t*pi/180/(2*sin(\t))+sqrt((0.45*\t*pi/180/(2*sin(\t)))^2+1))}
\begin{scope}
 \draw[gray!50] (-2.2,-1.6) rectangle (2.2,1.6); \node at (0,1.9) {\small domain ($u$-plane)};
 \foreach \y in {-1.2,0,1.2} {\draw[shortcut] (-2.2,\y)--(.8,\y); \fill (.8,\y) circle (1.6pt);}
 \foreach \y in {-.6,.6} {\draw[shortcut] (-.8,\y)--(2.2,\y); \fill (-.8,\y) circle (1.6pt);}
 \node[right] at (.8,0) {\scriptsize $B$}; \node[left] at (-.8,.6) {\scriptsize $-B+\frac{ik}2$};
 \draw[<->] (1.8,-.56)--(1.8,.56) node[midway,left=-1pt] {\scriptsize $ik$};
 \node[left] at (-2.2,1.2) {\scriptsize $x(u-ik)$}; \node[left] at (-2.2,0) {\scriptsize $x(u)$}; \node[left] at (-2.2,-1.2) {\scriptsize $x(u+ik)$};
 \node[right] at (2.2,.6) {\scriptsize $1/\dot x(u-\frac{ik}2)$}; \node[right] at (2.2,-.6) {\scriptsize $1/\dot x(u+\frac{ik}2)$};
\end{scope}
\begin{scope}[xshift=7cm]
 \node at (0,1.9) {\small image ($x$-plane)};
 \begin{scope} \clip (-2.2,-1.6) rectangle (2.2,1.6);
  \filldraw[edge,fill=yellow!35] plot[domain=172:1,samples=80,variable=\t] ({.85*\rr*cos(\t)},{.85*\rr*sin(\t)}) -- plot[domain=1:172,samples=80,variable=\t] ({.85*\rr*cos(\t)},{-.85*\rr*sin(\t)});
  \draw[gray!50] (-2.2,0)--(2.2,0) (0,-1.6)--(0,1.6);
  \filldraw[edge,fill=white] plot[domain=1:179,samples=80,variable=\t] ({-.85*cos(\t)/\rr},{.85*sin(\t)/\rr}) -- plot[domain=179:1,samples=80,variable=\t] ({-.85*cos(\t)/\rr},{-.85*sin(\t)/\rr}) -- cycle;
 \end{scope}
 \draw[gray!50] (-2.2,-1.6) rectangle (2.2,1.6);
 \fill (1.06,0) circle (1.6pt) (-.68,0) circle (1.6pt); \node[below right] at (1.02,0) {\scriptsize $\xi$}; \node[below left] at (-.62,.02) {\scriptsize $-\frac1\xi$};
 \node at (1.7,1.2) {\small $x$}; \node at (-1.9,.6) {\small $\tilde x$}; \node at (-.27,.02) {\scriptsize $1/\dot x$}; \node at (1.1,-1) {\scriptsize scallion}; \node at (-.9,.6) {\scriptsize kidney};
\end{scope}
\end{tikzpicture}
\caption{The sheet $\tilde x(u)$ behind the short cut of $x(u)$, for $k>0$
(schematic). Left: its domain, with the functions reached through each cut
written next to it. Right: its image (yellow), which lies between the images of
$x$ and $1/\dot x$. The outer boundary, the scallion of~\cite{ORS}, comes from the first ladder of cuts, and the inner one, the kidney, from the second.}
\label{fig:xtilde}
\end{figure}

The sheets of $x(u)$ and their cuts were studied in~\cite{ORS}.\footnote{There the $x$-plane is divided by two curves, the scallion through $x=\xi$ and the kidney through $x=-\frac1\xi$. The images of $x$, $\tilde x$ and $1/\dot x$ are the regions outside the scallion, between the two curves, and inside the kidney.}
We denote the sheet behind the short cut of $x(u)$ by $\tilde x(u)$. 
In the
pure R-R theory, $\tilde{x}(u)$ is simply $1/x$. With NS-NS flux this is no longer the case. Instead, $\tilde{x}(u)$ is periodic,
$\tilde x(u+ik)=\tilde x(u)$, and it has two ladders of cuts,
$(-\infty,B]+ikn$ and $[-B,\infty)+ik(n+\tfrac12)$ with $n\in\mathbb Z$.
Crossing a cut of the first ladder leads back to $x(u-ikn)$, and crossing a
cut of the second one leads to the other wing, $1/\dot x(u-ik(n+\tfrac12))$.
The sheet $\tilde x$ thus connects the two wings, see
figure~\ref{fig:xtilde}. Behind the short cut of
$\dot x(u)$ we find the same sheet, up to an inverse and a shift,
$\tilde{\dot x}(u)=1/\tilde x(u+\tfrac{ik}2)$.

\paragraph{The ``mirror'' section. }
If we continue $x(u)$ from the upper half-plane through its short cut, and
then through $\tilde x$ to the other wing, we obtain a function with  two long
cuts on its first sheet, which we denote as $\check x(u)$. Starting from $\dot x(u)$ instead, we obtain
$\check{\dot x}(u)$. Explicitly,
\begin{equation}\label{eq:xcheck}
 \check x(u)=\begin{cases} x(u) ,\! & \mathrm{Im}\,u>0 ,\\[2pt]
  \tilde x(u) ,\! & -\tfrac k2<\mathrm{Im}\,u<0 ,\\[2pt]
  1/\dot x(u+\tfrac{ik}2) ,\! & \mathrm{Im}\,u<-\tfrac k2 ,\end{cases}
 \quad
 \check{\dot x}(u)=\begin{cases} \dot x(u) ,\! & \mathrm{Im}\,u>0 ,\\[2pt]
  \tilde{\dot x}(u) ,\! & -\tfrac k2<\mathrm{Im}\,u<0 ,\\[2pt]
  1/x(u+\tfrac{ik}2) ,\! & \mathrm{Im}\,u<-\tfrac k2 .\end{cases}
\end{equation}
The long cuts of
$\check x$ are $[B,\infty)$ and $(-\infty,-B]-\tfrac{ik}2$, and those of
$\check{\dot x}$ are $(-\infty,-B]$ and $[B,\infty)-\tfrac{ik}2$.
Equivalently, $\check x$ and $\check{\dot x}$ are the solutions of
\eqref{eq:zhukovsky} with positive imaginary part, where the logarithms take
their principal values.

The main lesson for what follows is that with NS-NS flux the two wings are still connected through the cut, but with a shift of $u$ by $\frac{ik}2$, and through an intermediate sheet with period $ik$.

\subsection{The Q-system}

The Q-system is the algebraic part of the QSC. Its form is fixed by the symmetry algebra, which for \AdSST{} is $\algPSU(1,1|2)^2$ and does not depend on the flux. As for pure R-R flux~\cite{CGST,EV}, there are therefore two $\algPSU(1,1|2)$ Q-systems, one for each wing. We denote the Q-functions of the undotted wing by $Q_{A|I}$, where \(A\) and \(I\) are multi-indices with entries in \(\{1,2\}\), and those of the dotted wing by $Q_{\dot A|\dot I}$.

On the undotted wing we write
\begin{equation}\label{eq:PQdef}
 \mathbf{P}_a=Q_{a|\emptyset} ,\qquad
 \mathbf{P}^a=\epsilon^{ab}Q_{b|12} ,\qquad
 \mathbf{Q}_i=Q_{\emptyset|i} ,\qquad
 \mathbf{Q}^i=\epsilon^{ij}Q_{12|j} ,
\end{equation}
with $\epsilon^{12}=1$, and normalise $Q_{\emptyset|\emptyset}=Q_{12|12}=1$. The QQ-relations then give
\begin{equation}\label{eq:QQ}
\begin{gathered}
 Q_{a|i}^+-Q_{a|i}^-=\mathbf{P}_a\mathbf{Q}_i ,\qquad
 \mathbf{Q}_i=\mathbf{P}^a Q_{a|i}^\pm ,\qquad
 \mathbf{P}_a=\mathbf{Q}^i Q_{a|i}^\pm ,\\
 \mathbf{P}_a\mathbf{P}^a=0 ,\qquad
 \mathbf{Q}_i\mathbf{Q}^i=0 ,\qquad
 \det Q_{a|i}=1 ,
\end{gathered}
\end{equation}
where $f^\pm\equiv f(u\pm\tfrac i2)$. The same relations hold on the dotted
wing, with dotted indices.

 The functions with upper and lower
indices are not independent. On the one hand 
$$
\mathbf{P}^a = \epsilon^{ab} Q_{b|12}, \;\;\; \mathbf{Q}^i = \epsilon^{ij} Q_{12|j}.
$$
Moreover, as a consequence of $\mathbf{P}_a\mathbf{P}^a=0$, in this low-rank case they are
also related by a single function $r(u)$~\cite{CGST,EGS},
\begin{equation}\label{eq:rdef}
 \mathbf{P}_a=r\,\epsilon_{ab}\mathbf{P}^b ,\qquad
 \mathbf{P}^a=-\frac1r\,\epsilon^{ab}\mathbf{P}_b ,\qquad
 \mathbf{Q}^i=r\,\epsilon^{ij}\mathbf{Q}_j ,\qquad
 \mathbf{Q}_i=-\frac1r\,\epsilon_{ij}\mathbf{Q}^j ,
\end{equation}
with $\epsilon_{12}=1$. By~\eqref{eq:QQ} the same function $r(u)$ appears in the relations for $\mathbf{P}$ and for $\mathbf{Q}$. On the dotted wing the same
relations hold with another function $\dot r(u)$. We determine $r$ and $\dot r$
in section~\ref{sec:analytic}.

At large $u$ we require power-like asymptotics for the Q-functions in both wings:
\begin{equation}\label{eq:asymptotics}
 \mathbf{P}_a\simeq A_a\,(hx)^{M_a} ,\quad
 \mathbf{Q}_i\simeq B_i\,(hx)^{\hat M_i} ,\quad
 \mathbf{P}_{\dot a}\simeq A_{\dot a}\,(-h\dot x)^{M_{\dot a}} ,\quad
 \mathbf{Q}_{\dot i}\simeq B_{\dot i}\,(-h\dot x)^{\hat M_{\dot i}} .
\end{equation}
At leading order $hx\simeq u$ and $h\dot x\simeq u$. For pure R-R flux one can use $u$ in these expansions. With NS-NS flux we use $x$, because the corrections are then powers of $1/x$, while in $u$ they also contain logarithms. The sign in $-h\dot x$ ensures that its powers have no cut on the sheet of $\dot x(u)$ in figure~\ref{fig:xcuts}. We take the powers to be the same as for pure R-R flux~\cite{EGST},
\begin{equation}\label{eq:powers}
\begin{aligned}
 M_a&=\tfrac12\{-J+K-2,\,J-K\}-\tfrac{\hat B}2 , & \hat M_i&=\tfrac12\{\Delta-S,\,-\Delta+S-2\}+\tfrac{\hat B}2 ,\\
 M_{\dot a}&=\tfrac12\{-J-K,\,J+K-2\}-\tfrac{\check B}2 , & \hat M_{\dot i}&=\tfrac12\{\Delta+S-2,\,-\Delta-S\}+\tfrac{\check B}2 .
\end{aligned}
\end{equation}
Here $\Delta$ is the dimension, $S$ the spin, and $J$ and $K$ are the angular
momenta on $\mathrm{S}^3$.\footnote{We use the conventions of~\cite{EGST}. The
states studied there have pure R-R flux, $K=0$ and $\Delta=J+S+\gamma$, where
$\gamma\to0$ for $h\to0$. The signs of $S$ and $K$ are opposite to those
in~\cite{EGS}.} The integers $\hat B$ and $\check B$ are the
differences between the numbers of the two types of auxiliary Bethe roots, for
the undotted and the dotted wing respectively~\cite{CGST,EGS}.

The charges also fix products of the leading coefficients. We write
$\mathbf{P}^a\simeq A^a(hx)^{-M_a-1}$ and
$\mathbf{Q}^i\simeq B^i(hx)^{-\hat M_i-1}$, and similarly with $-h\dot x$ on
the dotted wing. Then \eqref{eq:QQ} gives
\begin{equation}\label{eq:AABB}
\begin{aligned}
 (J-K+1)A_1A^1&=(\Delta-S+1)B_1B^1=\tfrac i4(\Delta-S-J+K)(\Delta-S+J-K+2) ,\\
 (J+K-1)A_{\dot1}A^{\dot1}&=(\Delta+S-1)B_{\dot1}B^{\dot1}=-\tfrac i4(\Delta+S-J-K)(\Delta+S+J+K-2) ,
\end{aligned}
\end{equation}
together with $A_2A^2=-A_1A^1$ and $B_2B^2=-B_1B^1$ on both wings. From
\eqref{eq:rdef} and \eqref{eq:powers} we also find
\begin{equation}\label{eq:rasym}
 r\simeq\frac{A_1}{A^2}\,(hx)^{-\hat B} ,\qquad\qquad
 \dot r\simeq\frac{A_{\dot 1}}{A^{\dot 2}}\,(-h\dot x)^{-\check B} .
\end{equation}

\subsection{Analytic properties}\label{sec:analytic}

To complete the QSC, the Q-system of the previous section must be supplemented by suitable analyticity conditions on its Q-functions. We first prescribe the branch cuts of the $\mathbf{P}$- and $\mathbf{Q}$-functions and glue the two wings by analytic continuation through these cuts. These gluing conditions constitute the central part of our proposal. We then discuss some of their consequences and close the section with a summary.

\begin{figure}[H]
\centering
\begin{tikzpicture}[>=stealth,
  axis/.style={->,gray!70},
  cut/.style={shortcut},
  bp/.style={circle,fill=black,inner sep=1.1pt}]
 \begin{scope}
  \draw[axis] (-2.8,0)--(2.9,0);
  \draw[axis] (0,-1.7)--(0,1.8);
  \draw[cut] (-2.8,0)--(1.1,0);
  \node[bp] at (1.1,0) {};
  \node[below=3pt] at (1.1,0) {$B$};
  \node at (-1.7,1.3) {$\mathbf{P}_a(u)$};
  \draw (2.45,1.75)--(2.45,1.4)--(2.8,1.4);
  \node at (2.65,1.6) {$u$};
 \end{scope}
 \begin{scope}[xshift=7.2cm]
  \draw[axis] (-2.8,0)--(2.9,0);
  \draw[axis] (0,-1.7)--(0,1.8);
  \draw[cut] (-1.1,0)--(2.75,0);
  \node[bp] at (-1.1,0) {};
  \node[below=3pt] at (-1.1,0) {$-B$};
  \node at (-1.7,1.3) {$\mathbf{P}_{\dot a}(u)$};
  \draw (2.45,1.75)--(2.45,1.4)--(2.8,1.4);
  \node at (2.65,1.6) {$u$};
 \end{scope}
\end{tikzpicture}
\caption{The cuts of $\mathbf{P}_a$ and $\mathbf{P}_{\dot a}$ on the defining sheet for $k>0$. Each function has a single branch point, at $u=B$ and $u=-B$ respectively, and a single cut from it to infinity. The value of $B$ is given in \eqref{eq:Bdef}.}
\label{fig:Pcuts}
\end{figure}
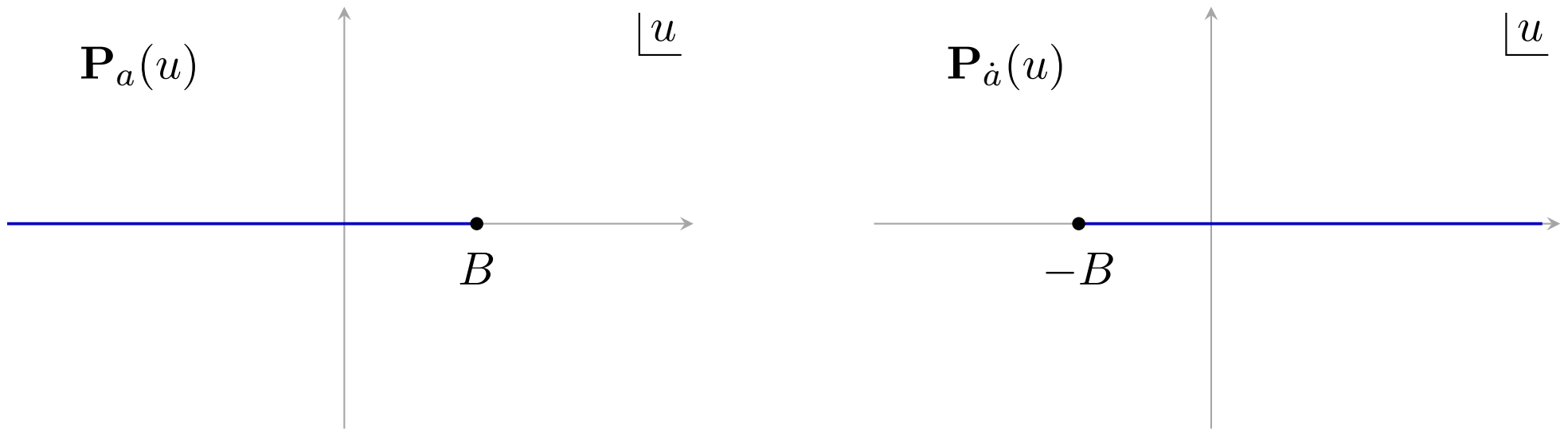

\paragraph{The $\mathbf{P}$-functions.}
We propose that $\mathbf{P}_a$ and $\mathbf{P}_{\dot a}$ have the same cuts as
$x(u)$ and $\dot x(u)$, as shown in figure~\ref{fig:Pcuts}. We call the sheet where they have
only this short cut the defining sheet, and require that they have no other singularities there. We take $\mathbf{P}^a$ and $\mathbf{P}^{\dot a}$ to have the same analytic structure as their lower-index counterparts.

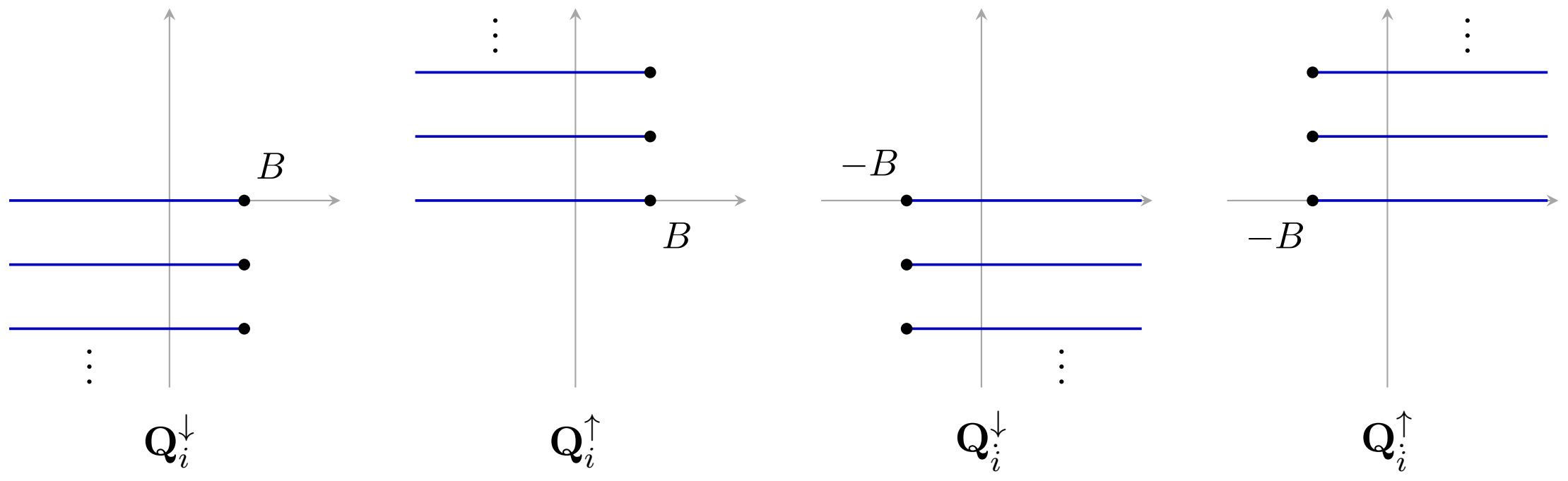
\begin{figure}[H]
\centering
\begin{tikzpicture}[>=stealth,
  axis/.style={->,gray!70},
  cut/.style={shortcut},
  bp/.style={circle,fill=black,inner sep=1.1pt}]
 \begin{scope}[xshift=0cm]
  \draw[axis] (-1.5,0)--(1.6,0);
  \draw[axis] (0,-1.75)--(0,1.8);
  \foreach \n in {0,1,2} {
   \draw[cut] (-1.5,{-0.6*\n})--(0.7,{-0.6*\n});
   \node[bp] at (0.7,{-0.6*\n}) {};}
  \node at (-0.75,-1.45) {$\vdots$};
  \node[above=2pt] at (0.95,0) {\small $B$};
  \node at (0,-2.25) {$\mathbf{Q}_i^{\downarrow}$};
 \end{scope}
 \begin{scope}[xshift=3.8cm]
  \draw[axis] (-1.5,0)--(1.6,0);
  \draw[axis] (0,-1.75)--(0,1.8);
  \foreach \n in {0,1,2} {
   \draw[cut] (-1.5,{0.6*\n})--(0.7,{0.6*\n});
   \node[bp] at (0.7,{0.6*\n}) {};}
  \node at (-0.75,1.65) {$\vdots$};
  \node[below=2pt] at (0.95,0) {\small $B$};
  \node at (0,-2.25) {$\mathbf{Q}_i^{\uparrow}$};
 \end{scope}
 \begin{scope}[xshift=7.6cm]
  \draw[axis] (-1.5,0)--(1.6,0);
  \draw[axis] (0,-1.75)--(0,1.8);
  \foreach \n in {0,1,2} {
   \draw[cut] (-0.7,{-0.6*\n})--(1.5,{-0.6*\n});
   \node[bp] at (-0.7,{-0.6*\n}) {};}
  \node at (0.75,-1.45) {$\vdots$};
  \node[above=2pt] at (-1.05,0) {\small $-B$};
  \node at (0,-2.25) {$\mathbf{Q}_{\dot i}^{\downarrow}$};
 \end{scope}
 \begin{scope}[xshift=11.4cm]
  \draw[axis] (-1.5,0)--(1.6,0);
  \draw[axis] (0,-1.75)--(0,1.8);
  \foreach \n in {0,1,2} {
   \draw[cut] (-0.7,{0.6*\n})--(1.5,{0.6*\n});
   \node[bp] at (-0.7,{0.6*\n}) {};}
  \node at (0.75,1.65) {$\vdots$};
  \node[below=2pt] at (-1.05,0) {\small $-B$};
  \node at (0,-2.25) {$\mathbf{Q}_{\dot i}^{\uparrow}$};
 \end{scope}
\end{tikzpicture}
\caption{The cuts of the $\mathbf{Q}$-functions for $k>0$. The first cut lies on the real axis, and neighbouring cuts are separated by $i$.}
\label{fig:Qcuts}
\end{figure}

\paragraph{The $\mathbf{Q}$-functions.}
Given $\mathbf{P}_a$ and $\mathbf{P}^a$
we find $\mathbf{Q}_i$ by solving
\begin{equation}\label{eq:Qstep}
 Q_{a|i}^-=\big(\delta_a^b-\mathbf{P}_a\mathbf{P}^b\big)\,Q_{b|i}^+ ,
\end{equation}
which follows from \eqref{eq:QQ}, and then applying $\mathbf{Q}_i=\mathbf{P}^aQ_{a|i}^+$. We choose the two solutions $\mathbf{Q}_i$ with the
asymptotics \eqref{eq:asymptotics}. It follows from \eqref{eq:Qstep} that $Q_{a|i}$ have a ladder of cuts from replication of the cut of $\mathbf{P}_a$, and the same holds for $\mathbf{Q}_i$. We then get two versions of the $\mathbf{Q}$-functions. $\mathbf{Q}_i^{\downarrow}$ is analytic in the upper half-plane and has a ladder of cuts in the lower half-plane, while $\mathbf{Q}_i^{\uparrow}$ has the ladder of cuts in the upper half-plane, see figure~\ref{fig:Qcuts}. 

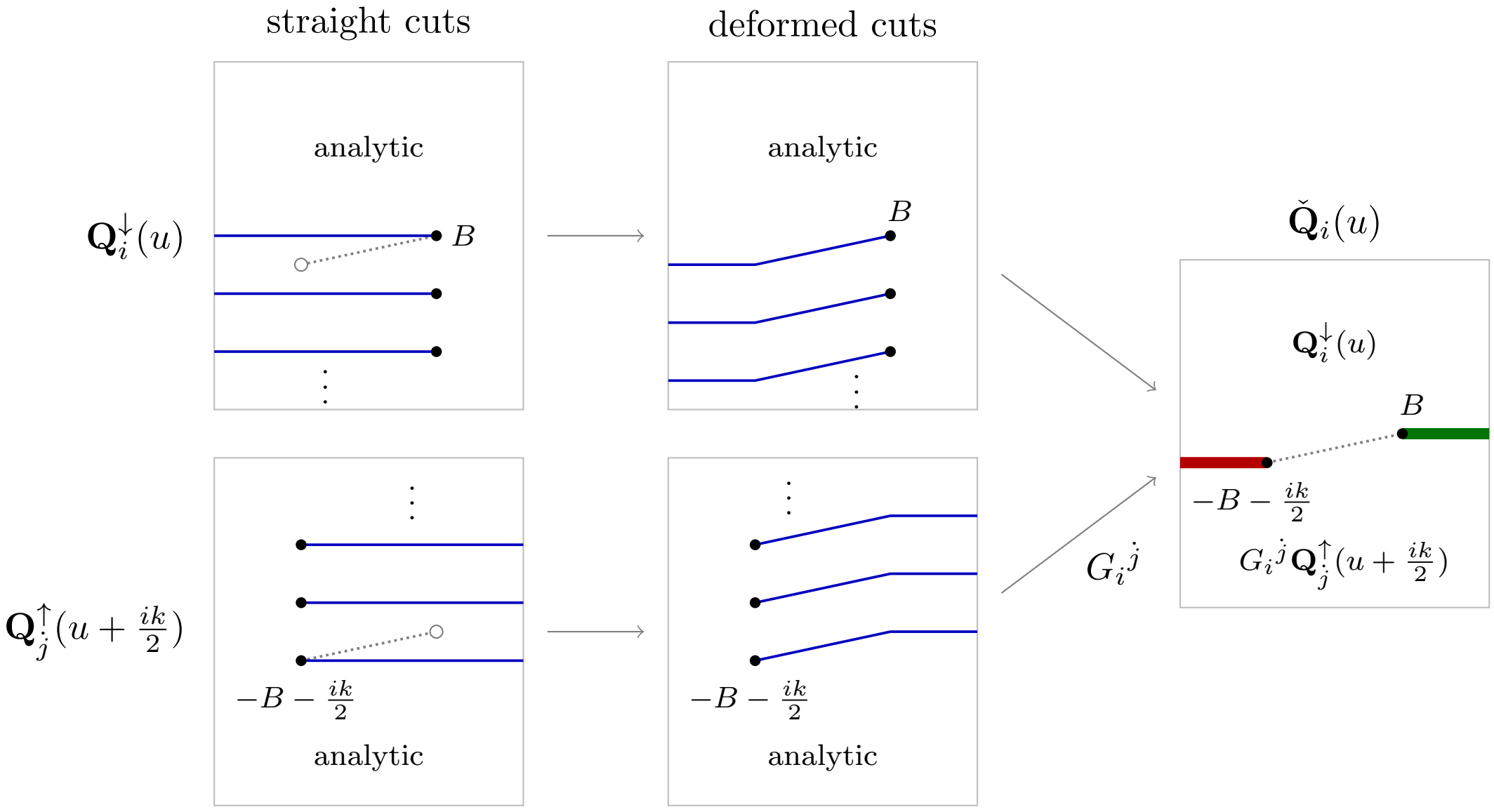
\begin{figure}[t]
\centering
\begin{tikzpicture}[scale=0.91]
\newcommand{\pan}{\draw[gray!50] (-1.6,-1.8) rectangle (1.6,1.8);}
\newcommand{\rungL}[1]{\draw[shortcut] (-1.6,#1)--(.7,#1); \fill (.7,#1) circle (1.6pt);}
\newcommand{\rungR}[1]{\draw[shortcut] (-.7,#1)--(1.6,#1); \fill (-.7,#1) circle (1.6pt);}
\newcommand{\bentL}[1]{\draw[shortcut] (.7,#1)--(-.7,#1-.3)--(-1.6,#1-.3); \fill (.7,#1) circle (1.6pt);}
\newcommand{\bentR}[1]{\draw[shortcut] (-.7,#1-.3)--(.7,#1)--(1.6,#1); \fill (-.7,#1-.3) circle (1.6pt);}
\newcommand{\fat}[2]{\draw[glueline] (-.7,#1)--(.7,#2); \draw[longleft] (-1.6,#1)--(-.7,#1); \draw[longright] (.7,#2)--(1.6,#2); \fill (-.7,#1) circle (1.6pt) (.7,#2) circle (1.6pt);}
\node at (0,2.2) {\small straight cuts}; \node at (4.7,2.2) {\small deformed cuts}; \node at (10,.15) {\small $\check{\mathbf{Q}}_i(u)$};
\node[left] at (-1.75,0) {\small $\mathbf{Q}_i^{\downarrow}(u)$}; \node[left] at (-1.75,-4.1) {\small $\mathbf{Q}_{\dot j}^{\uparrow}(u+\tfrac{ik}2)$};
\foreach \y in {0,-4.1} {\draw[->,gray] (1.85,\y)--(2.85,\y);}
\draw[->,gray] (6.55,-.4)--(8.15,-1.6); \draw[->,gray] (6.55,-3.7)--(8.15,-2.5) node[midway,below right=-2pt,black] {\small $G_i{}^{\dot j}$};
\begin{scope} \pan
 \draw[glueline] (-.7,-.3)--(.7,0); \foreach \n in {0,1,2} {\rungL{-.6*\n}} \node[hidden] at (-.7,-.3) {};
 \node[right] at (.7,0) {\scriptsize $B$}; \node at (0,.9) {\scriptsize analytic}; \node at (-.45,-1.45) {\scriptsize $\vdots$};
\end{scope}
\begin{scope}[xshift=4.7cm] \pan \foreach \n in {0,1,2} {\bentL{-.6*\n}}
 \node[above] at (.8,.0) {\scriptsize $B$}; \node at (0,.9) {\scriptsize analytic}; \node at (.35,-1.5) {\scriptsize $\vdots$};
\end{scope}
\begin{scope}[yshift=-4.1cm] \pan
 \draw[glueline] (-.7,-.3)--(.7,0); \foreach \n in {0,1,2} {\rungR{-.3+.6*\n}} \node[hidden] at (.7,0) {};
 \node[below] at (-.75,-.35) {\scriptsize $-B-\frac{ik}2$}; \node at (0,-1.3) {\scriptsize analytic}; \node at (.45,1.45) {\scriptsize $\vdots$};
\end{scope}
\begin{scope}[xshift=4.7cm,yshift=-4.1cm] \pan \foreach \n in {0,1,2} {\bentR{.6*\n}}
 \node[below] at (-.75,-.35) {\scriptsize $-B-\frac{ik}2$}; \node at (0,-1.3) {\scriptsize analytic}; \node at (-.35,1.5) {\scriptsize $\vdots$};
\end{scope}
\begin{scope}[xshift=10cm,yshift=-2.05cm] \pan
 \fat{-.3}{0} \node[below] at (-.85,-.35) {\scriptsize $-B-\frac{ik}2$}; \node[above] at (.8,.05) {\scriptsize $B$};
 \node at (0,.95) {\scriptsize $\mathbf{Q}_i^{\downarrow}(u)$}; \node at (.1,-1.35) {\scriptsize $G_i{}^{\dot j}\mathbf{Q}_{\dot j}^{\uparrow}(u+\frac{ik}2)$};
\end{scope}
\end{tikzpicture}
\caption{ How the gluing turns two ladders of short cuts into one long cut, drawn for the first condition in \eqref{eq:gluing0} with $k=1$ and
$B>0$. The colours are those of figure~\ref{fig:xcuts}. Left: the two functions which are glued. The open circle is the branch point behind the
first short cut, and the dotted line is the gluing line. Middle: all short cuts of a ladder are deformed in the same way, such that the first cuts of
the two functions both run along the gluing line. Right: the function glued across this line, where only the long cut is left. The
second condition is obtained by exchanging the wings, with the gluing line from $-B$ to $B-\tfrac{ik}2$.}
\label{fig:Qdeform}
\end{figure}

\paragraph{The gluing.}
At this point the two wings are still independent. The central part of our proposal is the condition which connects them. As for pure R-R flux~\cite{CGST,EV}, it relates the solutions of one wing which are analytic in the upper half-plane to those of the other wing which are analytic in the lower half-plane. When analytically continued through the cut, they agree and are the analytic continuation of one another, up to a rotation by a constant matrix:
\begin{equation}\label{eq:gluing0}
 \mathbf{Q}_i^{\downarrow}(u)=G_i{}^{\dot j}\,
 \mathbf{Q}_{\dot j}^{\uparrow}\big(u+\tfrac{ik}2\big) ,\qquad\qquad
 \mathbf{Q}_{\dot i}^{\downarrow}(u)=G_{\dot i}{}^{j}\,
 \mathbf{Q}_{j}^{\uparrow}\big(u+\tfrac{ik}2\big) ,
\end{equation}
with constant ``gluing'' matrices $G$. For $k=0$, these equations hold on the short cut $[-2h,2h]$, with $\mathbf{Q}^{\downarrow}$ evaluated just above the cut and $\mathbf{Q}^{\uparrow}$ just below it. With NS-NS flux the short cuts are infinite, and the shift by $\tfrac{ik}2$ is the one we found for $x$ in \eqref{eq:xcheck}. In the first equation we glue along the top cut of $\mathbf{Q}_i^{\downarrow}$ in figure~\ref{fig:Qcuts}, which is $(-\infty,B]$, and the bottom cut of $\mathbf{Q}_{\dot j}^{\uparrow}$, which the shift moves to $[-B,\infty)-\tfrac{ik}2$. These two cuts however are at different heights. We therefore deform them such that both run along the segment from $-B-\tfrac{ik}2$ to $B$, see figure~\ref{fig:Qdeform}. It is on this line that the first equation holds in the same way as for $k=0$ along the short cut, with $\mathbf{Q}^{\downarrow}$ just above the line and $\mathbf{Q}^{\uparrow}$ just below it. For the second equation the line goes from $-B$ to $B-\tfrac{ik}2$. These are the dotted lines in figure~\ref{fig:xcuts} and we call the gluing lines.

As for pure R-R flux, we will also assume that the matrices $G$ are off-diagonal,
so that $\mathbf{Q}_1^{\downarrow}$ is glued to
$\mathbf{Q}_{\dot 2}^{\uparrow}$ and $\mathbf{Q}_2^{\downarrow}$ to
$\mathbf{Q}_{\dot 1}^{\uparrow}$, and similarly with the wings exchanged. This
is a genuine restriction, since the asymptotics already distinguish the two
solutions. We will also demand $\text{det}(G) = 1$.
\begin{figure}[t]
\centering
\begin{tikzpicture}[scale=0.91]
\newcommand{\pan}[1]{\draw[gray!50] (-2.6,-1.6) rectangle (2.6,1.6); \node at (0,1.95) {\small #1};}
\newcommand{\fat}[2]{\draw[glueline] (-1.1,#1)--(1.1,#2); \draw[longleft] (-2.6,#1)--(-1.1,#1); \draw[longright] (1.1,#2)--(2.6,#2); \fill (-1.1,#1) circle (1.6pt) (1.1,#2) circle (1.6pt);}
\begin{scope} \pan{$k=0$}
 \fat{0}{0} \node[below] at (-1.1,-.05) {\scriptsize $-2h$}; \node[above] at (1.1,.05) {\scriptsize $2h$};
 \node at (0,.95) {\small $\mathbf{Q}_i^{\downarrow}(u)$}; \node at (0,-1.1) {\small $G_i{}^{\dot j}\,\mathbf{Q}_{\dot j}^{\uparrow}(u)$};
\end{scope}
\begin{scope}[xshift=7cm] \pan{$k>0$}
 \fat{-.35}{.25} \node[below] at (-1.45,-.4) {\scriptsize $-B-\frac{ik}2$}; \node[above] at (1.1,.3) {\scriptsize $B$};
 \node at (0,1) {\small $\mathbf{Q}_i^{\downarrow}(u)$}; \node at (.95,-1.1) {\small $G_i{}^{\dot j}\,\mathbf{Q}_{\dot j}^{\uparrow}(u+\tfrac{ik}2)$};
\end{scope}
\end{tikzpicture}
\caption{The first condition in \eqref{eq:gluing0} for pure R-R flux (left) and with NS-NS flux (right, for $B>0$). The two functions agree on the gluing line (dotted). They differ beyond its ends, which gives the two parts of the long cut (red and green).}
\label{fig:gluing}
\end{figure}
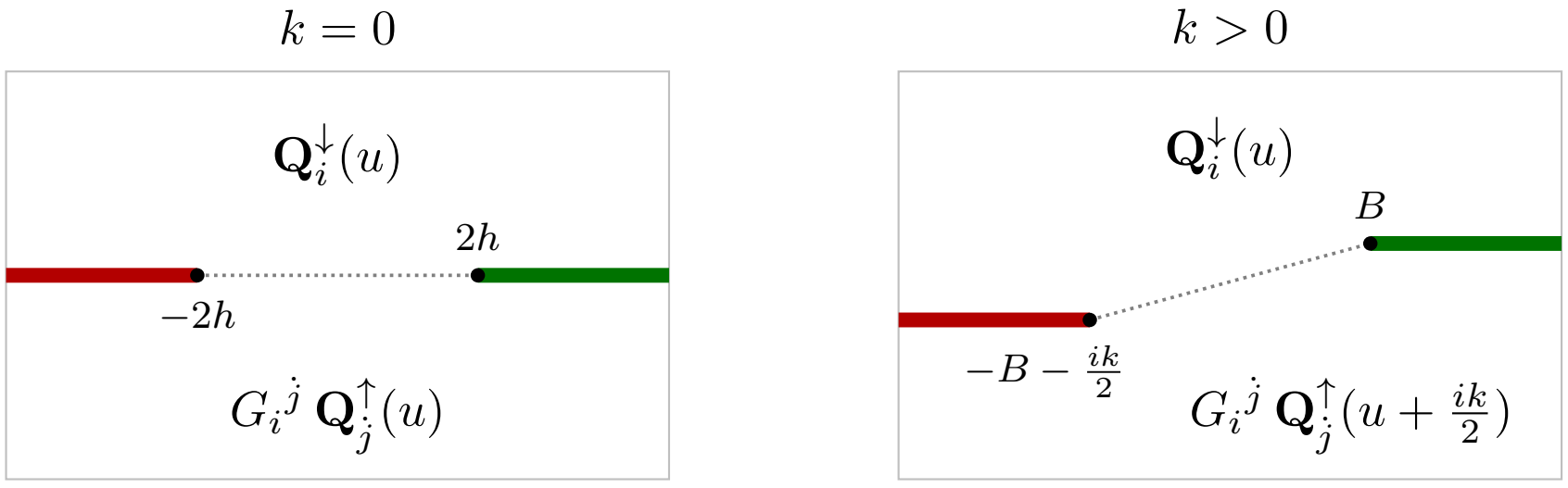

The glued functions have only the long cuts of $\check x$ and $\check{\dot x}$. As in the other examples of the QSC, the $\mathbf{Q}$-functions thus have a sheet with the cuts of the mirror kinematics. To see this, we deform all cuts of a ladder in the same way as the first one, see figure~\ref{fig:Qdeform}. Here we assume that the $\mathbf{P}$-functions, like $x$ and $\dot x$, have no singularities between the straight and the deformed cut. After the deformation $\mathbf{Q}_i^{\downarrow}(u)$ has no cuts above the gluing line, and $\mathbf{Q}_{\dot j}^{\uparrow}(u+\tfrac{ik}2)$ has none below it. On the line itself the two sides of \eqref{eq:gluing0} agree, so that both ladders disappear. The functions
\begin{equation}\label{eq:Qcheck}
 \check{\mathbf{Q}}_i(u)=\begin{cases} \mathbf{Q}_i^{\downarrow}(u) ,\\[2pt]
  G_i{}^{\dot j}\,\mathbf{Q}_{\dot j}^{\uparrow}(u+\tfrac{ik}2) ,\end{cases}
 \qquad
 \check{\mathbf{Q}}_{\dot i}(u)=\begin{cases} \mathbf{Q}_{\dot i}^{\downarrow}(u) ,& \text{above the gluing line,}\\[2pt]
  G_{\dot i}{}^{j}\,\mathbf{Q}_{j}^{\uparrow}(u+\tfrac{ik}2) ,& \text{below the gluing line,}\end{cases}
\end{equation}
have on their first sheet only the discontinuities
\begin{equation}\label{eq:longcuts}
 \check{\mathbf{Q}}_i:\ \big((-\infty,-B]-\tfrac{ik}2\big)\cup[B,\infty) ,\qquad\qquad
 \check{\mathbf{Q}}_{\dot i}:\ (-\infty,-B]\cup\big([B,\infty)-\tfrac{ik}2\big) .
\end{equation}
These are the cuts of $\check x$ and $\check{\dot x}$ in figure~\ref{fig:xcuts}. The two half-lines are the two parts of one long cut, which goes from one branch point to the other through $u=\infty$. Infinity is itself a branch point, because of the logarithm in \eqref{eq:zhukovsky} and the powers in \eqref{eq:asymptotics}. For $k\to0$ the cut becomes the long cut $(-\infty,-2h]\cup[2h,\infty)$ of the pure
R-R theory~\cite{CGST}. With flux its left and right parts are at different heights.

{Finally, we demand similar gluing equations for the functions with upper indices. By consistency of the Q-system, these should be glued with the inverse transpose matrix}
\begin{equation}\label{eq:gluingup}
 {\mathbf{Q}}^{i\downarrow}(u) =  (G^{-t} )^i_{\,\dot j}\,
 {\mathbf{Q}}^{\dot j \uparrow}\big(u+\tfrac{ik}2\big) ,\qquad\qquad
 {\mathbf{Q}}^{\dot i \downarrow}(u)=
 (\dot{G}^{-t} )^{\dot i}{}_{j}\,
 {\mathbf{Q}}^{j\uparrow}\big(u+\tfrac{ik}2\big) .
\end{equation}

\paragraph{Two conditions on the $\mathbf{P}$-functions.}

The gluing does not say everything about the sheet behind the cut. With NS-NS flux,
$\tilde x$ is periodic there, and we require the same of the $\mathbf{P}$-functions
 on a sheet reached in the same way. Let $\mathbf{P}_a^{\gamma}$ be the continuation of $\mathbf{P}_a$ through its cut from above, and $\mathbf{P}_a^{\bar\gamma}$ the one from below. 
 Then the periodicity condition can be written as
\begin{equation}\label{eq:Pper}
\begin{aligned}
 \mathbf{P}_a^{\gamma}(u)&=(-1)^{2M_a}\,\mathbf{P}_a^{\bar\gamma}(u+ik) ,&\qquad \mathrm{Re}\,u&<-B ,\\
 \mathbf{P}_{\dot a}^{\gamma}(u)&=(-1)^{2M_{\dot a}}\,\mathbf{P}_{\dot a}^{\bar\gamma}(u+ik) ,&\qquad \mathrm{Re}\,u&>B ,
\end{aligned}
\end{equation}
and the same for $\mathbf{P}^a$ and $\mathbf{P}^{\dot a}$. Here the sign are due to the powers in the asymptotics of the $\mathbf{P}$ functions 
\eqref{eq:asymptotics}. In terms of $x$ the condition is simpler: $x^{-M_a}\,\mathbf{P}_a$ has no
jump on the interval $x<-\frac1\xi$, and
$(-\dot x)^{-M_{\dot a}}\,\mathbf{P}_{\dot a}$ has none on $\dot x>\frac1\xi$. For pure R-R flux
these intervals belong to the defining sheet, and there is nothing to impose. With NS-NS flux this
condition is independent of the gluing, see appendix~\ref{app:r}. Notice that the two
continuations $\mathbf{P}^{\gamma}$ and $\mathbf{P}^{\bar{\gamma}}$ are still different functions for $\mathrm{Re}\,u>B$, respectively for
$\mathrm{Re}\,u<-B$ in the dotted wing, because the branch points of the $\mathbf{P}$-functions  have infinite order. In this respect, $\mathbf{P}_a^{\gamma}$ is less simple than $\tilde x$.

The second condition concerns the branch points themselves, since the position of the cuts does not determine how the $\mathbf{P}$-functions
behave there. As in the pure R-R case~\cite{CEGR}, we initially require that \(\mathbf P_a\) and \(\mathbf P_{\dot a}\) have finite, nonzero limits at \(u=B\) and \(u=-B\), respectively. The gluing conditions then imply that the same holds at the further branch points behind the cut. We find that the resulting QSC describes a large class of string states. In section~\ref{sec:poles} we relax this requirement to accommodate additional states.

The two conditions have a different status in our numerical solutions. The periodicity is built into the Ansatz for the $\mathbf{P}$-functions, while the finite limit is not imposed and comes out of the gluing in the solutions we tested.

\paragraph{The gluing matrices.}
The matrices $G$ are not arbitrary. The first restriction on them comes from reality. As in~\cite{EV,CEGR}, we take the
$\mathbf{P}$-functions to be real or imaginary up to normalisation (reality being defined on the defining sheet). This is compatible with
their cuts, which are symmetric under $u\to\bar u$. The rescaling
$\mathbf{P}_1\to c\,\mathbf{P}_1$,
$\mathbf{P}_2\to c^{-1}\mathbf{P}_2$, and similarly on the dotted wing,
then allows us to take $\mathbf{P}_1$, $\mathbf{P}_{\dot 1}$ real and
$\mathbf{P}_2$, $\mathbf{P}_{\dot 2}$ imaginary. 
So under complex conjugation 
$\bar f(u)=\overline{f(\bar u)}$ we have:
\begin{equation}
\overline{\mathbf P}_a=(-1)^{a+1}\mathbf P_a,\qquad
\overline{\mathbf P}_{\dot a}=(-1)^{\dot a+1}\mathbf P_{\dot a}.
\end{equation}
Complex conjugation also exchanges the two sets of
$\mathbf{Q}$-functions, and we can normalise them such that
\begin{equation}\label{eq:Qbar}
 \mathbf{Q}_i^{\uparrow}=(-1)^{i+1}\,\bar{\mathbf{Q}}_i^{\downarrow} ,\qquad\qquad
 \mathbf{Q}_{\dot i}^{\uparrow}=(-1)^{\dot i+1}\,\bar{\mathbf{Q}}_{\dot i}^{\downarrow} .
\end{equation}

This relates the two gluing matrices. Conjugating the second equation in
\eqref{eq:gluing0} and inserting it into the first, the shifts by $\tfrac{ik}2$ cancel, and we find the same relation as for
pure R-R flux~\cite{CEGR}, 
\begin{equation}\label{eq:GGbar}
 (-1)^{\dot j+l}\,G_i{}^{\dot j}\,\bar G_{\dot j}{}^{l}=\delta_i^l .
\end{equation}
For off-diagonal matrices this means
\begin{equation}\label{eq:Gexplicit}
 G_i{}^{\dot j}=\begin{pmatrix}0&g_1\\ g_2&0\end{pmatrix} ,\qquad\qquad
 G_{\dot i}{}^{j}=\begin{pmatrix}0&-1/\bar g_2\\ -1/\bar g_1&0\end{pmatrix} ,
\end{equation}
so it is enough to impose one of the two equations in \eqref{eq:gluing0}.

Second, we require $\det G=1$~\cite{CGST}, i.e. $g_1g_2=-1$, which follows from the requirement that multiplication by the gluing matrix is a symmetry of the Q-system. 

Further, it is possible to relate the phases of $G$ with the charges. We normalise the $\mathbf{Q}$-functions as
$\mathbf{Q}_i\simeq B_i\,(hx)^{\hat M_i}$ and $\mathbf{Q}_{\dot i}\simeq B_{\dot i}\,(-h\dot x)^{\hat M_{\dot i}}$, with the same
constants for $\mathbf{Q}^{\downarrow}$ and $\mathbf{Q}^{\uparrow}$, which is consistent with \eqref{eq:Qbar} for real $B_1$, $B_{\dot 1}$ and imaginary
$B_2$, $B_{\dot 2}$. In appendix~\ref{app:trace} we show that then
\begin{equation}\label{eq:GGdot}
 G_i{}^{\dot j}\,e^{2\pi i\hat M_{\dot j}}\,G_{\dot j}{}^{l}=\delta_i^l .
\end{equation}
For pure R-R flux and parity-symmetric states this follows from the symmetry $u\to-u$~\cite{CEGR}. With NS-NS flux this parity symmetry in the spectral parameter is lost,
since it would change the sign of $k$, but \eqref{eq:GGdot} still holds. Together with \eqref{eq:Gexplicit}, it fixes the
phases of $g_1$ and $g_2$, and only one real constant $\alpha$ is left,
\begin{equation}\label{eq:Galpha}
 G_i{}^{\dot j}=\begin{pmatrix}0&i\alpha\,e^{-i\pi\hat M_{\dot 2}}\\ \frac{i}{\alpha}\,e^{i\pi\hat M_{\dot 2}}&0\end{pmatrix} .
\end{equation}

Studying the gluing equations for $\mathrm{Re}\,u\to-\infty$ gives further constraints that are compatible with \eqref{eq:GGdot} only if $S-\frac12(\hat B+\check B)$ is an integer, see~\eqref{eq:spinquant}. The quantisation of the spin is thus a consequence of the curve. 

\paragraph{The function $r$.}
It remains to find the function $r$ in \eqref{eq:rdef}. As $\det G=1$, the functions $\mathbf{Q}^i$ are glued with the inverse transposed matrix,
$\mathbf{Q}^{\downarrow\,i}(u)=-\epsilon^{ij}G_j{}^{\dot l}\epsilon_{\dot l\dot m}\mathbf{Q}^{\uparrow\,\dot m}(u+\tfrac{ik}2)$. This agrees with \eqref{eq:rdef} only if
\begin{equation}\label{eq:rglue}
 \check{r}(u)=\check{\dot r}\big(u+\tfrac{ik}2\big) ,\qquad\qquad \check{\dot r}(u)=\check{r}\big(u+\tfrac{ik}2\big) ,
\end{equation}
where the left-hand sides are continued from above through the cut (for this reason we used the notation for mirror kinematics). This is how $x$ goes into $1/\dot x$ and $\dot x$ into $1/x$ in \eqref{eq:xcheck}. Moreover, behind the cut $r$ has the same periodicity as $\tilde x$, that is $r^{\gamma}(u)=r^{\bar\gamma}(u+ik)$ for $\mathrm{Re}\,u<-B$. This follows from \eqref{eq:Pper}, because the signs cancel in the ratio $r=\mathbf{P}_1/\mathbf{P}^2$. It follows that $r$ has the same sheets as $x(u)$, connected in the same way, and is a single-valued function of $x$,
\begin{equation}\label{eq:rR}
 r(u)=\mathcal R\big(x(u)\big) ,\qquad\qquad \dot r(u)=\mathcal R\big(1/\dot x(u)\big) .
\end{equation}
As $r$ and $\dot r$ are power-like at large $u$ and have no essential singularities, $\mathcal R$ is rational. For $k=0$, this is the argument of~\cite{CGST,EGS}, where the periodicity is not needed because $r$ has only the two sheets $|x|>1$ and $|x|<1$. From \eqref{eq:rasym} we find
\begin{equation}\label{eq:rrational}
 \mathcal R(x)=r_0\,x^{\check B}\,\frac{\prod_{i=1}^{n}(x-y_i)}{\prod_{i=1}^{m}(x-z_i)} ,\qquad\qquad m-n=\hat B+\check B ,
\end{equation}
with a constant $r_0$ and $y_i,z_i\neq0$. As the $\mathbf{P}$-functions have no poles, a zero of $r$ is a common zero of $\mathbf{P}_1$ and $\mathbf{P}_2$, and a
pole is a common zero of $\mathbf{P}^1$ and $\mathbf{P}^2$. These are the auxiliary Bethe roots~\cite{CGST,EGS}. Without them and for $\hat B=\check B=0$ the function $r$ is constant, and we can set $r=\dot r=1$. This is
the case which we solve numerically below.

\paragraph{Why $k$ is an integer.}
So far $k$ was a parameter, and all the equations above can be written for real $k$. In string theory, however, the NS-NS flux is quantised, and the curve reproduces this. The reason is that it contains two periods. Behind the cut the $\mathbf{P}$-functions have the period $ik$. On the other hand, the
matrices which relate solutions of the QQ-relations with different analyticity have the period $i$. In particular, this holds for the matrices $\mathcal M$ and $\dot{\mathcal M}$ in appendix~\ref{app:GG}, which express $\mathbf{P}^a$ through $\mathbf{P}^{\dot a}$ and back. When we go around the branch point at $u=B$, the periodicity of the
$\mathbf{P}$-functions leads to the product $\mathcal M(u)\,\dot{\mathcal M}(u-\frac{ik}2)$, and at the other branch point to $\mathcal M(u)\,\dot{\mathcal M}(u+\frac{ik}2)$. The conditions at the two ends are compatible if these products are the same, that is if $ik$ is a multiple of the period $i$ of $\dot{\mathcal M}$. In appendix~\ref{app:nonint} we show what goes wrong otherwise. At $h\simeq\frac12$, where the effect is large enough to be seen,
we find numerical solutions only for integer values of $k$.

\paragraph{Summary.}
We can now state the complete proposal. For given charges $J$, $S$, $K$, $\hat B$, $\check B$ and integer $k$, the energy $\Delta$ is found from the following conditions.
\begin{itemize}
\item The functions $\mathbf{P}$ and $\mathbf{Q}$ of each wing satisfy the QQ-relations \eqref{eq:QQ}, with the asymptotics \eqref{eq:asymptotics} and  \eqref{eq:powers}.
\item On the defining sheet $\mathbf{P}_a$, $\mathbf{P}^a$ have only the short cut of $x(u)$, and $\mathbf{P}_{\dot a}$, $\mathbf{P}^{\dot a}$ only that of $\dot x(u)$.
\item Behind the cut they have the periodicity \eqref{eq:Pper}, and at the branch points $u=B$ and $u=-B$ they have a finite nonzero limit.
\item The two wings are glued by \eqref{eq:gluing0} with constant off-diagonal matrices of unit determinant.
\item The $\mathbf{P}$-functions are real up to normalisation, see \eqref{eq:Qbar}.
\end{itemize}
The other properties, that is the long cuts \eqref{eq:longcuts}, the relation \eqref{eq:GGdot} between the gluing matrices and the rational form \eqref{eq:rrational} of $r$, follow from these. For $k\to0$ we recover the curve of~\cite{CGST,EV}.

\section{Solving the QSC Numerically }\label{sec:solving}

In this section we solve the mixed-flux QSC numerically. We begin by explaining our method, and then extend it to states for which we relax one of the analytic properties of section~\ref{sec:analytic}.

\subsection{Numerical solution of the curve}\label{sec:numerics}

In this subsection we explain how to solve the curve numerically at finite $h$ and integer $k$. The method follows the one for pure R-R
flux~\cite{GLMS,CEGR,EGST}. We describe its simplest version here, and in appendix~\ref{app:numerics} the improvements which we need for high
precision, and a different method for small $h$. We will exemplify the code using states with $S=J=2$, $K=0$ and, importantly, $r=1$.

\begin{figure}[t]
\centering
\begin{tikzpicture}[
  node pt/.style={circle,fill=orange,draw=black,line width=.2pt,inner sep=1.1pt},
  step pt/.style={circle,fill=black,inner sep=1pt}]
\begin{scope}[x=.45cm,y=.54cm]
 \begin{scope} \clip (-6,-5.6) rectangle (6,3.6);
  \fill[yellow!35] (-6,0) rectangle (6,3.6);
  \fill[cyan!18] plot coordinates {(3.921,0.000) (3.905,-0.000) (3.859,-0.003) (3.781,-0.010) (3.672,-0.023) (3.534,-0.044) (3.367,-0.074) (3.171,-0.117) (2.948,-0.172) (2.698,-0.240) (2.424,-0.323) (2.127,-0.421) (1.807,-0.533) (1.468,-0.659) (1.110,-0.797) (0.736,-0.947) (0.349,-1.106) (-0.050,-1.271) (-0.457,-1.439) (-0.868,-1.606) (-1.279,-1.769) (-1.684,-1.922) (-2.078,-2.063) (-2.454,-2.186) (-2.805,-2.290) (-3.121,-2.372) (-3.396,-2.431) (-3.619,-2.470) (-3.785,-2.491) (-3.887,-2.499) (-3.921,-2.500)} -- (-6,-2.5) -- (-6,0) -- cycle;
  \draw[shortcut] (-6,0)--(3.921,0); \draw[longleft] (-6,-2.5)--(-3.921,-2.5); \draw[longright] (3.921,0)--(6,0);
  \draw[glueline,line width=1pt] plot coordinates {(3.921,0.000) (3.905,-0.000) (3.859,-0.003) (3.781,-0.010) (3.672,-0.023) (3.534,-0.044) (3.367,-0.074) (3.171,-0.117) (2.948,-0.172) (2.698,-0.240) (2.424,-0.323) (2.127,-0.421) (1.807,-0.533) (1.468,-0.659) (1.110,-0.797) (0.736,-0.947) (0.349,-1.106) (-0.050,-1.271) (-0.457,-1.439) (-0.868,-1.606) (-1.279,-1.769) (-1.684,-1.922) (-2.078,-2.063) (-2.454,-2.186) (-2.805,-2.290) (-3.121,-2.372) (-3.396,-2.431) (-3.619,-2.470) (-3.785,-2.491) (-3.887,-2.499) (-3.921,-2.500)};
 \end{scope}
 \draw[gray!50] (-6,-5.6) rectangle (6,3.6); \node at (0,4.1) {\small $u$-plane};
 \foreach \p in {{(3.910,-0.000)},{(3.836,-0.005)},{(3.584,-0.036)},{(2.987,-0.162)},{(1.916,-0.494)},{(0.479,-1.052)},{(-1.142,-1.715)},{(-2.393,-2.167)},{(-3.309,-2.414)},{(-3.761,-2.488)},{(-3.897,-2.499)}} {\node[node pt] at \p {};}
 \foreach \n in {1,...,5} {\node[step pt] at (-3.309,{-2.414+\n}) {}; \draw[->,>=stealth,thin] (-3.309,{-2.414+\n-.1})--(-3.309,{-2.414+\n-.85});}
 \foreach \n in {1,2,3} {\node[step pt] at (-3.309,{-2.414-\n}) {}; \draw[->,>=stealth,thin] (-3.309,{-2.414-\n+.1})--(-3.309,{-2.414-\n+.85});}
 \fill (3.921,0) circle (1.6pt) (-3.921,-2.5) circle (1.6pt);
 \node[above] at (4.2,.05) {\scriptsize $B$}; \node[below] at (-4.6,-2.6) {\tiny $-B-\frac{ik}2$};
 \node[right] at (-3.1,2.1) {\scriptsize $\mathbf{Q}_i^{\downarrow}(u)$, from large $u$}; \node[right] at (-3.1,-4.3) {\scriptsize $\mathbf{Q}_{\dot j}^{\uparrow}(u+\frac{ik}2)$, from large $u$};
\end{scope}
\begin{scope}[xshift=7.1cm,yshift=-2.42cm,x=1.4cm,y=1.31cm]
 \begin{scope} \clip (-2.1,-.46) rectangle (2.1,3.334);
  \fill[yellow!35] plot coordinates {(1.219,0.000) (1.211,0.139) (1.189,0.277) (1.152,0.411) (1.101,0.542) (1.036,0.666) (0.958,0.784) (0.868,0.894) (0.766,0.995) (0.654,1.085) (0.531,1.165) (0.400,1.234) (0.261,1.290) (0.114,1.335) (-0.040,1.367) (-0.201,1.388) (-0.368,1.397) (-0.544,1.395) (-0.731,1.383) (-0.934,1.363) (-1.160,1.336) (-1.424,1.305) (-1.558,1.290) (-1.711,1.275) (-1.886,1.261) (-2.090,1.247) (-2.100,1.247)} -- (-2.1,3.4) -- (2.1,3.4) -- (2.1,0) -- cycle;
  \fill[cyan!18] plot coordinates {(1.219,0.000) (1.211,0.139) (1.189,0.277) (1.152,0.411) (1.101,0.542) (1.036,0.666) (0.958,0.784) (0.868,0.894) (0.766,0.995) (0.654,1.085) (0.531,1.165) (0.400,1.234) (0.261,1.290) (0.114,1.335) (-0.040,1.367) (-0.201,1.388) (-0.368,1.397) (-0.544,1.395) (-0.731,1.383) (-0.934,1.363) (-1.160,1.336) (-1.424,1.305) (-1.558,1.290) (-1.711,1.275) (-1.886,1.261) (-2.090,1.247) (-2.100,1.247)} -- (-2.1,0) -- (-0.821,0) -- plot coordinates {(-0.821,0.000) (-0.815,0.107) (-0.798,0.212) (-0.771,0.315) (-0.733,0.415) (-0.684,0.510) (-0.626,0.599) (-0.559,0.682) (-0.483,0.758) (-0.400,0.825) (-0.311,0.883) (-0.216,0.931) (-0.116,0.970) (-0.013,0.997) (0.092,1.014) (0.199,1.020) (0.306,1.014) (0.411,0.997) (0.514,0.970) (0.614,0.931) (0.709,0.883) (0.798,0.825) (0.881,0.758) (0.957,0.682) (1.024,0.599) (1.082,0.510) (1.130,0.415) (1.169,0.315) (1.196,0.212) (1.213,0.107) (1.219,0.000)} -- cycle;
  \draw[shortcut] plot coordinates {(1.219,0.000) (1.211,0.139) (1.189,0.277) (1.152,0.411) (1.101,0.542) (1.036,0.666) (0.958,0.784) (0.868,0.894) (0.766,0.995) (0.654,1.085) (0.531,1.165) (0.400,1.234) (0.261,1.290) (0.114,1.335) (-0.040,1.367) (-0.201,1.388) (-0.368,1.397) (-0.544,1.395) (-0.731,1.383) (-0.934,1.363) (-1.160,1.336) (-1.424,1.305) (-1.558,1.290) (-1.711,1.275) (-1.886,1.261) (-2.090,1.247) (-2.100,1.247)};
  \draw[edgeleft] (-2.1,0)--(0,0); \draw[edgeright] (0,0)--(2.1,0);
  \draw[glueline,line width=1pt] plot coordinates {(1.219,0.000) (1.213,0.107) (1.196,0.212) (1.169,0.315) (1.130,0.415) (1.082,0.510) (1.024,0.599) (0.957,0.682) (0.881,0.758) (0.798,0.825) (0.709,0.883) (0.614,0.931) (0.514,0.970) (0.411,0.997) (0.306,1.014) (0.199,1.020) (0.092,1.014) (-0.013,0.997) (-0.116,0.970) (-0.216,0.931) (-0.311,0.883) (-0.400,0.825) (-0.483,0.758) (-0.559,0.682) (-0.626,0.599) (-0.684,0.510) (-0.733,0.415) (-0.771,0.315) (-0.798,0.212) (-0.815,0.107) (-0.821,0.000)};
 \end{scope}
 \draw[gray!50] (-2.1,-.46) rectangle (2.1,3.334); \node at (0,3.54) {\small $x$-plane};
 \foreach \p in {{(1.215,0.089)},{(1.188,0.247)},{(1.099,0.479)},{(0.894,0.746)},{(0.548,0.958)},{(0.128,1.017)},{(-0.280,0.900)},{(-0.547,0.695)},{(-0.717,0.447)},{(-0.795,0.229)},{(-0.817,0.089)}} {\node[node pt] at \p {};}
 \draw[thin] plot[smooth] coordinates {(-0.717,0.447) (-0.947,0.786) (-1.052,1.180) (-1.098,1.585) (-1.113,2.002) (-1.108,2.429)};
 \foreach \p in {{(-0.947,0.786)},{(-1.052,1.180)},{(-1.098,1.585)},{(-1.113,2.002)},{(-1.108,2.429)}} {\node[step pt] at \p {};}
 \node[node pt] at (-0.717,0.447) {}; \node[right] at (-0.687,0.447) {\scriptsize $u$}; \node[left] at (-0.967,0.786) {\scriptsize $u+i$}; \node[left] at (-1.072,1.180) {\scriptsize $u+2i$}; \node[left] at (-1.118,1.585) {\scriptsize $u+3i$};
 \fill (1.219,0) circle (1.6pt) (-0.821,0) circle (1.6pt); \node[below] at (1.219,-.02) {\scriptsize $\xi$}; \node[below] at (-.88,-.02) {\scriptsize $-\frac1\xi$};
 \node at (.75,2.35) {\scriptsize defining sheet of $\mathbf{P}_a$}; \node at (.2,.42) {\scriptsize other wing};
 \draw[gray,thin] (.42,1.13)--(.8,1.55); \node at (1.15,1.68) {\scriptsize behind the cut};
\end{scope}
\end{tikzpicture}
\caption{Reaching the gluing line, drawn for $k=5$, $h=2$. Yellow is the defining sheet of $\mathbf{P}_a$, light blue the strip behind its short cut (blue), up to the gluing line (dotted). Left: at each node
(orange) we compute $\mathbf{Q}_i^{\downarrow}$ from above and $\mathbf{Q}_{\dot j}^{\uparrow}$ of the other wing from below, in steps of $i$ (black dots, shown for one node). Red and green are the two parts of the long cut. Right:
the same in the $x$-plane, where the gluing line is half of the circle $|v|=1$. The basis for $\mathbf{P}_a$ converges outside this circle, that is on the defining sheet and in the whole strip. The first three points $u$, $u+i$, $u+2i$ lie behind the short cut.}
\label{fig:algorithm}
\end{figure}
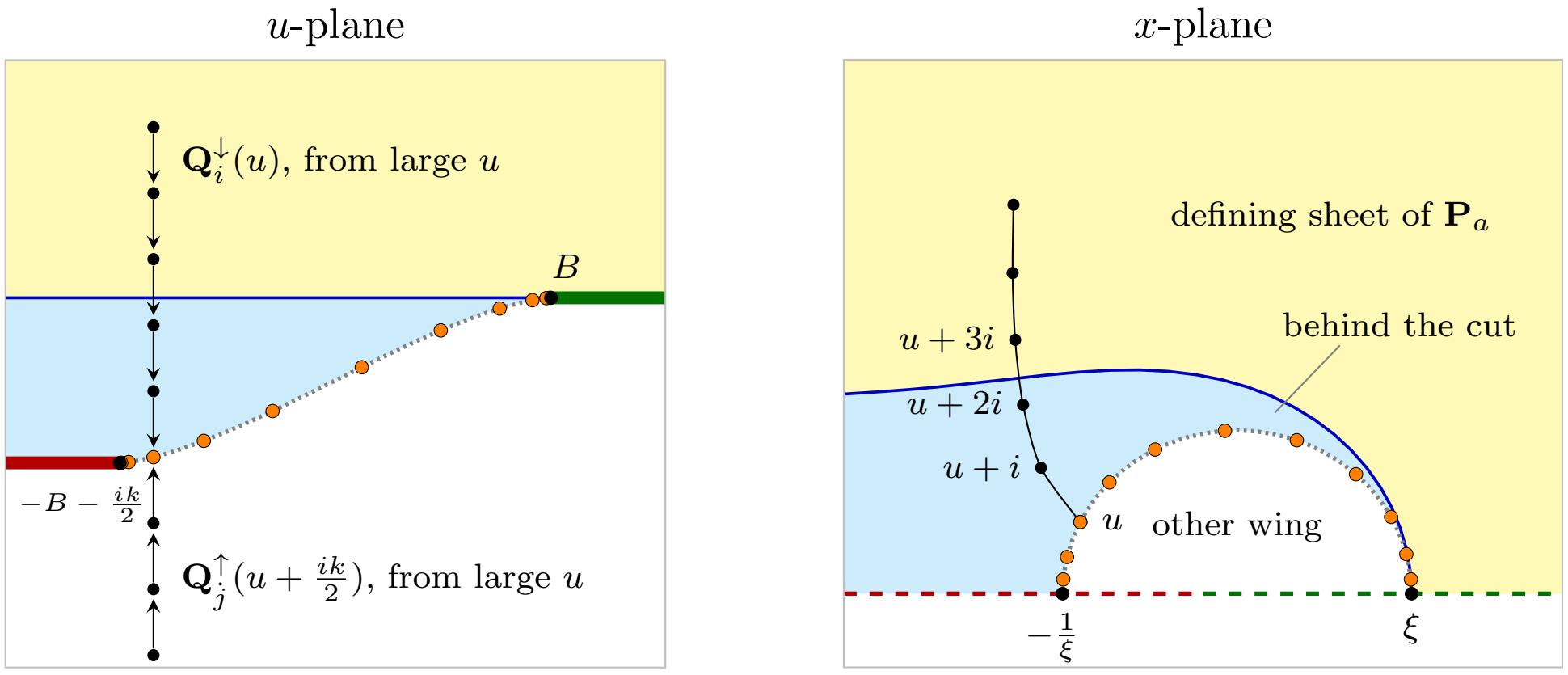

\paragraph{From $\mathbf{P}$ to $\mathbf{Q}$.}
Let us first assume that the $\mathbf{P}$-functions are known, and find $\mathbf{Q}_i^{\downarrow}$ at a point $u$ of the gluing line, which we call a node. We start at $u+i(n_s-\frac12)$ with large interger $n_s$. Here we use the expansion
\begin{equation}\label{eq:Qlarge}
 Q_{a|i}=x^{1+M_a+\hat M_i}\sum_{n=0}^{n_x}\frac{B_{a|i,n}}{x^n} ,
\end{equation}
whose coefficients follow order by order from the QQ-relations. The expansion has to be made in $x$, since in $u$ it would contain powers of $\log u$. The QQ-relation \eqref{eq:Qstep}, applied at
$u+in$ for $n=n_s-1,\dots,1$, brings us down to $Q_{a|i}(u+\frac i2)$, and then
\begin{equation}\label{eq:Qnode}
 \mathbf{Q}_i^{\downarrow}(u)=\mathbf{P}^a(u)\,Q_{a|i}(u+\tfrac i2) .
\end{equation}
We thus need the $\mathbf{P}$-functions at the points $u,u+i,\dots,u+i(n_s-1)$. The corresponding values of $x$ are $\check x(u+in)$ from \eqref{eq:xcheck}, since
we continue from above through the short cut.

\paragraph{Reaching the gluing line.}
Not all of these points are on the defining sheet of $\mathbf{P}_a$. A node has $-\frac k2<\mathrm{Im}\,u<0$, so $u$ itself lies behind the short cut, and so do the points $u+in$ with $\mathrm{Im}\,u+n<0$, see
figure~\ref{fig:algorithm}. For example, for $k=5$ there are up to three such points for a node. At $k=0$ the gluing line is the short cut itself, and the problem does not arise. We therefore need a representation of $\mathbf{P}_a$ which is valid on the
defining sheet and also in the strip between the short cut and the gluing line. The
expansion at large $x$,
\begin{equation}\label{eq:Pseries}
 \mathbf{P}_a=x^{M_a}\sum_{n\ge0}\frac{c_{a,n}}{x^n} ,\qquad\qquad
 \mathbf{P}_{\dot a}=(-\dot x)^{M_{\dot a}}\sum_{n\ge0}\frac{c_{\dot a,n}}{\dot x^n} ,
\end{equation}
is not enough. It converges only for $|x|>\xi$, while $|x|<\xi$ on the gluing line. 

    We solve this problem in two steps. First, we consider a change of expansion variable such that the series will converge up to the gluing line. We deform the gluing line to be the semi-circle in the $x$-plane passing through both of the branch points. In terms of the new variable
    \begin{equation}\label{eq:v}
     v=\frac{R}{x-c_0} ,\qquad c_0=\frac12\Big(\xi-\frac1\xi\Big) ,\qquad R=\frac12\Big(\xi+\frac1\xi\Big) ,
    \end{equation}
    this circle is $|v|=1$, with $x=\xi$ at $v=1$ and $x=-1/\xi$ at $v=-1$. The image of the short cut always lies outside the circle, see figure \ref{fig:algorithm}.\footnote{In polar coordinates $x=re^{i\theta}$ the circle is $r-\frac1r=\frac{k}{2\pi h}\cos\theta$, and the image of the
    short cut is $r-\frac1r=\frac{k}{2\pi h}\frac{\theta}{\sin\theta}$ with $|\theta|<\pi$.} Hence the region $|v|<1$ consists of the defining sheet and of the strip behind the short cut, up to the gluing line. By the periodicity~\eqref{eq:Pper} there is no jump on $x<-\frac1\xi$, and thus $x^{-M_a}\mathbf{P}_a$, when extended to the periodic section, is analytic
    in the whole region $|v|<1$. It can therefore be expanded in a Taylor series in $v$. The nodes are on the boundary $|v|=1$, where the only singularities are the two branch points $v=\pm1$. Unless $h$ is small, the points $u+in$ with
    $n\ge1$ are well inside the region of convergence. For $k=5$, $h=2$ they have $|v|\le0.81$. We discuss small $h$ in appendix~\ref{app:smallh}.

The other wing uses the other side of the circle. The map $x\to-1/x$, or $u\to-u-\frac{ik}2$, takes the circle to itself and exchanges its two sides. It turns $\mathbf{Q}_{\dot j}^{\uparrow}(u+\frac{ik}2)$ into a
solution of the same type as $\mathbf{Q}_i^{\downarrow}$, so we can use the same procedure for both. 

So, now we have a parametrisation which holds, for both wings, precisely up to the gluing line. However, this line is on the boundary of the convergence region for the expansion in powers of $v$. To cure this problem, we will need to switch to a more general expansion basis, as explained in the next paragraph.

\paragraph{Parametrisation.}
Let us discuss how we parameterise the $\mathbf{P}$-functions. For our state, the powers are $M_a=(-2,1)$ and $M_{\dot a}=(-1,0)$, and we write
\begin{equation}\label{eq:Pnum}
\begin{aligned}
 \mathbf{P}_1&=x^{-2}(1+\Sigma_1) ,&\qquad \mathbf{P}_2&=-\frac{i(\Delta-4)(\Delta+2)}{12h}\,x\,(1+\Sigma_2) ,\\
 \mathbf{P}_{\dot 1}&=(-\dot x)^{-1}(1+\Sigma_{\dot 1}) ,&\qquad \mathbf{P}_{\dot 2}&=\frac{i\Delta(\Delta+2)}{4h}\,(1+\Sigma_{\dot 2}) ,
\end{aligned}
\end{equation}
where the QQ-relations \eqref{eq:QQ} fix the prefactors, and the functions $\Sigma$ vanish at infinity. The $\mathbf{P}$-functions have logarithms at the branch points, and these spoil the convergence of a power series in $v$
exactly where we need it. We therefore include the logarithms in the basis. For pure R-R flux
the $\mathbf{P}$-functions have the form $F_0+F_1\ell+(x-\xi)^2(F_2\ell^2+F_3\ell^3)+\dots$ near $x=\xi$, with $\ell=\log(x-\xi)$ and regular $F_n$. We assume the same behaviour at both branch points for $k\neq0$, and expand each
$\Sigma$ with real coefficients in the functions
\begin{equation}\label{eq:basis}
 \phi_{j,m}=\eta^j\Big(\frac{1-v^2}{v}\Big)^{2\lfloor j/2\rfloor}v^m ,\qquad \eta=\frac12\log\frac{1+v}{1-v} ,\qquad 0\le j\le3 ,\qquad j+m\le D ,
\end{equation}
where $m\ge1$ for even $j$ and $m\ge0$ for odd $j$. Finally, $D$ is a cutoff which we choose. It sets the size of the basis, and thereby the accuracy of the solution. Notice that a finite limit at the branch points is not guaranteed, since $\phi_{1,m}$ diverges at $v=\pm1$. We leave this freedom and test the limit afterwards.
On the dotted wing $x$ is replaced by $-\dot x$. The gauge-transformation $\mathbf{P}_2\to\mathbf{P}_2+c\,\mathbf{P}_1$ is fixed by one linear condition on each wing. 

\begin{figure}[t]
\centering
\begin{tabular}{@{}c@{\hspace{.03\textwidth}}c@{}}
{\small (a) $\mathrm{Im}\,\mathbf{P}_1(u)$} & {\small (b) $\log_{10}|\mathbf{Q}_1^{\downarrow}(u)|$}\\
\includegraphics[width=.455\textwidth]{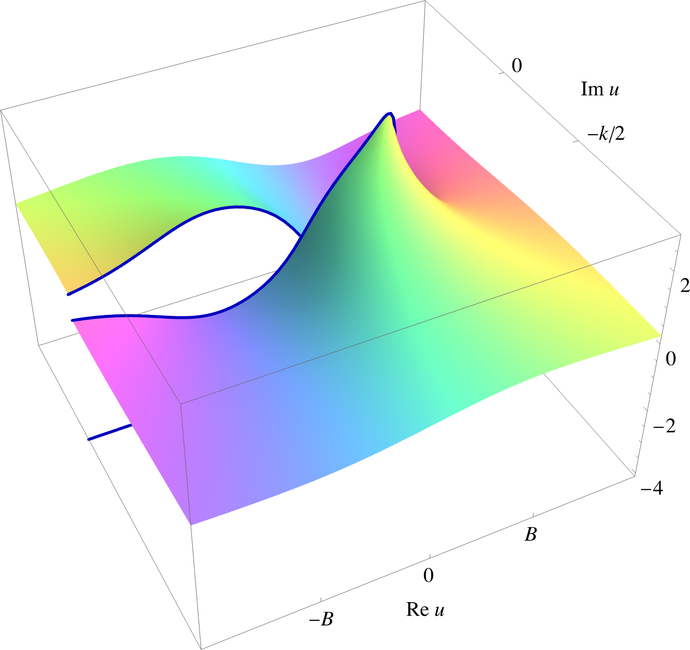} & \includegraphics[width=.455\textwidth]{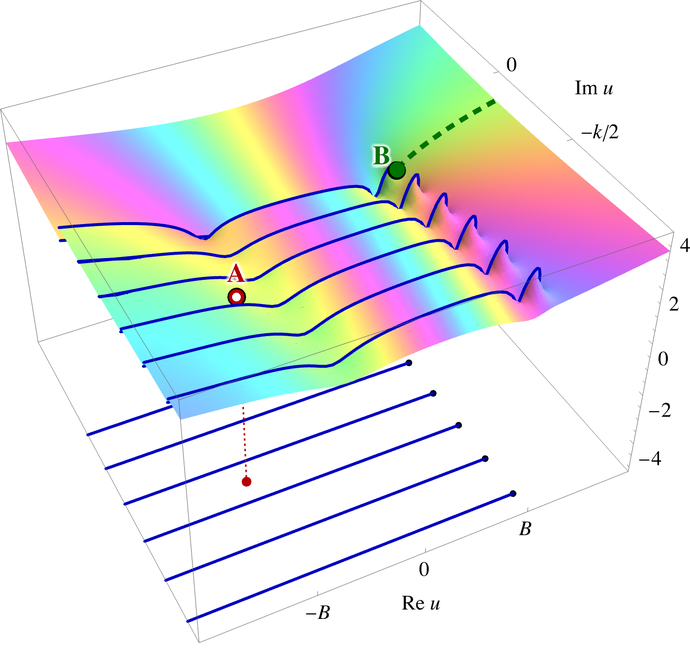}\\[6pt]
{\small (c) $\log_{10}|g_1\mathbf{Q}_{\dot 2}^{\uparrow}(u+\frac{ik}2)|$} & {\small (d) $\log_{10}|\check{\mathbf{Q}}_1(u)|$}\\
\includegraphics[width=.455\textwidth]{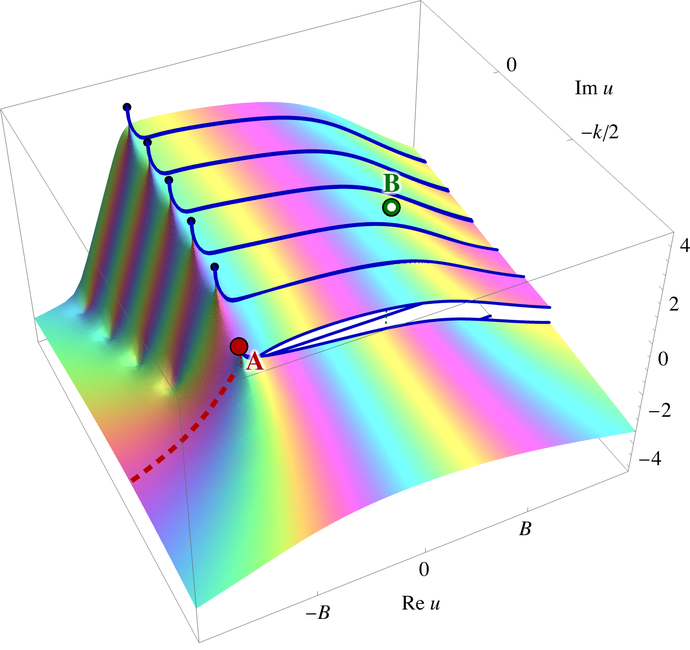} & \includegraphics[width=.455\textwidth]{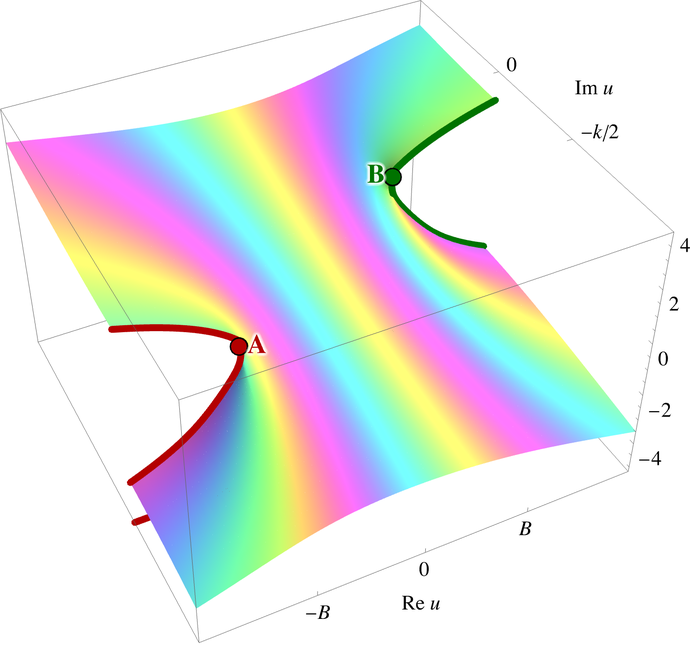}
\end{tabular}
\caption{Gluing in the numerical solution for $S=J=2$, $K=0$ at $k=5$, $h=2$, computed with $D=27$. The
surface colour is the phase of the function. Short cuts are blue, the left and right parts of the long cut are red and green, and black dots are branch points. (a) One short cut. (b), (c) The two functions which are glued, with their ladders of short cuts. (d) The glued function. The points A (red) at $u=-B-\frac{ik}2$ and
B (green) at $u=B$ are the ends of the long cut in (d). A filled circle in (b) and (c) means that the
branch point is on the sheet shown, an open circle that it is on the next sheet, behind the first short cut. The dashed lines are the edges of the long cut which come from the sheets shown, the upper edge of its right part in (b) and the lower
edge of its left part in (c).}
\label{fig:numcuts}
\end{figure}

\paragraph{Gluing.}
We impose the first gluing condition in \eqref{eq:gluing0} at $N$ nodes $u_n$ which are denser near the two ends of the gluing line. The second one then follows from reality, see \eqref{eq:Gexplicit}. We
minimise
\begin{equation}\label{eq:cost}
 \sum_{n=1}^N\left|\mathbf{Q}_1^{\downarrow}(u_n)-g_1\mathbf{Q}_{\dot 2}^{\uparrow}(u_n+\tfrac{ik}2)\right|^2+
 \sum_{n=1}^N\left|\mathbf{Q}_2^{\downarrow}(u_n)-g_2\mathbf{Q}_{\dot 1}^{\uparrow}(u_n+\tfrac{ik}2)\right|^2
\end{equation}
with the Gauss--Newton method, starting from a solution at nearby values of the parameters. The first starting point is a solution at $k=0$. Since we use many more equations than unknowns, the minimum is close to zero
only if the gluing conditions can be satisfied.

\paragraph{Example.}

Figure~\ref{fig:numcuts} shows a numerical solution with $J=S=2, K=0$ and $k=5,h=2$: the two functions $\mathbf{Q}^\downarrow_1(u)$ and $g_1\mathbf{Q}^\uparrow_{\dot 2}(u+\tfrac{ik}{2})$ with their ladders of short cuts, and the function $\check{\mathbf{Q}}_1$ obtained by gluing them, which has only the long cut. While the short cuts of $\mathbf{P}$ and $\mathbf{Q}^{\downarrow}$ are built into the
algorithm, the following three properties are not and provide a test for our implementation. First, the violation of the gluing condition between the nodes decreases with $D$ as fast as the error of $\Delta$, see \ref{tab:convergence}. Second, we do not impose
$\det G=1$, and we find $g_1g_2=-1$ within the accuracy of the solution. Third, the glued functions $\check{\mathbf{Q}}$ have no discontinuity except on the long cut
\eqref{eq:longcuts}.

\begin{table}[t]
\centering
\begin{tabular}{r|r|c|c|c}
$D$ & unknowns & error of $\Delta$ & gluing between nodes & $|g_1g_2+1|$\\ \hline
13 & 197 & $2.4\cdot10^{-6}$ & $8.3\cdot10^{-5}$ & $7\cdot10^{-7}$\\
17 & 261 & $8.2\cdot10^{-8}$ & $8.7\cdot10^{-7}$ & $2\cdot10^{-8}$\\
21 & 325 & $1.6\cdot10^{-9}$ & $1.8\cdot10^{-8}$ & $2\cdot10^{-10}$\\
27 & 421 & $2.1\cdot10^{-12}$ & $4.0\cdot10^{-11}$ & $2\cdot10^{-13}$\\
33 & 517 & $3\cdot10^{-15}$ & $7.9\cdot10^{-14}$ & $5\cdot10^{-16}$
\end{tabular}
\caption{Convergence with the size of the basis for $S=J=2$, $K=0$ at $k=5$, $h=2$. The error of $\Delta$ is the difference to $10.4486291008231962$, obtained with $D=51$. The fourth column is the largest relative
violation of the gluing condition at 40 points between the nodes.}
\label{tab:convergence}
\end{table}

\subsection{Relaxing analyticity}\label{sec:poles}

In section~\ref{sec:analytic}, we required that the $\mathbf{P}$-functions have a finite nonzero limit at the branch points. This is a restriction on the solutions, and the curve has more solutions if we relax it and allow a different singular behaviour there. In the normalisation with $r=1$ we can for example consider
\begin{equation}\label{eq:singular}
 \mathbf{P}\sim(u-u_*)^{\alpha}
\end{equation}
at one or both branch points $u_*$. 
In section~\ref{sec:poleresults} we study two states with $\alpha=-\frac14$. We discuss the role of the branch point conditions in recovering the WZW spectrum in section~\ref{sec:fullWZW}.

The method of section~\ref{sec:numerics} changes little when we relax the analyticity. For a real exponent at both branch points we multiply the ansatz for $\mathbf{P}_a$ by
\begin{equation}\label{eq:singularfactor}
 \Big[\Big(1-\frac{\xi}{x}\Big)\Big(1+\frac{1}{\xi x}\Big)\Big]^{2\alpha} ,
\end{equation}
which tends to one at infinity, and similarly on the dotted wing with $x\to-\dot x$.

For the special case $\alpha=-\frac14$ used in section~\ref{sec:poleresults}, we can implement \eqref{eq:singular} by placing the two poles of $\mathcal R(x)$ in \eqref{eq:rrational} at the branch points,
\begin{equation}\label{eq:rpole}
 \mathcal R(x)=\frac{x^2}{(x-\xi)\big(x+\frac1\xi\big)} ,
\end{equation}
with $\hat B=0$ and $\check B=2$. Then $\mathbf{P}^a$ and $\mathbf{P}^{\dot a}$ still have a finite nonzero limit at the branch points, while $\mathbf{P}_a$ and $\mathbf{P}_{\dot a}$ diverge there. The power $-\frac14$ follows after rescaling $\mathbf{P}_a\to r^{-1/2}\mathbf{P}_a$ and $\mathbf{P}^a\to r^{1/2}\mathbf{P}^a$, such that $r=1$.

\section{From Weak to Strong Coupling}\label{sec:weakstrong}

In this section we follow the energies of several solutions of the quantum spectral curve from small to large $h$. We compare the numerical results with the analytic solution of the curve at small $h$ and with the predictions of string theory.

To compare different $k$ it is useful to introduce
\begin{equation}\label{eq:lambda}
 \lambda=(4\pi h)^2+k^2 ,\qquad\qquad q=\frac{k}{\sqrt\lambda} .
\end{equation}
At this stage $\lambda$ and $q$ are defined entirely in terms of the QSC parameters $h$ and $k$. We borrow the notation and terminology from string theory, where the string tension is proportional to $\sqrt\lambda$ and $q$ measures the relative amount of NS-NS flux, ranging from pure R-R flux at $q=0$ to pure NS-NS flux at $q=1$. As we shall see, this identification gives agreement between the energies computed from the curve and those predicted by string theory.

We plot both $\Delta$ and the remainder after subtracting the leading strong-coupling term from $\Delta^2$.

Section~\ref{sec:energy} contains solutions with all the analytic properties of section~\ref{sec:analytic}, and section~\ref{sec:poleresults} two examples of the more singular solutions of section~\ref{sec:poles}.

\subsection{The prime states}\label{sec:energy}

The first states studied numerically with the AdS$_3$ quantum spectral curve~\cite{CGST,EV} belong to a family with even $S$ and $K=0$~\cite{CEGR}. For pure R-R flux their energies were followed from weak to strong coupling~\cite{EGST}. We call this family, also discussed in~\cite{ACNZ,ACNZ2}, the \emph{prime states}, or P-states for short.\footnote{One may also read P-states as \emph{Paul states}, in honour of Paul Ryan, co-author of~\cite{CEGR}.}

\subsubsection{Numerical results}\label{sec:Pdata}

\begin{figure}[!htbp]
\centering
\includegraphics[width=\textwidth]{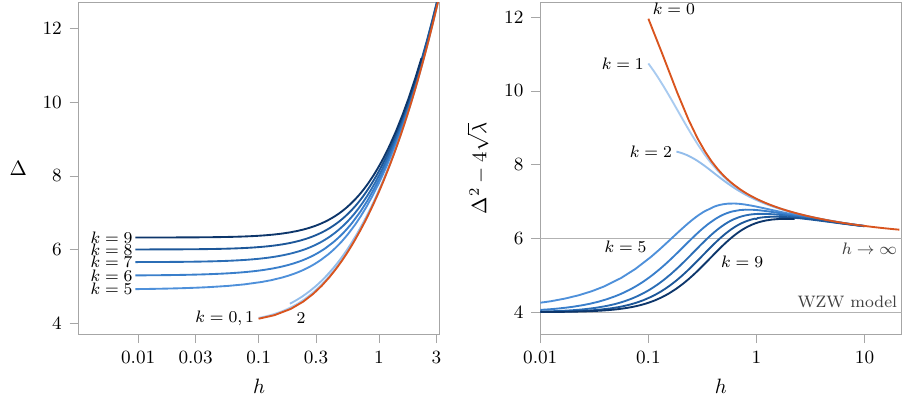}
\caption{The energy of the state with $S=J=2$, $K=0$ from weak to strong coupling, for pure R-R flux ($k=0$, orange) and with NS-NS flux (blue, darker for larger $k$). The lines join the numerical solutions of the curve, found with the methods of section~\ref{sec:numerics} and appendix~\ref{app:smallh}.
Left: $\Delta$ for $k=0,1,2$ and $5,\dots,9$. Right: the same data after subtracting the leading term $4\sqrt\lambda$ from $\Delta^2$, also for $k=3,4$ at $h\ge2$. The horizontal lines mark the limiting values at fixed $k$ as $h\to0$ and $h\to\infty$.}
\label{fig:deltah}
\end{figure}

Figure~\ref{fig:deltah} shows the energy of the $S=J=2$ P-state as a function of $h$ for several $k$. Table~\ref{tab:delta} gives selected values.

\begin{table}[!htbp]
\centering
\begin{tabular}{r|l|l|l}
$h$ & $k=1$ & $k=5$ & $k=8$\\ \hline
2 & 10.360835776390404 & 10.448629100823196 & 10.586475741162785\\
4 & 14.409239924559750 & 14.441608230681001 & 14.493740240080547\\
6 & 17.551390530951468 & 17.569248763276771 & 17.598152163794413\\
8 & 20.211882055836776 & 20.223558901804289 & 20.242490664188357\\
10 & 22.561229217229151 & 22.569617729002949 & 22.583229133158397
\end{tabular}
\caption{The energy $\Delta$ of the state with $S=J=2$, $K=0$, rounded to 15 decimals. We estimate the error of the solutions to be of order $10^{-20}$.}
\label{tab:delta}
\end{table}

We see from the left panel that curves for different $k$ are well separated at small $h$. At large $h$ the curves nearly coincide. The right panel of figure~\ref{fig:deltah} shows what remains of $\Delta^2$ after subtracting $4\sqrt\lambda$. For $k\ge5$ the remainder starts at $4$ and tends to $6$ as $h$ grows.

To vary $\lambda$ at fixed $q$ we keep the ratio $h/k$ constant for $k>0$. We also solved the curve for other P-states to study how the strong-coupling expansion depends on $S$, $J$ and $q$. Further numerical details are given in appendix~\ref{app:numerics}.

\subsubsection{The small-\texorpdfstring{$h$}{h} limit}\label{sec:Psmall}

For the P-state with $S=J=2$ the numerical results in figure~\ref{fig:deltah} suggest that $\Delta$ approaches $2\sqrt{k+1}$ as $h\to0$ for $k=5,\dots,9$. The rate of approach varies considerably with $k$.
The identification proposed in section~\ref{sec:wzwcomparison} predicts the limiting energy of a P-state to be $\Delta_0=\sqrt{2Sk+J^2}$. The expansion requires $\sigma=k-\Delta_0>0$, or equivalently $k>S+\sqrt{S^2+J^2}$. For non-integer $\sigma$ the leading corrections to $\Delta$ take the form
\begin{equation}\label{eq:twoterms}
 \Delta=\Delta_0+C\Big(\frac{2\pi h}k\Big)^{2\sigma}+a_2h^2+\dots .
\end{equation}
The analytic expressions for $C$ and $a_2$ are given in \eqref{eq:Cgen} and \eqref{eq:a2gen}, respectively, and apply to the entire family of P-states. For positive integer $\sigma$ the two types of corrections can mix, giving rise to a term of order $h^{2\sigma}\log h$.

Here we test these predictions for $S=J=2$. In this case $\sigma=k-2\sqrt{k+1}$, which is positive for integer $k\ge5$. The fractional power dominates for $k=5,6$, whereas the $h^2$ term dominates for $k\ge7$. Among the values shown in table~\ref{tab:wzw}, only $k=8$ gives integer $\sigma$. Here $\sigma=2$ and the logarithm first appears at order $h^4\log h$, so we retain only the $h^2$ term in the comparison.

\begin{table}[t]
\centering\small
\setlength{\tabcolsep}{4pt}
\begin{tabular}{r|l|l|l|c|l|l}
$k$ & $\;\;\sigma$ & $\quad C$ & $\quad a_2$ & $h$ & numerical & eq.~\eqref{eq:twoterms}\\ \hline
5 & 0.101 & $0.0059104322$ & $-5.5151654749$ & $1.0\cdot10^{-10}$ & $6.562\cdot10^{-5}$ & $5.905\cdot10^{-5}$\\
6 & 0.708 & $4.8123737448$ & $-23.0885228202$ & $1.0\cdot10^{-6}$ & $1.614923\cdot10^{-8}$ & $1.614919\cdot10^{-8}$\\
7 & 1.343 & $-170.21434487$ & $\phantom{-}22.7351567507$ & $1.0\cdot10^{-6}$ & $2.2725447\cdot10^{-11}$ & $2.2725447\cdot10^{-11}$\\
8 & 2 & \quad-- & $\phantom{-2}8.4909532508$ & $\simeq 3.8\cdot10^{-4}$ & $1.21947\cdot10^{-6}$ & $1.21954\cdot10^{-6}$\\
9 & 2.675 & $46606.415716$ & $\phantom{-2}5.3414608565$ & $5.0\cdot10^{-6}$ & $1.3353652\cdot10^{-10}$ & $1.3353652\cdot10^{-10}$
\end{tabular}
\caption{The energy of the state with $S=J=2$, $K=0$ near $h=0$. The coefficients $C$ and $a_2$ are from their analytic expressions in ~\eqref{eq:Cgen} and~\eqref{eq:a2gen}. The last two columns compare $\Delta-2\sqrt{k+1}$ for the numerical solution with the smallest $h$ and for the two contributions in \eqref{eq:twoterms}. For $k=8$ we give $h$ to two significant digits and retain only the $a_2h^2$ term.}
\label{tab:wzw}
\end{table}

Table~\ref{tab:wzw} shows excellent agreement between the numerical solutions and the analytic predictions for $k=6,\dots,9$. For $k=5$ the approach to the limiting energy is particularly slow, as the leading correction is proportional to $h^{0.202\ldots}$. Even at $h=10^{-10}$ higher-order corrections are still appreciable.

\subsubsection{The strong-coupling expansion}\label{sec:strong}

At large $\lambda$ and fixed $q$ we find that the numerical energies of the P-states are well described by an expansion in powers of $\lambda^{-1/4}$ with leading term $\sqrt{2S}\,\lambda^{1/4}$. The ansatz we use for the fits takes a simpler form when written in terms of $\Delta^2$,
\begin{equation}\label{eq:Dsq}
 \Delta^2=2S\sqrt\lambda+J^2+(1-q^2)\bigg[\frac{3S^2}2-2S+\sum_{n\ge1}\frac{f_n(q^2)}{\lambda^{n/4}}\bigg] .
\end{equation}
The coefficients $f_n$ depend on $S$ and $J$. At fixed $k$, $q\to0$ as $h\to\infty$, so $\Delta^2-2S\sqrt\lambda$ tends to $J^2+\frac32 S^2-2S$. For $S=J=2$ this gives the limiting value $6$ in figure~\ref{fig:deltah}. At $q=1$ the factor $1-q^2$ ensures that \eqref{eq:Dsq} reproduces the small-$h$ result $\Delta^2=2Sk+J^2$ of section~\ref{sec:Psmall}.

For each P-state we fit the numerical energies at fixed $q$ to a series in $\lambda^{-1/4}$. In particular, we leave the coefficient of $\lambda^{-3/4}$ in $\Delta$ free, which allows us to extract $f_2$ at each $q$. Writing $\zeta_n=\zeta(n)$, we find that the fits are consistent with
\begin{equation}\label{eq:f12}
\begin{aligned}
 f_1={}&\sqrt{2S}\,J ,\\
 f_2={}&(S-1)J^2-\frac38S^3+\Big(1-\frac32\zeta_3\Big)S^2-\frac S4+q^2\Big[\frac{27}8S^3-\Big(8-\frac{15}2\zeta_3\Big)S^2+\frac{13}4S\Big] .
\end{aligned}
\end{equation}
For $S=J=2$ this is $f_1=4$ and $f_2=\frac92-6\zeta_3+q^2(\frac32+30\zeta_3)$. The fitted coefficient of $\lambda^{-3/4}$ in $\Delta$ agrees with \eqref{eq:f12} to $10^{-20}$ at three nonzero values of $q$.

For the other five P-states the coefficient of $\lambda^{-3/4}$ agrees with \eqref{eq:f12} for both values of $q$ shown in table~\ref{tab:states}. The precision is lower for larger $S$, where the coefficients of the expansion grow faster.

\paragraph{Comparison with string field theory.}
The $q$-dependence of $f_2$ in \eqref{eq:f12} agrees with the prediction of string field theory~\cite{ACNZ}.\footnote{The dimension in~\cite{ACNZ} is that of another member of the multiplet and is smaller than our $\Delta$ by one.} String field theory independently determines the coefficient of $q^2$ in $f_2$, while the constant term requires input from the pure R-R spectrum.\footnote{Equation~(18) of~\cite{EGST} (arXiv versions 1 and 2) interchanges $c_2$ and $c_3$ of \eqref{eq:RRorder}. The numerical fit in eq.~(16) has them in the correct order. The misprint propagated to~\cite{ACNZ}.}

\begin{table}[t]
\centering
\begin{tabular}{c|c|c|c|c}
 & \multicolumn{2}{c|}{$h/k=\frac12$} & \multicolumn{2}{c}{$h/k=\frac14$}\\
$(S,J)$ & $\lambda^{-3/4}$ & $\lambda^{-1}$ & $\lambda^{-3/4}$ & $\lambda^{-1}$\\ \hline
$(2,3)$ & $1\cdot10^{-12}$ & $2\cdot10^{-10}$ & $7\cdot10^{-14}$ & $1\cdot10^{-11}$\\
$(2,4)$ & $5\cdot10^{-13}$ & $9\cdot10^{-11}$ & $9\cdot10^{-15}$ & $2\cdot10^{-12}$\\
$(4,2)$ & $1\cdot10^{-10}$ & $2\cdot10^{-8}$ & $5\cdot10^{-13}$ & $1\cdot10^{-10}$\\
$(4,3)$ & $9\cdot10^{-11}$ & $2\cdot10^{-8}$ & $3\cdot10^{-13}$ & $7\cdot10^{-11}$\\
$(6,2)$ & $1\cdot10^{-7}$ & $2\cdot10^{-5}$ & $1\cdot10^{-8}$ & $2\cdot10^{-6}$
\end{tabular}
\caption{Test of the dependence on $S$ and $J$. We leave the coefficients of $\lambda^{-3/4}$ and $\lambda^{-1}$ in $\Delta$ free. The table shows the absolute difference between the result and the values which follow from $f_2$ in \eqref{eq:f12} and $f_3$ in \eqref{eq:f3gen}.}
\label{tab:states}
\end{table}

\subsubsection{Higher orders and predictions}\label{sec:Phigher}

For the $S=J=2$ P-state and the states in table~\ref{tab:states}, we leave the coefficient of $\lambda^{-1}$ in $\Delta$ free in each fit. The results suggest the following expression for general $S$ and $J$,
\begin{equation}\label{eq:f3gen}
 f_3=\frac{J}{\sqrt{2S}}\bigg[\frac{J^2}2+\frac{S^2}4+q^2\Big(\frac{15}4S^2-4S\Big)\bigg] .
\end{equation}

Extending the pattern observed for $f_1$, $f_2$ and $f_3$, we assume that $f_n$ is a polynomial in $q^2$ of degree $\lfloor n/2\rfloor$. For $S=J=2$ the fits at three nonzero values of $q$ then determine the quadratic polynomials $f_4$ and $f_5$. Expressing their coefficients as rational combinations of products of odd zeta values, we conjecture
\begin{equation}\label{eq:f345}
\begin{aligned}
 f_3={}&3+7q^2 ,\\
 f_4={}&\frac32\zeta_3+15\zeta_5+q^2\big(16-39\zeta_3-210\zeta_5\big)+q^4\Big(2+\frac{115}2\zeta_3+315\zeta_5\Big) ,\\
 f_5={}&-\frac{27}8+6\zeta_3+q^2\Big(\frac{81}4-96\zeta_3\Big)+q^4\Big(\frac{117}8+130\zeta_3\Big) .
\end{aligned}
\end{equation}
The pure R-R data provide an independent check of $f_4$ and $f_5$ at $q=0$. For the cubic polynomials $f_6$ and $f_7$ we use these data as a fourth input. At $226$ points excluded from the fits, the expansion through $f_7$ reproduces $\Delta$ to within $4\cdot10^{-5}$.

In appendix~\ref{app:strong} we collect our conjectures for $f_4$ through $f_7$. We give $f_4$ and $f_5$ for $S=2,4$ and arbitrary $J$, together with a proposed extension to general $S$, and $f_6$ and $f_7$ for $S=J=2$.

Our numerical fits suggest a pattern in the coefficients of the highest zeta values. In terms of the Legendre polynomials $P_n$ we find
\begin{equation}\label{eq:legendre}
 f_2\ni S^2\,\zeta_3\,P_3'(q) ,\qquad\qquad f_4\ni S^3\,\zeta_5\,P_5'(q) .
\end{equation}
The first relation follows from \eqref{eq:f12}. The second is a conjecture for general $S$ based on the fits at $S=2,4$. For $S=J=2$ we assume that this pattern extends to $f_6$, giving the contribution $18\zeta_7 P_7'(q)$.

\subsubsection{Connecting the two limits}\label{sec:Plimits}

We can further test our conjectures for the strong-coupling coefficients by comparing with the small-$h$ expansion discussed in section~\ref{sec:Psmall}. At $q=1$ the factor $1-q^2$ in \eqref{eq:Dsq} makes all the $f_n$ drop out of the energy. Their values $f_n(1)$ nevertheless enter the coefficient $a_2$ of the first correction away from pure NS-NS flux at large $k$.

Indeed, for large $k$ the coupling $\lambda=k^2+(4\pi h)^2$ remains large even as $h\to0$. Since $1-q^2=16\pi^2h^2/k^2+\mathcal O(h^4)$, expanding \eqref{eq:Dsq} at fixed $k$ and matching the terms of order $h^2$ in $\Delta^2$ with those obtained from \eqref{eq:twoterms} gives
\begin{equation}\label{eq:a2largek}
 \frac{k^2a_2}{8\pi^2}\sqrt{2Sk+J^2}=Sk+\frac{3S^2}2-2S+\sum_{n\ge1}\frac{f_n(1)}{k^{n/2}} .
\end{equation}
We evaluate the left-hand side using the analytic expression \eqref{eq:a2gen} for $a_2$ and extract the coefficients $f_n(1)$ numerically from its large-$k$ expansion. This provides an independent test of the extrapolation to $q=1$, since the fits used mixed-flux data with $q^2<0.12$ and did not use the values at $q=1$.

For $S=J=2$ the values of $f_3(1),\dots,f_7(1)$ extracted from the large-$k$ expansion of $a_2$ agree with our conjectured expressions to more than $40$ digits. We find the same agreement for $f_3$ at $S=2,4,6$ and for $f_4,f_5$ at $S=2,4$, in each case for $J=2,3,4$.

\subsection{The leading Regge and pulsating states}\label{sec:poleresults}

Besides the P-states, we consider two families studied in~\cite{FGJ,HNR,CCY} and more recently in string field theory~\cite{ACNZ}. We focus on the simplest state on the leading Regge trajectory and on the pulsating state $\Xi$. The standard map \eqref{eq:powers} relates their charges $(S,J,K)=(3,1,1)$ and $(1,1,1)$, respectively, to the large-$u$ asymptotics of the Q-functions.

These two states appear to require a modification of the analytic conditions imposed on the P-states. For the P-states the $\mathbf P$-functions have a finite nonzero limit at each branch point. Following section~\ref{sec:poles}, we relax this condition and conjecture that for both states
\[
 \mathbf P\sim (u-u_*)^{-1/4}
\]
at each branch point $u_*$ in the normalisation $r=1$. For pure R-R flux at strong coupling, the $\mathbf Q$-functions found in~\cite{Drukker:2026} for the leading Regge trajectory have the same power $(u-2h)^{-1/4}$ at the branch point.

\begin{figure}[t]
\centering
\includegraphics[width=\textwidth]{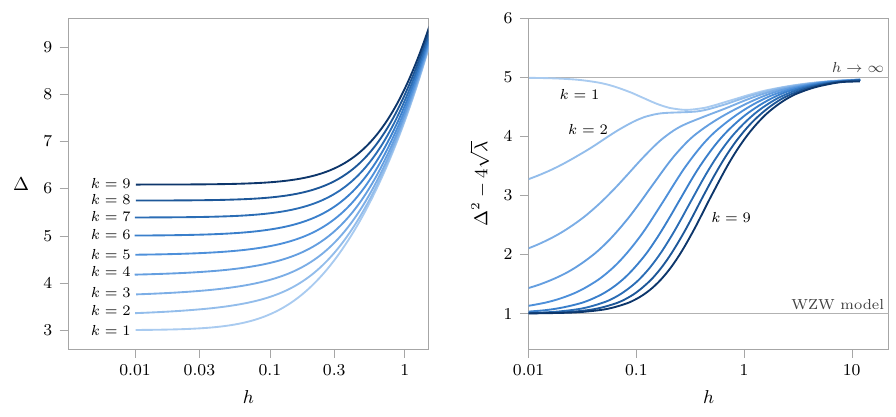}
\caption{The energy of the leading Regge state for $k=1,\dots,9$ (darker for larger $k$), to be compared with figure~\ref{fig:deltah}. The lines join the numerical solutions of the curve with the condition \eqref{eq:rpole}. Left: $\Delta$. Right: the same data after subtracting $4\sqrt\lambda$ from $\Delta^2$. The horizontal lines mark the limits $1$ as $h\to0$ for $k\ge5$ and $5$ as $h\to\infty$ at fixed $k$.}
\label{fig:deltaregge}
\end{figure}

\begin{figure}[t]
\centering
\includegraphics[width=\textwidth]{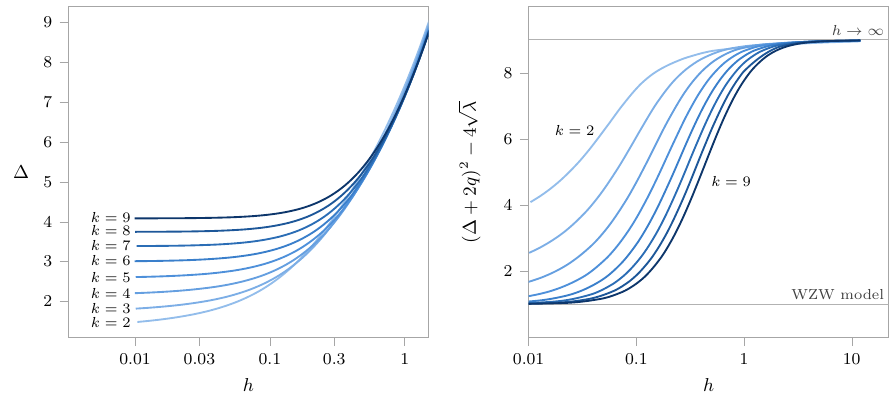}
\caption{The energy of the pulsating state $\Xi$ for $k=2,\dots,9$, in the same notation as in figure~\ref{fig:deltaregge}. The right panel shows $(\Delta+2q)^2-4\sqrt\lambda$, which tends to $1$ as $h\to0$ for $k\ge5$ and to $9$ as $h\to\infty$ at fixed $k$.}
\label{fig:deltapulsating}
\end{figure}

Figures~\ref{fig:deltaregge} and~\ref{fig:deltapulsating} show the numerical QSC energies for the leading Regge state at $k=1,\dots,9$ and for the pulsating state at $k=2,\dots,9$, respectively. To compare the two states we define
\[
 \widehat\Delta=
 \begin{cases}
 \Delta & \text{for the leading Regge state},\\
 \Delta+2q & \text{for the pulsating state $\Xi$}.
 \end{cases}
\]
The right panels show $\widehat\Delta^2-4\sqrt\lambda$. This combination has the same limit for both states at small $h$ for $k\ge5$ and isolates the first correction at large $h$.

\paragraph{The small-$h$ limit.}
We assume that in the small-$h$ expansion the same powers of $h$ occur for the singular solutions as do in the non-singular solutions of the previous subsection. For $k=5,\dots,9$ we fitted both energies to
\[
 \Delta(h)=\Delta(0)+C\Big(\frac{2\pi h}{k}\Big)^{2\sigma}+a_2h^2+\dots\,,
 \qquad \sigma=k-\sqrt{4k+1}\,,
\]
leaving $\Delta(0)$ and both coefficients free. At $k=5$ the fractional power dominates the $h^2$ term. At $k=6$ the powers coincide, so we used $h^2\log h$ and $h^2$ as the two fit terms.

For both states the extrapolated energies agree with the WZW values~\cite{FGJ,HNR,CCY}
\begin{equation}\label{eq:poleWZW}
 \text{leading Regge:}\quad \Delta\big|_{h=0}=\sqrt{4k+1} ,\qquad\qquad
 \Xi:\quad \Delta\big|_{h=0}=\sqrt{4k+1}-2 ,
\end{equation}
where $\Delta$ is larger by one than the dimension of the superconformal primary.

The relative difference from \eqref{eq:poleWZW} is below $10^{-5}$ for both states throughout this range of $k$ and below $4\cdot10^{-8}$ at $k=5$. Since $q\to1$ and $\sqrt\lambda\to k$ as $h\to0$, both energies in \eqref{eq:poleWZW} give $\widehat\Delta^2\to4k+1$. For $k\le4$ we have $\sigma<0$ and the same extrapolation does not apply.

We used the limiting energies to identify the two solutions. As an independent test of the conjectured branch point behaviour, we extracted $a_2$ in separate fits at $k=7,9$ (see appendix~\ref{app:polefits}). For $\Xi$ we converted the $n=1$, $j_0=0$ results in table~1 of~\cite{CCY} to our normalisation. We extended this numerical comparison to the leading Regge state by evaluating the finite-$k$ expression of~\cite{ACNZ} at $k=7,9$. As shown in table~\ref{tab:polesmall}, the QSC fits agree with the string field theory results for both states.

\begin{table}[t]
\centering
\begin{tabular}{l|c|l|l}
state & $k$ & $a_2$, string field theory & $a_2$, curve\\ \hline
leading Regge & 7 & 15.6625224 & 15.6625224\\
leading Regge & 9 & 5.383904 & 5.384\\
$\Xi$ & 7 & 37.8154 & 37.81(1)\\
$\Xi$ & 9 & 11.3834 & 11.38(1)
\end{tabular}
\caption{The coefficient $a_2$ of $h^2$ in the energy from second-order perturbation theory around the WZW model and from a fit to the numerical solutions of the QSC.}
\label{tab:polesmall}
\end{table}

\paragraph{The large-$h$ limit.}
We analyse both states using the same expansion for the quantity plotted in the right panels of figures~\ref{fig:deltaregge} and~\ref{fig:deltapulsating},
\begin{equation}\label{eq:VSlarge}
 \widehat\Delta^2-4\sqrt\lambda
 = f_0(q)+\frac{f_1(q)}{\lambda^{1/4}}+\frac{f_2(q)}{\sqrt\lambda}+\dots\,.
\end{equation}
Here $f_n(q)$ denotes the full coefficient at each order, including any factor of $1-q^2$ extracted in \eqref{eq:Dsq}. For each state we fitted the QSC energies at several values of $k$ simultaneously, taking $f_0$ to be linear in $q^2$. For the leading Regge state we used an expansion in integer powers of $1/\sqrt\lambda$, so $f_1=0$ by assumption. For $\Xi$ a free fit gives $-1.99993(20)$ for the coefficient of $q$ in $\Delta$, consistent with the shift used in $\widehat\Delta$. We then fixed the shift to $2q$ and fitted $f_1$ as an odd cubic polynomial in $q$.

\begin{table}[t]
\centering
\begin{tabular}{l|c|c|c}
State & Coefficient & QSC fit & String field theory~\cite{ACNZ} \\ \hline
Leading Regge & $f_0(q)$ & $5-4q^2$ & $1+4(1-q^2)$ \\
 & $f_1(q)$ & $0$ (assumed) & $0$ \\ \hline
$\Xi$ & $f_0(q)$ & $9.0000(3)-8.00(7)q^2$ & $1+8(1-q^2)$ \\
 & $f_1(q)$ & $14.00(5)q-13(4)q^3$ & $14q(1-q^2)$
\end{tabular}
\caption{The first two coefficients in \eqref{eq:VSlarge}. The numbers in parentheses bound the variation of the fit described in appendix~\ref{app:polefits}. For the leading Regge state both coefficients of $f_0$ agree with the predicted values to at least ten digits.}
\label{tab:Xistrong}
\end{table}

Table~\ref{tab:Xistrong} compares the fits with string field theory~\cite{ACNZ}. At fixed $k$ we have $q\to0$ as $h\to\infty$, giving the two limiting values $f_0(0)=5$ and $9$ seen in the figures. At $q=1$ both states have $f_0(1)=1$ and $f_1(1)=0$, as expected from \eqref{eq:poleWZW}. For the leading Regge state, an R-symmetry singlet, the result for $f_0$ also follows from the bootstrap of the $\mathrm{AdS}_3\times\mathrm{S}^3$ Virasoro--Shapiro amplitude~\cite{ChesterZhong,JiangZhong,ACNZ2}.

For the leading Regge state the precision of the QSC data allows us to go one order further. Fitting $f_2$ as a quadratic polynomial in $q^2$, we find
\[
 f_2(q)\simeq-5.212341419+47.27404851q^2-42.0617071q^4\,.
\]
Recognising these coefficients as rational combinations of $1$ and $\zeta(3)$, we conjecture
\begin{equation}\label{eq:VSnext}
 f_2(q)=2-6\zeta(3)+\big(4+36\zeta(3)\big)q^2-\big(6+30\zeta(3)\big)q^4 .
\end{equation}
The numerical solutions at $k=9$ provide an independent check of the full fit. The absolute difference between the predicted and numerical values of $\Delta$ is below $2\cdot10^{-7}$ at $h=2$ and $2\cdot10^{-15}$ at $h=12$.

String field theory fixes two combinations of the coefficients at $q=1$~\cite{ACNZ}. The polynomial in \eqref{eq:VSnext} vanishes there and its derivative with respect to $q^2$ is $-8-24\zeta(3)$, in agreement with both predictions. At $q=0$ our fit independently reproduces the value $2-6\zeta(3)$ that we conjectured from the numerical solutions at $k=0$.

\section{The WZW limit}\label{sec:WZW}

In the limit $h\to0$ at fixed $k$, the curve simplifies. We conjecture that this is the limit of pure NS-NS flux, where the string spectrum is that of a WZW model, as the numerical results of section~\ref{sec:weakstrong} suggest for several states. The curve simplifies in this limit, because the two branch points $x=\xi$ and $x=-\frac1\xi$ move far apart and we can solve it near each of them separately. For the $S=J=2$ P-state the energy follows from fitting the two solutions together. We then give the first corrections in $h$, tested in section~\ref{sec:Psmall}, and propose how the solutions correspond to WZW multiplets.

\subsection{The curve at small $h$}\label{sec:smallhcurve}

\begin{figure}[t]
\centering
\begin{tikzpicture}[scale=.5]
\begin{scope}
 \draw[gray!50] (-6.6,-5) rectangle (6.6,2.6);
 \draw[longleft] (-6.6,-2.5)--(-3.92,-2.5); \draw[longright] (3.92,0)--(6.6,0); \draw[glueline] (-3.92,-2.5)--(3.92,0);
 \fill (-3.92,-2.5) circle (3.4pt) (3.92,0) circle (3.4pt);
 \node[above] at (3.92,.1) {\scriptsize $B$}; \node[below] at (-3.92,-2.6) {\scriptsize $-B-\frac{ik}2$};
 \node at (-1.5,1.4) {\scriptsize $\mathbf{Q}_i^{\downarrow}(u)$}; \node at (2.2,-3.6) {\scriptsize $G_i{}^{\dot j}\mathbf{Q}_{\dot j}^{\uparrow}(u+\frac{ik}2)$};
 \node at (0,3.2) {\small $h=2$};
\end{scope}
\begin{scope}[xshift=15cm]
 \fill[yellow!35] (-2.69,-2.5) rectangle (2.69,0); \draw[gray!50] (-6.6,-5) rectangle (6.6,2.6);
 \draw[longleft] (-6.6,-2.5)--(2.69,-2.5); \draw[longright] (-2.69,0)--(6.6,0);
 \fill (2.69,-2.5) circle (3.4pt) (-2.69,0) circle (3.4pt);
 \node[above] at (-2.69,.1) {\scriptsize $B$}; \node[below] at (2.69,-2.6) {\scriptsize $-B-\frac{ik}2$};
 \node at (2.6,1.3) {\scriptsize $x>0$ on this wall}; \draw[->,gray] (2.2,.95)--(1.5,.15);
 \node at (-2.6,-3.9) {\scriptsize $x<0$ on this wall}; \draw[->,gray] (-2.2,-3.5)--(-1.5,-2.65);
 \node at (-4.7,-1.25) {\scriptsize outer end}; \node at (4.6,-1.25) {\scriptsize inner end};
 \draw[->,thick] (-1.1,-1.95)--(-1.1,-.95) node[midway,right] {\scriptsize $u\to u+i$};
 \node at (0,3.2) {\small $h=0.01$};
\end{scope}
\end{tikzpicture}
\caption{The long cut of $\check{\mathbf Q}_i$ in the $u$-plane at $k=5$. As $B$ becomes negative, the two parts of the cut form a channel (yellow).}
\label{fig:channel}
\end{figure}
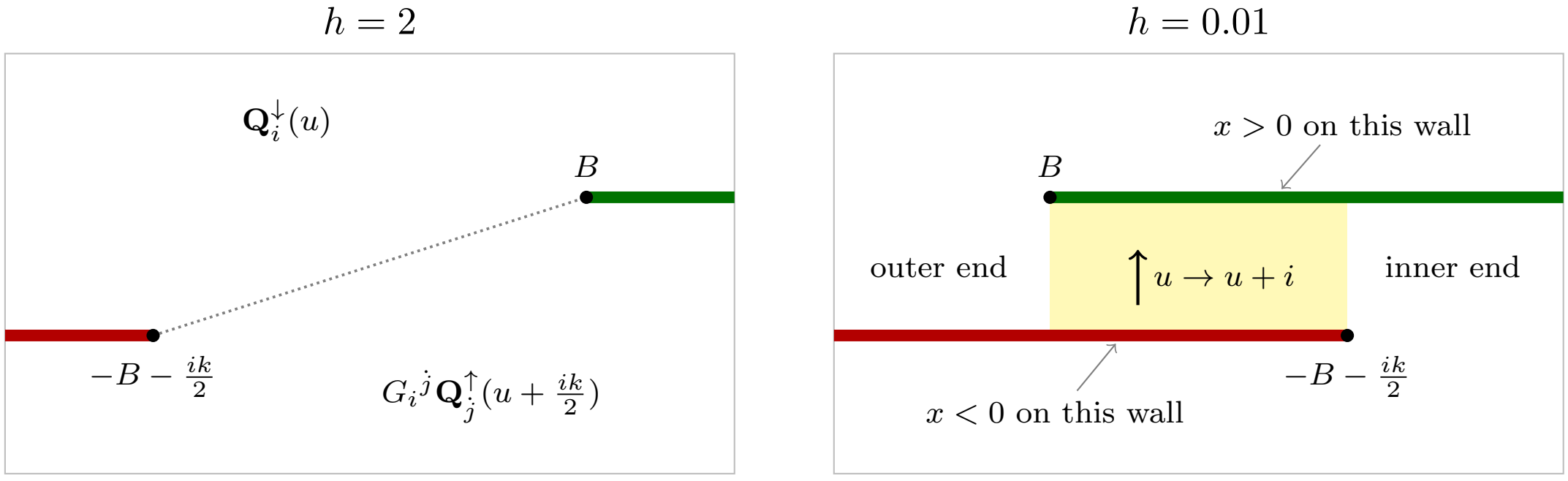

As $h\to0$ at fixed $k>0$, \eqref{eq:branchpoints} and \eqref{eq:Bdef} give
\begin{equation}\label{eq:smallB}
 \xi\simeq\frac{k}{2\pi h} ,\qquad\qquad B\simeq-\frac{k}{2\pi}\Big(\log\frac{k}{2\pi h}-1\Big) .
\end{equation}
For $B<0$ the two parts of the long cut \eqref{eq:longcuts} overlap and form a channel of width $k/2$ and length $-2B$, see figure~\ref{fig:channel}. Inside it the terms $hx$ and $h/x$ in the Zhukovsky map \eqref{eq:zhukovsky} are negligible,
\begin{equation}\label{eq:channelmap}
 u\simeq-\frac{k}{2\pi}\log x ,\qquad\qquad \frac{2\pi h}{k}\ll|x|\ll\frac{k}{2\pi h} ,
\end{equation}
and $u\to u+i$ rotates $x$ by the angle $-2\pi/k$. At the outer end, $|x|\sim\xi$, we have to keep $hx$.   At the inner end, $|x|\sim\frac1\xi$, we keep $h/x=h\dot x$, where $\dot x=1/x$ is the variable of the dotted wing, see \eqref{eq:xcheck}. In rescaled variables
\begin{equation}\label{eq:zdef}
\begin{aligned}
 z&=\frac{2\pi h}{k}\,x ,\qquad & u-B &\simeq \frac{k}{2\pi}\big(z-\log z-1\big) ,\\
 \dot z&=-\frac{2\pi h}{k}\,\dot x ,\qquad & -B-\frac{ik}{2}-u &\simeq \frac{k}{2\pi}\big(\dot z-\log\dot z-1\big) .
\end{aligned}
\end{equation}
The two ends are thus described by the same map, for the undotted and the dotted wing, respectively. It has a single branch point, at $z=1$ and $\dot z=1$.

For the $S=J=2$ P-state, we find numerically that $x^2\mathbf P_1$ approaches a common function of $z$ near the outer end as $h\to0$. Inside the channel, the $\check{\mathbf Q}$-functions approach pure powers,
\begin{equation}\label{eq:onewave}
 \check{\mathbf{Q}}_1\propto x^{\Delta/2} ,\qquad\qquad \check{\mathbf{Q}}_2\propto x^{-\Delta/2} .
\end{equation}
This suggests that at leading order in $h$ the two ends are connected only by the exponent $\Delta/2$. Solving the curve at each end separately gives two conditions on this exponent, and the energy is the value for which both hold. Here we sketch the main results of this method, postponing a detailed derivation.

\subsection{The energy of the simplest P-state at $h=0$}\label{sec:simplest}
Let us give our predictions for both coefficients in \eqref{eq:twoterms} for the P-states with $S=2n$, $J=2\nu$, $K=0$. For this family of states, for the energy $\Delta_0$ at zero coupling we found
\begin{equation}\label{eq:d0}
 \boxed{\Delta_0=2\sqrt{k n+ \nu^2}} .
\end{equation}
Below, we also use $d\equiv \Delta_0/2$.

We now give our predictions for both coefficients in \eqref{eq:twoterms} for these P-states, 
leaving their derivation to a forthcoming publication. The simplest state has $n=\nu=1$. For non-integer $\sigma$ the coefficient $C$ contains the reflection factors $\varrho$ and $\dot\varrho$ of the outer and inner end,
\begin{equation}\label{eq:Cgen}
 C=\frac{(kn\,\mathcal A)^2k^{2\sigma}}{4d^3}\,\frac{\Gamma(1-\sigma)}{\Gamma(1+\sigma)}\,\varrho\,\dot\varrho ,\qquad
 \mathcal A=\frac{\Gamma(1+\frac{2d}k)}{\Gamma(1-\frac{2d}k)}\,\prod_{\pm}\frac{\Gamma(1-\frac{d\pm\nu}k)}{\Gamma(1+\frac{d\pm\nu}k)} .
\end{equation}
For $S=J=2$ these factors are
\begin{equation}\label{eq:Rsimple}
 \varrho=\frac{(d-2)(d+1)}{d-1} ,\qquad\qquad \dot\varrho=\frac{d\,(11d^2+2d-1)}{k(2d+1)^2} .
\end{equation}
The coefficient of $h^2$ also combines both ends. With $\theta=\pi/k$ it is
\begin{equation}\label{eq:a2gen}
 a_2=\frac{\theta\,(\cos2d\theta-\cos2\nu\theta)}{d\,\sin\theta}\left[\frac{\cos\theta-\cos2d\theta}{\cos\theta-\cos2\nu\theta}\,\mathcal T_-\dot{\mathcal T}_-
 -\frac{\cos\theta+\cos2d\theta}{\cos\theta+\cos2\nu\theta}\,\mathcal T_+\dot{\mathcal T}_+\right] ,
\end{equation}
where $\mathcal T_\pm$ and $\dot{\mathcal T}_\pm$ denote sums associated with the outer and inner ends of the channel, respectively. We defer their explicit expressions and the general reflection factors to a forthcoming publication. We test the predictions for $S=J=2$ in table~\ref{tab:wzw} and figure~\ref{fig:smallhE}.

\subsection{A conjecture for P-states}\label{sec:wzwcomparison}

For P-states with $S=2n$, $J=2\nu$ and $K=0$, the limiting energy \eqref{eq:d0} gives
\begin{equation}\label{eq:massQSC}
 d^2=kn+\nu^2 .
\end{equation}
For an unflowed discrete representation with no momentum or winding on T$^4$, the WZW mass-shell condition relates the ground-state spins $j$ and $j'$ to the excitation level $N$ in the same way~\cite{MO,Raju,FGJ,DS},
\begin{equation}\label{eq:massshell}
 \big(j-\tfrac12\big)^2=kN+\big(j'+\tfrac12\big)^2 .
\end{equation}
We therefore conjecture that the P-state with $(S,J,K)=(2n,2\nu,0)$ corresponds to a WZW multiplet with
\begin{equation}\label{eq:dictionary}
 N=n,\qquad\qquad j'=\nu-\tfrac12,\qquad\qquad j=d+\tfrac12 .
\end{equation}

We propose that the superconformal primary of this multiplet has dimension $2d-1$. The QSC labels the state obtained by acting with two right-moving supercharges~\cite{EGST}, which raises the dimension by one. Thus
\begin{equation}\label{eq:wzwenergy}
 \Delta_0=2d=\sqrt{2Sk+J^2} .
\end{equation}
For $S=J=2$ this is \eqref{eq:d0}. For $S=4$ and $6$ the identification is supported by the agreement of $a_2$ with the strong-coupling coefficients in \eqref{eq:a2largek}.

The identification also explains when the two ends decouple. The distance of $j$ to its upper bound in a discrete representation~\cite{MO,FGJ} is
\begin{equation}\label{eq:muj}
 \frac{k+1}{2}-j=\frac{k}{2}-d=\frac{\sigma}{2} .
\end{equation}
The reflection is thus suppressed precisely below this bound.

\subsection{A conjecture for the full WZW spectrum}\label{sec:fullWZW}

We conjecture that the mixed-flux QSC reproduces the full WZW spectrum as $h\to0$, once we allow the behaviour of the $\mathbf P$-functions at the branch points to depend on the state. The regularity condition of section~\ref{sec:analytic} then selects a subset of the WZW multiplets, which includes the P-states.

The leading Regge and pulsating states of section~\ref{sec:poleresults} are not in this subset. With $\mathbf P\sim(u-u_*)^{-1/4}$ at both branch points in the normalisation $r=1$, the numerical solutions reproduce their WZW energies \eqref{eq:poleWZW} and, as an independent test, the coefficients of $h^2$ in table~\ref{tab:polesmall}.

For the first Regge trajectory we also have an analytic candidate at $h=0$. 
We found a family of solutions with $S=2n+1$, $J=2\nu$, $K=1$ and $\Delta_0=2d$, with $d$ from \eqref{eq:massQSC}. For $J=1$ this is the leading Regge trajectory of~\cite{FGJ}. We assume that \eqref{eq:a2gen} still holds, with $J=1$ understood as the limit $\nu\to\frac12$. For $n=J=1$ and $k=7,9$ it then reproduces all digits of the string field theory results in table~\ref{tab:polesmall}. For $n=1,2,3$ and $J=1,\dots,4$ it also agrees with the large-$k$ result of~\cite{ACNZ} through order $k^{-3/2}$.

For some of the remaining multiplets we expect the $\mathbf P$-functions to oscillate at the branch points. In the normalisation $r=1$ they are then combinations of two powers $(u-u_*)^{\alpha_\pm}$ with imaginary exponents, and we conjecture that as $h\to0$
\begin{equation}\label{eq:oscillatoryExponents}
 \alpha_\pm=\pm\frac{i}{4}\sqrt{8m-1}\,,\qquad\qquad m=1,2,\ldots\,.
\end{equation}

We will present the relation between the allowed branch point behaviour and the WZW quantum numbers, together with a systematic comparison of the spectra and multiplicities, in a forthcoming publication.

\section{Conclusions}\label{sec:conclusions}

In this paper we have proposed an exact solution of the spectral problem for free strings on \AdSST{} with mixed flux. The WZW model was solved more than twenty-five years ago~\cite{MO}, but it sits at a single point of moduli space. The QSC gives the energies of string states at any value of the R-R coupling $h$ and for any integer NS-NS flux $k$, without relying on a small parameter in which to do perturbation theory. To our knowledge, the energies computed here are the first ones for non-protected string states with mixed flux at finite $h$.

The presence of mixed fluxes does not change the symmetry algebra, leaving the Q-system the same as in the R-R case~\cite{CGST,EV}. Instead, the gluing conditions between the left and right wings are modified. Behind its cut the function $x(u)$ is $ik$-periodic, and the $\mathbf{P}$-functions inherit this period. The cuts which lead to the other wing lie halfway between those which lead back to the same wing, see figure~\ref{fig:xtilde}. The two wings are therefore glued together with a shift of $u$ by half a period, $\frac{ik}2$. Once we take this shift into account, the gluing condition \eqref{eq:gluing0} is as simple as for pure R-R flux. The period also explains why $k$ is an integer. The Q-system itself is formulated with shifts of $u$ by $i$ as usual, and it is compatible with the period $ik$ only if $k$ is an integer. The gluing and quantisation of the flux thus have the same origin, the logarithm in the relation \eqref{eq:zhukovsky} between $u$ and $x$.

We have tested this proposal in two limits. As $h\to0$ we recovered the energy of the simplest P-state analytically and proposed a WZW interpretation of the P-states. In section~\ref{sec:fullWZW} we conjecture how the full spectrum may emerge from the analytic conditions at the branch points. At strong coupling our numerical results agree with string field theory~\cite{ACNZ}, and they have allowed us to conjecture several further orders of those expansions. For pure R-R flux the coefficients through order $\lambda^{-3/2}$ in $\Delta$ were computed very recently from the strong-coupling limit of the QSC~\cite{Drukker:2026}, and they agree with our results at $q=0$. With input from string field theory, the coefficients of $\lambda^{-3/4}$ and $\lambda^{-1}$ were also found there for mixed flux, again in agreement with ours. The two limits are related by \eqref{eq:a2largek}, which determines the strong-coupling coefficients at the point of pure NS-NS flux from the first correction at small $h$. For the state with $S=J=2$ the coefficients obtained in these two ways agree to more than $40$ digits.

The limit $h\to0$ is remarkable, because two very different ways to solve a string theory meet there. In AdS$_5$ and AdS$_4$ the QSC reduces at weak coupling to the perturbation theory of the dual  gauge theory. Instead, in AdS$_3$ it reduces to a string theory which is itself exactly solvable~\cite{MO,OSS}. Under the identification of section~\ref{sec:wzwcomparison}, the channel exponents obey the WZW mass-shell condition and the upper bound on the spin coincides with the condition for the two ends of the channel to decouple. We have preliminary evidence that the QSC also knows about the other sectors of the WZW model, and we will report on this elsewhere. 

The mixed-flux QSC also has features which were not seen before. In the earlier examples the coupling is a continuous parameter and $u$ is a rational function of $x$, while here the integer values of $k$ are selected by the equations themselves, and $u$ contains a logarithm. This suggests that the QSC applies to a much larger class of string backgrounds. A natural next case is AdS$_3\times$S$^3\times$S$^3\times$S$^1$ with mixed flux, since a QSC for pure R-R flux was proposed recently~\cite{CFPT,CEGS}. 

At strong coupling the new coefficients are combinations of zeta values with a simple dependence on the flux, see \eqref{eq:legendre}, which calls for an explanation in string theory. The more singular solutions of section~\ref{sec:poleresults} are of particular interest here. We conjectured that they include the leading Regge state, which is exchanged in the AdS$_3\times$S$^3$ Virasoro--Shapiro amplitude~\cite{ChesterZhong,JiangZhong,ACNZ2}. The QSC can therefore provide the data which are needed to find this amplitude at higher orders.

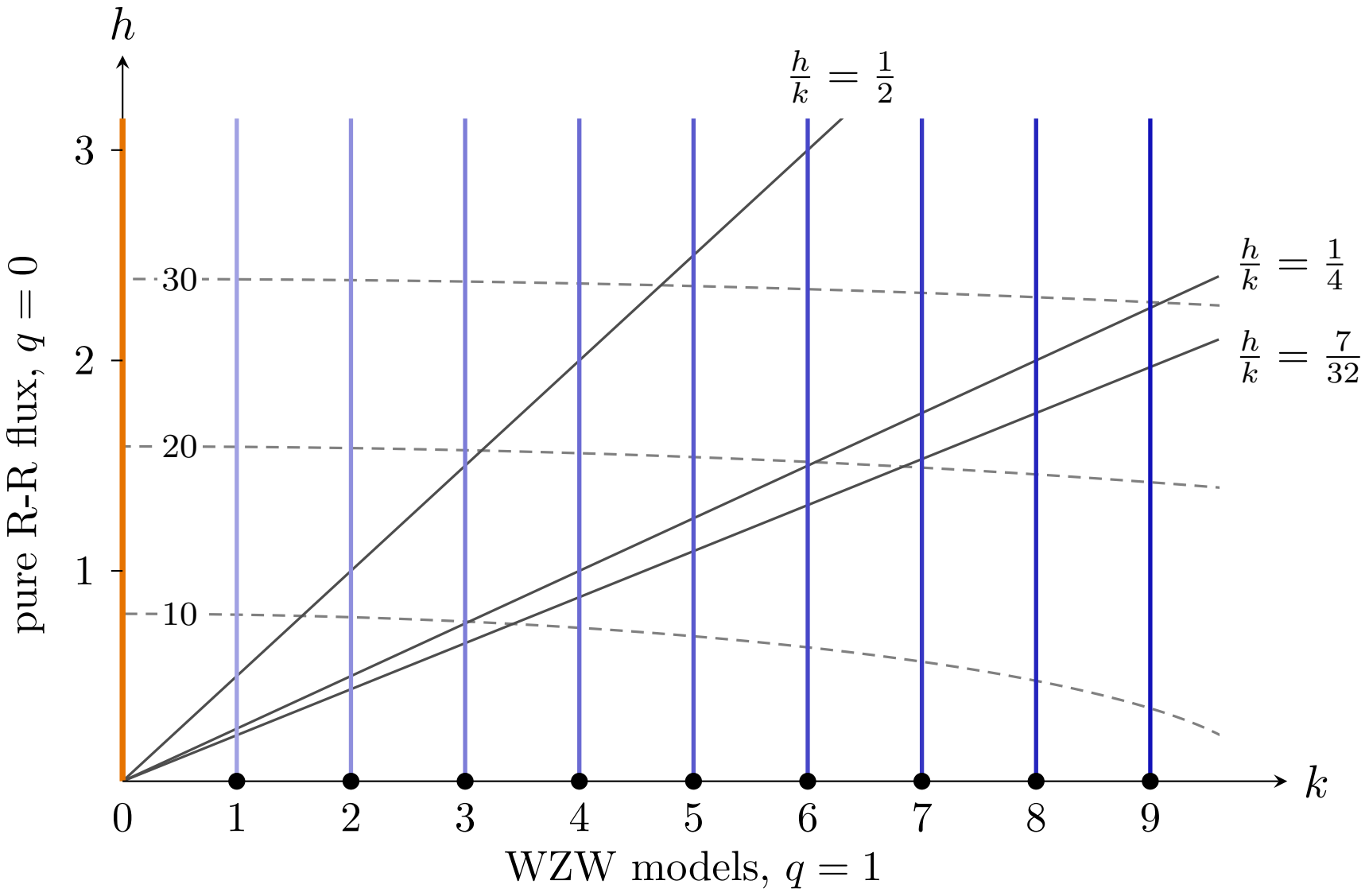
\begin{figure}[!htbp]
\centering
\begin{tikzpicture}[x=0.95cm,y=1.75cm,>=stealth]
\begin{scope}
\clip (0,0) rectangle (9.6,3.15);
\foreach \L in {10,20,30}
 \draw[gray,densely dashed,line width=0.6pt] plot[domain=0:90,samples=60] ({\L*cos(\x)},{\L*sin(\x)/12.566});
\foreach \s in {0.5,0.25,0.21875}
 \draw[black!70,line width=0.6pt] (0,0)--(9.6,{9.6*\s});
\end{scope}
\foreach \k in {1,...,9}{
 \pgfmathtruncatemacro\c{30+7*\k}
 \draw[line width=1pt,blue!70!black!\c!white] (\k,0)--(\k,3.15);}
\draw[line width=1.4pt,orange!90!black] (0,0)--(0,3.15);
\draw[->] (0,0)--(10.2,0) node[right] {$k$};
\draw[->] (0,3.15)--(0,3.45) node[above] {$h$};
\foreach \k in {1,...,9} \node[below] at (\k,-0.03) {\small$\k$};
\node[below] at (0,-0.03) {\small$0$};
\foreach \h in {1,2,3} \draw (0,\h)--(-0.1,\h) node[left] {\small$\h$};
\foreach \k in {1,...,9} \fill (\k,0) circle (2pt);
\foreach \L/\h in {10/0.795,20/1.591,30/2.387}
 \node[fill=white,inner sep=1pt] at (0.5,\h) {\scriptsize$\L$};
\node[above] at (6.3,3.15) {\small$\frac hk=\frac12$};
\node[right] at (9.6,2.46) {\small$\frac hk=\frac14$};
\node[right] at (9.6,2.02) {\small$\frac hk=\frac7{32}$};
\node at (5,-0.42) {\small WZW models, $q=1$};
\node[rotate=90] at (-0.85,1.6) {\small pure R-R flux, $q=0$};
\end{tikzpicture}
\caption{The parameters of the QSC. We solve the curve on the lines of fixed integer $k$ (blue, darker for larger $k$) and for pure R-R flux (orange), in the colours of figure~\ref{fig:deltah}. The points at $h=0$ are the WZW models. The dashed lines are lines of constant $\lambda$, labelled by the value of $\sqrt\lambda$. On the three black lines $q$ is constant, with $q\simeq0.16$, $0.30$ and $0.34$ from left to right, and on these we fit the strong-coupling expansion in section~\ref{sec:strong}. A line of fixed $k$ begins at a WZW model with $q=1$, and along it $\lambda\to\infty$ and $q\to0$ as $h\to\infty$.}
\label{fig:plane}
\end{figure}

Finally, our results open a new way to study the dual \CFT{}. Very little is known about its non-protected operators away from special points, such as the symmetric orbifold at $k=1$~\cite{GG,EGG}. In a background with NS-NS charges only, $h$ is a function of the R-R moduli~\cite{OSS}, which are exactly marginal deformations of the dual \CFT{}~\cite{AU}. The QSC therefore gives the planar dimensions of non-protected operators along a line in the moduli space, from the WZW model to the regime of supergravity, where the string tension is large and the flux is almost entirely R-R, see figure~\ref{fig:plane}. It would be very interesting to understand this dependence on $h$ directly in the \CFT{} generalising the proposal~\cite{OhlssonSax:2014jtq,Stefanski:2026dym,Stefanski:2026zwk,Stefanski:2026mjs}. In higher dimensions the dual theory was known first, and integrability was used to find its planar spectrum. In AdS$_3$ we may be able to go the other way, and use the exact spectrum to find out what the dual theory is.

\acknowledgments

We are grateful to F.~Chernikov, O.~Ohlsson~Sax, D.~Polvara, P.~Ryan, R.~Tateo, A.~Torrielli and D.~Volin for collaboration on related topics, and to O.~Aharony, S.~Chester, A.~Sen, A.~Tseytlin, K.~Zarembo and D.-l.~Zhong for discussions. BS is grateful to A.~Guerrieri for generously sharing his AI expertise.

AC and NP participate in the project HORIZON-MSCA-2023-SE-01-101182937-HeI. NP acknowledges support from the Italian Ministry of University and Research (MUR) under the FIS grant BootBeyond (CUP: D53C24005470001), and from the PRIN project ``2022ABPBEY'' CUP-E53D23002220006. This work was also partially supported by the INFN initiatives GAST, SFT and STEFI. The work of SE was conducted with funding awarded by the Swedish Research Council, Vetenskapsr{\aa}det, grant VR 2024-00598. The work of NG was supported by the Science and Technology Facilities Council (STFC) under the grant ST/X000753/1. BS and CT acknowledge funding support from an STFC Consolidated Grant `Theoretical Particle Physics at City, University of London' ST/T000716/1. This research was supported in part by the International Centre for Theoretical Sciences (ICTS) through the participation of BS in the program -- Worldsheet String Theory and String Field Theory 2026 (code: ICTS/WSTSFT2026/11).

BS is grateful to Anthropic and OpenAI for access to their models through the Claude Team plan for scientists and the ChatGPT for Academic Researchers programme. 
 \textbf{Statement on AI use. } AI tools have been used to test ideas, to perform and check computations, and to help with the editing of the manuscript. The authors take full responsibility for the content of the paper.
\newpage
\appendix
\section{The monodromy at the branch points and spin quantisation}
\label{app:GG}\label{app:trace}

In this appendix we derive the relation \eqref{eq:GGdot} between the
gluing matrices and the quantisation of the spin. Our starting point
is the analytic continuation of the $\mathbf P$-functions twice around
a branch point. We will furthermore initially assume that the $\mathbf{P}$ functions have a finite limit at their branch points $\pm B$, therefore describing the P states. It would be interesting generalising these arguments for states which do not satisfy this assumption.
\paragraph{The gluing of the $\mathbf P$-functions.}
Defining $Q^{a|i}\equiv\epsilon^{ab}\epsilon^{ij}Q_{b|j}$, we have $\mathbf P^a=Q^{a|i\pm}\,\mathbf Q_i$ by \eqref{eq:QQ}. Together with \eqref{eq:gluing0} this gives, on the gluing line from $-B-\frac{ik}2$ to $B$,
\begin{equation}\label{eq:Mdef}
 \mathbf P^a(u)=\mathcal M^a{}_{\dot b}(u)\,\mathbf P^{\dot b}\big(u+\tfrac{ik}2\big) ,\qquad
 \mathcal M^a{}_{\dot b}(u)=Q^{\downarrow\,a|i}\big(u-\tfrac i2\big)\,G_i{}^{\dot j}\,Q^\uparrow_{\dot b|\dot j}\big(u+\tfrac{ik}2-\tfrac i2\big) .
\end{equation}
Shifting the argument of $Q^\downarrow$ in \eqref{eq:Mdef} by $i$
gives a matrix which is regular along the entire gluing line,
including its endpoints:
\begin{equation}\label{eq:Ndef}
 \mathcal N^a{}_{\dot b}(u)=Q^{\downarrow\,a|i}\big(u+\tfrac i2\big)\,G_i{}^{\dot j}\,Q^\uparrow_{\dot b|\dot j}\big(u+\tfrac{ik}2-\tfrac i2\big) .
\end{equation}
The matrices $\mathcal M$ and $\mathcal N$ have a simple relation thanks to \eqref{eq:QQ}:
\begin{equation}
\mathcal M=U\mathcal N \quad \text{ with } U^a{}_b\equiv\delta^a_b+\mathbf P^a\mathbf P_b.\end{equation}
Since due to the constraint $\mathbf{P}_a\mathbf{P}^a=0$, $U^a{}_b\mathbf P^b=\mathbf P^a$, we can replace $\mathcal M$ by $\mathcal N$ in \eqref{eq:Mdef}. The functions with lower indices are glued with the inverse matrix, $\mathbf P_a(u)\,\mathcal N^a{}_{\dot b}(u)=\mathbf P_{\dot b}(u+\frac{ik}2)$, and therefore
\begin{equation}\label{eq:UN}
 \mathcal M(u)=U(u)\,\mathcal N(u)=\mathcal N(u)\,\dot U\big(u+\tfrac{ik}2\big) .
\end{equation}
The last expression is \eqref{eq:Mdef} with $u$ replaced by $u+i$, and it is therefore analytic below the line. Hence $\mathcal M$ has period $i$, with cuts only to the right of $B$ and to the left of $-B-\frac{ik}2$ and their copies. Repeating the same argument in the dotted wing we obtain $\dot{\mathcal M}$ and $\dot{\mathcal N}$, with the gluing line from $-B$ to $B-\frac{ik}2$.

\paragraph{Going around the branch point $u=B$.}
We continue $\mathbf P^a$ from above through its cut and around $u=B$, where $\mathcal N$ is regular. By \eqref{eq:Mdef} we reach $(\mathbf P^{\dot b})^{\bar\gamma}(u+\frac{ik}2)$, while the gluing back to the undotted wing holds for $(\mathbf P^{\dot b})^{\gamma}(u-\frac{ik}2)$. The periodicity \eqref{eq:Pper} relates the two, and after two turns
\begin{equation}\label{eq:Wflux}
 (\mathbf P^a)^{2\gamma}=W^a{}_b\,\mathbf P^b ,\qquad\qquad
 W(u)=(-1)^{2M_{\dot1}}\,\mathcal N(u)\,\dot{\mathcal N}\big(u-\tfrac{ik}2\big) .
\end{equation}
The matrix $W$ is regular at $u=B$ and has unit determinant.
Assuming that $\mathbf P^a$ and $(\mathbf P^a)^{2\gamma}$ have
the same finite nonzero limit at $u=B$, \eqref{eq:Wflux} gives
\begin{equation}
 W^a{}_b(B)\,\mathbf P^b(B)=\mathbf P^a(B) ,
 \qquad\text{hence}\qquad \mathrm{tr}\,W(B)=2 .
\end{equation}

\paragraph{The trace is constant.}
We now show that the trace of the product
$\mathcal M(u)\,\dot{\mathcal M}(u-\tfrac{ik}2)$ is independent of $u$.
Both matrices have a cut along $[B,\infty)$. To go from the upper
to the lower edge of this cut, we continue around $u=B$ as in
\eqref{eq:Wflux}. Applying the same continuation to \eqref{eq:UN},
we obtain
\begin{equation}\label{eq:UNgamma}
 U^\gamma(u)\,\mathcal N(u)
 =\mathcal N(u)\,\dot U^{\bar\gamma}\big(u+\tfrac{ik}2\big)
 =\mathcal N(u)\,\dot U^\gamma\big(u-\tfrac{ik}2\big),
\end{equation}
where in the second equality we used \eqref{eq:Pper}, since
the two signs cancel in $\mathbf P^{\dot a}\mathbf P_{\dot b}$.

For $u>B$, the values of the two matrices on either side of
the cut are
\begin{equation}
\begin{aligned}
 \mathcal M(u+i0)&=U\,\mathcal N ,&
 \dot{\mathcal M}\big(u-\tfrac{ik}2+i0\big)
 &=\dot U^\gamma\,\dot{\mathcal N} ,\\
 \mathcal M(u-i0)&=U^\gamma\,\mathcal N ,&
 \dot{\mathcal M}\big(u-\tfrac{ik}2-i0\big)
 &=\dot{\mathcal N}\,U ,
\end{aligned}
\end{equation}
where the undotted matrices are evaluated at $u$ and the dotted
ones at $u-\tfrac{ik}2$. Multiplying the two matrices and using
\eqref{eq:UNgamma} and \eqref{eq:Wflux}, we find
\begin{equation}\label{eq:WT}
 \mathcal M(u)\,\dot{\mathcal M}\big(u-\tfrac{ik}2\big)
 =(-1)^{2M_{\dot1}}
 \begin{cases}
 U\,U^\gamma\,W & \text{above the cut,}\\[2pt]
 U^\gamma\,W\,U & \text{below the cut.}
 \end{cases}
\end{equation}
By cyclicity, the trace has no discontinuity across the right cut.
For integer $k$, the $i$-periodicity of $\dot{\mathcal M}$ gives
$\dot{\mathcal M}(u-\tfrac{ik}2)=\dot{\mathcal M}(u+\tfrac{ik}2)$.
The same argument with the wings exchanged then shows that the
trace has no discontinuity across the left cut either.
Since the $\mathbf P$-functions have finite limits at the branch
points, the trace is bounded there. It is therefore an entire
function of period $i$.

At $u=B$, the matrices $U$, $U^\gamma$ and $W$ all leave
$\mathbf P^a(B)$ invariant. Their product has unit determinant
and an eigenvalue equal to one, so its trace is two.
The trace of \eqref{eq:WT} is thus $2(-1)^{2M_{\dot1}}$
at $u=B$ and, exchanging the wings, $2(-1)^{2M_1}$
at $u=-B-\tfrac{ik}2$.

Let us now evaluate the trace at infinity. Substituting
\eqref{eq:Mdef} for both matrices and shifting $u$ by $\tfrac i2$,
we obtain
\begin{equation}\label{eq:tracelarge}
\begin{aligned}
 &\mathrm{tr}\Big[\mathcal M\big(u+\tfrac i2\big)\,
 \dot{\mathcal M}\big(u+\tfrac i2-\tfrac{ik}2\big)\Big]\\
 &\qquad=G_i{}^{\dot j}\,
 Q^\uparrow_{\dot a|\dot j}\big(u+\tfrac{ik}2\big)\,
 Q^{\downarrow\,\dot a|\dot l}\big(u-\tfrac{ik}2\big)\,
 G_{\dot l}{}^m\,Q^\uparrow_{a|m}(u)\,
 Q^{\downarrow\,a|i}(u) .
\end{aligned}
\end{equation}
We assume that $Q^\downarrow$ and $Q^\uparrow$ have the same
asymptotic expansion \eqref{eq:Qlarge} to all orders.
For $\mathrm{Re}\,u\to+\infty$, the undotted functions then give
$\delta_m^i$. For the dotted functions, the two arguments
$u\pm\tfrac{ik}2$ correspond to the same $\dot x>0$
by \eqref{eq:zhukovsky}, but with $\arg(-\dot x)=\pm\pi$,
respectively. The powers of $-\dot x$ in the asymptotics thus
give a relative phase,
\begin{equation}\label{eq:middle}
 Q^\uparrow_{\dot a|\dot j}\big(u+\tfrac{ik}2\big)\,
 Q^{\downarrow\,\dot a|\dot l}\big(u-\tfrac{ik}2\big)
 \to(-1)^{2M_{\dot1}}\,e^{2\pi i\hat M_{\dot j}}\,
 \delta_{\dot j}^{\dot l} .
\end{equation}
For $\mathrm{Re}\,u\to-\infty$ the roles of the two wings are
exchanged. In this case $\arg x=\mp\pi$ at $u\pm\tfrac{ik}2$,
respectively, due to the opposite sign of the logarithm in
\eqref{eq:zhukovsky}.

\paragraph{The gluing matrices and the spin.}
Being entire, periodic and bounded for $\mathrm{Re}\,u\to\pm\infty$, the trace is constant. Its values at the two branch points agree only if $(-1)^{2M_1}=(-1)^{2M_{\dot1}}$, and those at infinity give
\begin{equation}\label{eq:trG}
 G_i{}^{\dot j}\,e^{2\pi i\hat M_{\dot j}}\,G_{\dot j}{}^i=2 ,\qquad\qquad
 G_{\dot i}{}^j\,e^{-2\pi i\hat M_j}\,G_j{}^{\dot i}=2 .
\end{equation}
As $G$ and $\dot G$ are off-diagonal, the two matrix products in \eqref{eq:trG} are diagonal. They have unit determinant by \eqref{eq:powers} and trace two, so both are the identity. The first one is \eqref{eq:GGdot}. The product $G_1{}^{\dot2}\,G_{\dot2}{}^1$ appears in both, which requires
\begin{equation}\label{eq:spinproducts}
 G_1{}^{\dot2}\,G_{\dot2}{}^1=e^{-2\pi i\hat M_{\dot2}}=e^{2\pi i\hat M_1} .
\end{equation}
The energy $\Delta$ cancels in the combination $\hat M_1+\hat M_{\dot2}$, which must be an integer, and thus we find
\begin{equation}\label{eq:spinquant}
 S-\tfrac12(\hat B+\check B)\in\mathbb Z .
\end{equation}
Together with $(-1)^{2M_1}=(-1)^{2M_{\dot1}}$ this means that $S-J$ is an integer. Since by assumption $J$ is an integer, this implies the quantisation of the spin $S$.

\section{The role of the periodicity condition}\label{app:r}

Here we show that the periodicity \eqref{eq:Pper} is independent of the other conditions on the curve. Without it the function $r$ would not have to be rational in $x$.

Let $F(x)$ be a function without zeros and poles, which is finite and nonzero at $x=0$, $x=\infty$ and at the branch points, and whose only cuts are on the intervals $x<-\frac1\xi$ and $0<x<\xi$. We set $f=F(x)$ on the undotted wing and $f=F(1/\dot x)$ on the dotted
one, and transform
\begin{equation}\label{eq:Fsym}
 \mathbf{P}_a\to\frac{\mathbf{P}_a}f ,\quad \mathbf{P}^a\to f\,\mathbf{P}^a ,\quad
 \mathbf{Q}_i\to f\,\mathbf{Q}_i ,\quad \mathbf{Q}^i\to\frac{\mathbf{Q}^i}f ,\quad r\to\frac r{f^2} ,
\end{equation}
and similarly for the dotted functions. The QQ-relations \eqref{eq:QQ} hold with the same $Q_{a|i}$. The two intervals are not in the images of $x$ and $1/\dot x$, see figure~\ref{fig:xtilde}. Therefore the $\mathbf{P}$-functions still have one cut, are bounded at the branch
points and have the same powers at large $u$. By \eqref{eq:xcheck} the two sides of each gluing condition are multiplied by the same function, so the matrices $G$ do not change. All conditions of section~\ref{sec:QSC} except \eqref{eq:Pper} are satisfied, with the same charges.
An example is
\begin{equation}\label{eq:Fexample}
 F(x)=\exp\int_0^\xi\frac{\rho(y)}{y-x}\,dy ,
\end{equation}
with any smooth $\rho$ which vanishes at both ends. The values of $F$ above and below the interval $0<x<\xi$ differ by the factor $e^{2\pi i\rho(x)}$, so that $r$ is no longer rational.

The condition \eqref{eq:Pper} removes this freedom. For the undotted wing it excludes a jump of $F$ on $x<-\frac1\xi$, and for the dotted wing on $0<x<\xi$. What remains is a constant $F$ and, if we allow a zero or a pole at $x=0$ and
$x=\infty$, $F=x^\Lambda$ with integer $\Lambda$. This is the $\Lambda$-symmetry of the pure R-R curve~\cite{EGS}, which shifts $\hat B$ by $2\Lambda$ and $\check B$ by $-2\Lambda$.

\section{Improvements of the numerical algorithm}\label{app:numerics}

The algorithm of section~\ref{sec:numerics} gives a few digits of $\Delta$ with little effort. In this appendix we describe what we changed to obtain up to 50 digits at large $h$. In appendix~\ref{app:smallh} we present the method
which we use at small $h$, down to $h=10^{-10}$. The equations are the same, and so are the assumptions on $G$ and on the auxiliary roots.

\subsection{High precision at finite and large coupling}

\paragraph{Orthonormal basis.}
The functions \eqref{eq:basis} are nearly linearly dependent, and their coefficients become very large, of order $10^9$ already at $D=10$. We therefore orthonormalise them on the nodes with
respect to the product $\langle f,g\rangle=\frac1N\sum_n\mathrm{Re}\,f(u_n)\overline{g(u_n)}$. In the new basis the coefficients are of order one or smaller. The transformation itself loses about $2.5$ digits per unit
of $D$. This is the main reason why we need multiprecision arithmetic, with about $9.6$ bits per unit of $D$. The transformation depends only on $D$ and on the nodes in the variable $v$, so we compute it once for all $h$ and $k$.

\paragraph{Mixed precision.}
Only the transformation needs the full precision. At points far from the gluing line we sum the functions $\Sigma$ as power series in $v$ with fewer digits. Near it, for $|x|<1.2\,\xi$, we tabulate the orthonormal functions at
full precision and use them afterwards with fewer digits. These tables depend on $h$ and $k$ only through $h/k$.

\paragraph{Analytic Jacobian.}
The Gauss--Newton method needs the derivatives of \eqref{eq:cost} with respect to all unknowns. Instead of finite differences we use the linear structure of the recursion \eqref{eq:Qstep}. One
pass up and one pass down the steps give the derivatives with respect to all coefficients at a node. At large $D$ the smallest singular values of the Jacobian fall below the resolution of
double precision, and we use $128$ to $192$ bits for it. When the convergence is fast we keep the factorised Jacobian for several iterations.

\paragraph{Starting points.}
We begin with a solution for pure R-R flux and increase $k$, passing through non-integer values only to obtain starting points, see appendix~\ref{app:nonint}. At fixed $k$, or at fixed $h/k$, we then extrapolate from the solutions already found.

\paragraph{Error estimate.}
The least-squares fit can absorb smooth errors, so the value of \eqref{eq:cost} at the minimum is not a measure of the accuracy. We evaluate the gluing condition at points between the nodes, with a separate
code path at full precision. From solutions with two values of $D$ we find that the error of $\Delta$ is larger than this violation by a factor of about $10^{2.9+0.5(h-2)}$ for $h\geq2$, and we include
this factor in our error estimates.

\paragraph{Results.}
With $D$ up to $77$ we computed $\Delta$ at $232$ points with $k=1,\dots,8$ and $2\le h\le10$ to about $20$ digits. On the lines $h/k=\frac12,\frac14,\frac7{32}$ we have $187$ points with $43$ to $53$ digits, for
which $D$ is up to $258$. At this precision one point takes between $5$ and $40$ minutes on $8$ threads. These data are for the state $S=J=2$. For the five other states in table~\ref{tab:states} we have $272$ points on the lines $h/k=\frac12$ and $\frac14$ with $h$ up to $14$, all with $D=159$. The gluing condition is violated by at most $5\cdot10^{-36}$ between the nodes. We did not
measure the relation between this violation and the error of $\Delta$ again for these states.

\subsection{Small coupling}\label{app:smallh}

At small $h$ we use a different method, with other unknowns and a separate code. Here we explain why this is necessary and how the method works.

\paragraph{Why the circle fails.}
The method of section~\ref{sec:numerics} requires that the points $u+in$ lie outside the circle $|v|=1$, where the expansion of $\mathbf{P}_a$ converges. For $k=5,\dots,9$ this is violated below $h/k\simeq0.08$, for example at $h\simeq0.38$ for
$k=5$. In addition, the branch points of $\mathbf{Q}_i^{\downarrow}$ at $u=B-in$ approach the gluing line, and for $k=5$ the one with $n=2$ reaches it at $h\simeq0.302$. The convergence in $D$ becomes slow already before this. For $k=5$ we could
go to somewhat smaller $h$ by deforming the circle, but at $h\simeq0.27$ this method also stops converging.

The origin of the problem is that for $h\to0$ the branch points $x=\xi\simeq\frac{k}{2\pi h}$ and $x=-\frac1\xi$ move far apart. The functions then vary on the scale of $\log x$, and a single expansion cannot describe them.

\begin{figure}[t]
\centering
\begin{tikzpicture}[x=1.18cm,y=3.6cm,>=stealth,
  node pt/.style={circle,fill=orange,draw=black,line width=.2pt,inner sep=1.3pt},
  step pt/.style={circle,fill=black,inner sep=1.2pt}]
 \fill[yellow!20] (-5.2,0) rectangle (5.6,1);
 \draw[longright] (-5.2,0)--(5.6,0); \draw[longleft] (-5.2,1)--(5.6,1); \draw[gray!50] (-5.2,0)--(-5.2,1) (5.6,0)--(5.6,1);
 \draw[glueline,line width=1pt] plot coordinates {(2.771,0.000) (2.767,0.028) (2.756,0.056) (2.736,0.084) (2.709,0.112) (2.672,0.140) (2.626,0.168) (2.570,0.196) (2.503,0.224) (2.422,0.252) (2.327,0.280) (2.212,0.308) (2.075,0.336) (1.909,0.364) (1.701,0.392) (1.434,0.420) (1.319,0.430) (1.239,0.436) (1.154,0.443) (1.061,0.449) (0.962,0.455) (0.853,0.461) (0.736,0.468) (0.609,0.474) (0.473,0.480) (0.327,0.487) (0.175,0.493) (0.019,0.499) (-0.138,0.506) (-0.292,0.512) (-0.439,0.518) (-0.578,0.524) (-0.707,0.531) (-0.826,0.537) (-0.937,0.543) (-1.039,0.550) (-1.133,0.556) (-1.220,0.562) (-1.301,0.569) (-1.376,0.575) (-1.446,0.581) (-1.512,0.587) (-1.574,0.594) (-1.632,0.600) (-1.796,0.620) (-1.922,0.638) (-2.032,0.656) (-2.129,0.674) (-2.214,0.692) (-2.290,0.710) (-2.358,0.729) (-2.418,0.747) (-2.472,0.765) (-2.520,0.783) (-2.563,0.801) (-2.602,0.819) (-2.635,0.837) (-2.665,0.855) (-2.691,0.873) (-2.712,0.891) (-2.731,0.910) (-2.745,0.928) (-2.757,0.946) (-2.765,0.964) (-2.770,0.982) (-2.771,1.000)};
 \fill (2.771,0) circle (1.8pt) (-2.771,1) circle (1.8pt); \node[below] at (2.771,-.02) {\scriptsize $x=\xi$}; \node[above] at (-2.771,1.02) {\scriptsize $x=-\frac1\xi$};
 \node[left] at (-5.25,0) {\scriptsize $\arg x=0$}; \node[left] at (-5.25,1) {\scriptsize $\arg x=\pi$};
 \draw[->,gray] (-1.2,-.17)--(1.2,-.17) node[midway,below,black] {\scriptsize $\log|x|$};
 \draw[thin,gray] (1,1)--(1.1,.648)--(1.38,.253) (3.789,.117)--(4.137,.231)--(4.409,.286); \draw[thin,gray,densely dashed] (1.38,.253)--(3.789,.117);
 \foreach \p in {{(1,1)},{(1.1,.648)},{(1.38,.253)},{(3.789,.117)},{(4.137,.231)},{(4.409,.286)}} {\node[step pt] at \p {};}
 \node[above] at (1,1.02) {\scriptsize $u$}; \node[right] at (1.1,.67) {\scriptsize $u+i$}; \node[right] at (1.36,.31) {\scriptsize $u+2i$}; \node[below right] at (3.72,.11) {\scriptsize $u+3i$};
 \draw[thin,gray] (.332,.486)--(.462,.078); \node[node pt] at (.332,.486) {}; \node[circle,draw=orange!80!black,fill=white,line width=.8pt,inner sep=1.3pt] at (.462,.078) {}; \node[left] at (.3,.53) {\scriptsize $u'$}; \node[left] at (.44,.09) {\scriptsize $u'+i$};
 \node at (4.45,.72) {\scriptsize undotted wing}; \node at (-3.9,.35) {\scriptsize dotted wing};
\end{tikzpicture}
\caption{The upper half of the $x$-plane in the variable $\log x$, computed for $k=5$ and $h=0.05$. The two edges are the two parts of the long cut, in the colours of figure~\ref{fig:xcuts}. The dotted line is the circle $|v|=1$.
Black dots: for a point $u$ on the long cut all the points $u+in$ lie in the strip, where the dispersion relation \eqref{eq:dispersionW} can be used. Orange: for a node $u'$ on the circle the point $u'+i$ is on the wrong side of the
circle, where the expansion in $v$ does not converge.}
\label{fig:strip}
\end{figure}
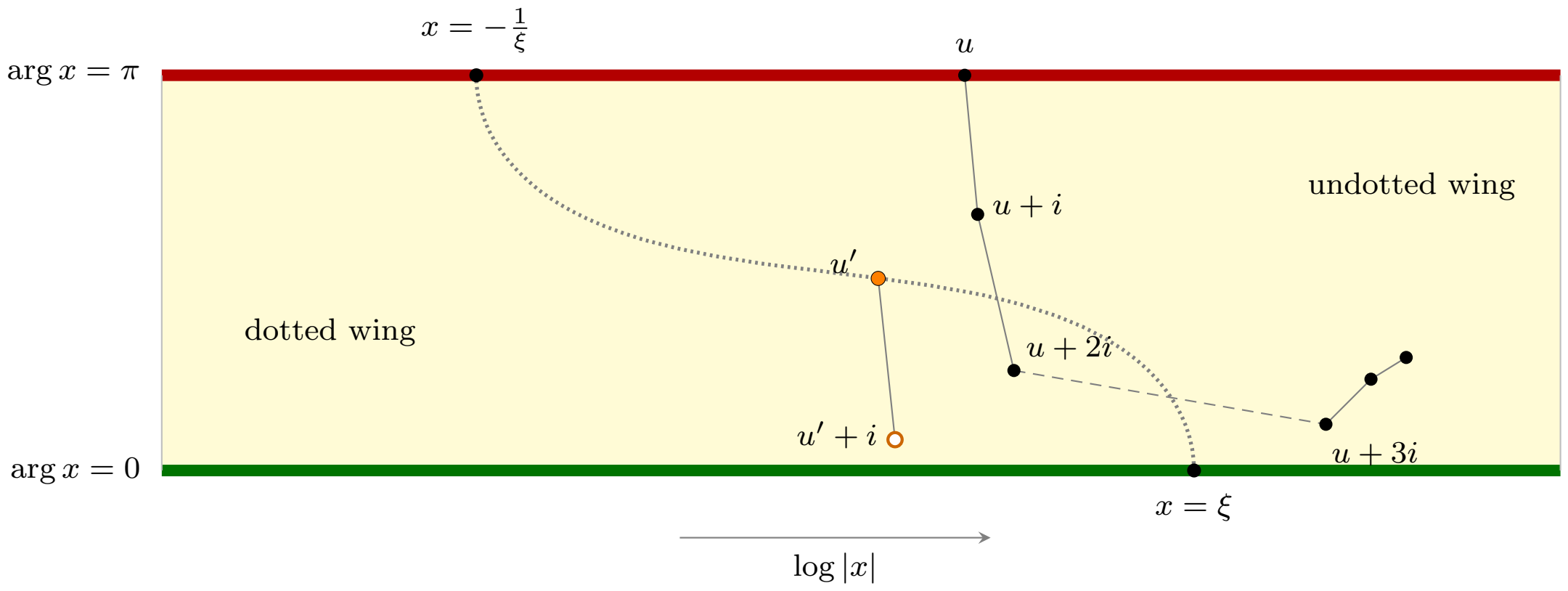

\paragraph{Unknowns on the long cut.}
Instead of the gluing line we use the long cut. By \eqref{eq:Qcheck} the functions $\check{\mathbf{Q}}_i$ are analytic in the whole upper half of the $x$-plane, for any $h$. They are therefore determined by their values on the real axis,
which is the image of the long cut. We separate the powers at large $x$ and write
\begin{equation}\label{eq:Wdef}
 \check{\mathbf{Q}}_1\propto x^{\Delta/2}\,\Phi_1(x) ,\qquad\qquad \check{\mathbf{Q}}_2\propto x^{-\Delta/2}\,\Phi_2(x) .
\end{equation}
For $S=J=2$, $K=0$ the asymptotics of $\mathbf{Q}_i$ at $x\to\infty$ and of $\mathbf{Q}_{\dot i}$ at $\dot x=\frac1x\to\infty$ imply that $\Phi_1$ vanishes at $x=\infty$ and at $x=0$, and that $\Phi_2$ goes to a constant at both points. We normalise $\Phi_i$ such that they are
real at $x\to\infty$, with $\Phi_2=1$ there. The unknowns are $\mathrm{Im}\,\Phi_i$ on the real axis and $\Delta$, and in the upper half-plane we have the dispersion relation
\begin{equation}\label{eq:dispersionW}
 \Phi_i(x)=\Phi_i^{(0)}+\frac1\pi\int_{-\infty}^{\infty}\frac{\mathrm{Im}\,\Phi_i(y)}{y-x}\,dy ,\qquad \Phi_1^{(0)}=0 ,\qquad \Phi_2^{(0)}=1 .
\end{equation}
Both gluing conditions are now built in. The undotted functions are obtained near $x=\infty$ and the dotted ones near $x=0$ from the same $\Phi_i$. Moreover, all the points $u+in$ which we need are in the upper half of the $x$-plane, as figure~\ref{fig:strip} shows. There we can use \eqref{eq:dispersionW} for any $h$.

\paragraph{Equations.}
What remains to be imposed is that the $\mathbf{P}$-functions have the correct cuts. For given $\Phi_i$ we find $Q_{a|i}$ as in section~\ref{sec:numerics}. We start from the expansion \eqref{eq:Qlarge} at large $u$, whose coefficients now follow from the moments of $\mathrm{Im}\,\Phi_i$, and go
down in steps of $i$ with the QQ-relation $Q_{a|i}^-=Q_{a|j}^+(\delta_i^j-\mathbf{Q}^j\mathbf{Q}_i)$, which contains only the $\mathbf{Q}$-functions. Then we compute $\mathbf{P}_a=Q_{a|i}^{\pm}\mathbf{Q}^i$ on the real axis. For $x>\xi$ and
$x<-\frac1\xi$ the functions $\mathbf{P}_a$ must satisfy
\begin{equation}\label{eq:realP}
 \bar{\mathbf{P}}_a=(-1)^{a+1}\mathbf{P}_a ,
\end{equation}
because the values above and below the real axis are complex conjugate to each other up to the sign, and $\mathbf{P}_a$ has no jump there. For $x>\xi$ this is the defining sheet, and for $x<-\frac1\xi$ it is the periodicity \eqref{eq:Pper}. The dotted wing gives the same condition for $-\frac1\xi<x<\xi$, after $x\to-1/x$.

This form of the equation is useful near the branch points, where only a few steps of the recursion are needed. Far from them $Q_{a|i}$ becomes very large, and a direct evaluation loses precision. There we write \eqref{eq:realP} as a relation between the $\mathbf{Q}$-functions,
\begin{equation}\label{eq:Omega}
 \mathbf{Q}^i=\Omega^i{}_j\,\bar{\mathbf{Q}}^j ,\qquad\qquad \Omega^i{}_j(u)=\sum_a(-1)^{a+1}\,Q^{a|i}(u+\tfrac i2)\,\bar Q_{a|j}(\bar u+\tfrac i2) .
\end{equation}
Here $\bar{\mathbf{Q}}^j$ is the complex conjugate of $\mathbf{Q}^j$ on the long cut, and $\bar Q_{a|j}(u)=\overline{Q_{a|j}(\bar u)}$ as before. On the right part of the cut $\bar u=u$, while on the left part, where
$x<0$, we have $\bar u=u+ik$. The matrix $\Omega$ relates the solutions which are analytic in the upper and in the lower half-plane. On each part of the cut it is an $i$-periodic function of $u$, and it has a finite limit at
$\mathrm{Re}\,u\to\pm\infty$. Hence it is a Fourier series,
\begin{equation}\label{eq:fourier}
 \Omega(u)=\Omega_0+\sum_{n\ge1}\Omega_n\,e^{\mp2\pi nu} ,\qquad\qquad
 \Omega_0=\begin{cases}\mathrm{diag}(-1,1) ,& x>\xi ,\\[2pt] \mathrm{diag}(-e^{-i\pi\Delta},e^{i\pi\Delta}) ,& x<-\frac1\xi ,\end{cases}
\end{equation}
where the upper sign is for $x>\xi$, and $\Omega_0$ follows from the powers of $\mathbf{Q}_i$ with $\mathbf{Q}_1$ real and $\mathbf{Q}_2$ imaginary at $x\to+\infty$. We compute the other coefficients on a short vertical line next to each branch point,
and then know $\Omega$ everywhere further out. Equation~\eqref{eq:fourier} also shows that at large $|\mathrm{Re}\,u|$ on these two intervals $\mathrm{Im}\,\Phi_i$ decreases like $e^{-2\pi|\mathrm{Re}\,u|}$, up to powers of $x$. We calculate it there from this formula
directly, and not as a difference of two numbers of order one.

When $B<0$ there are also points with $x<-\frac1\xi$ and $\mathrm{Re}\,u>B$. For them we first go up with the recursion, starting from $\mathbf{Q}^i_{(0)}=\mathbf{Q}^i$,
\begin{equation}\label{eq:Qm}
 \mathbf{Q}^i_{(m)}(u)=\big(\delta^i_j-\mathbf{Q}^i\mathbf{Q}_j\big)(u+im)\,\mathbf{Q}^j_{(m-1)}(u) ,\qquad\quad \mathbf{P}_a(u)=Q_{a|i}(u+im+\tfrac i2)\,\mathbf{Q}^i_{(m)}(u) .
\end{equation}
Since $\mathrm{Im}\,u=-\frac k2$, after about $\frac k2$ steps we are to the right of the branch point $u=B$, and \eqref{eq:realP} becomes
\begin{equation}\label{eq:Qmiddle}
 \mathbf{Q}^i_{(m)}=\Omega^i{}_j(u+im)\,\bar{\mathbf{Q}}^j_{(m')} ,\qquad\qquad m=\lfloor\tfrac k2\rfloor ,\qquad m'=k-1-m ,
\end{equation}
with the matrix $\Omega$ of the region $x>\xi$, continued by \eqref{eq:fourier}. 

This works in the same way for odd and even $k$, except for one point. The recursion has to pass the right part of the long cut, at $\mathrm{Im}\,u=0$. For odd $k$ the points $u+in$ have half-integer imaginary part and step over it. For even $k$ the point
$u+\frac{ik}2$ is on the cut, where $\check{\mathbf{Q}}_i$ has different values on the two edges, $x>\xi$ and $x<\xi$. Hence we also find two values of $\mathbf{P}_a$. We require that complex conjugation exchanges them,
\begin{equation}\label{eq:evenk}
 \bar{\mathbf{P}}_a\big|_{x>\xi}=(-1)^{a+1}\,\mathbf{P}_a\big|_{x<\xi} ,
\end{equation}
which replaces \eqref{eq:realP} at these points. In \eqref{eq:Qmiddle} this means that we take $x<\xi$ in the last step. We did not derive \eqref{eq:evenk}, but we test it below.

\paragraph{Discretisation.}
We divide the real axis into intervals in $\log|x|$, for $x>0$ and $x<0$, and describe $\mathrm{Im}\,\Phi_i$ in each of them by its values at Gauss--Legendre points. The intervals become shorter towards the branch points, in order to resolve the logarithms there. The region between the branch points has length
$2\log\xi\simeq2\log\frac{k}{2\pi h}$, and the functions are smooth in it. Its cost grows only logarithmically when $h$ decreases. In our most precise solutions we have between $3000$ and $4000$ unknowns, even at $h=10^{-10}$. The integral in \eqref{eq:dispersionW} becomes a matrix which does not
depend on the solution. When the point $x$ is close to an interval, we subtract the pole and integrate it analytically.

For even $k$ there is an additional difficulty. As we have seen, for a part of the negative real axis the recursion ends on the real axis of the $x$-plane, beyond the branch point. This introduces a square-root singularity on the negative axis when $B<0$. We
place additional short intervals around it.

\paragraph{Solving the equations.}
We solve the overdetermined system of equations with the Gauss--Newton method. In double precision this gives $\Delta$ with an error between $10^{-9}$ and $4\cdot10^{-7}$ in a few seconds. To go beyond this we evaluate the equations with $32$ digits. The Jacobian is still computed in double
precision and serves as a preconditioner for the iterative solution of the linear system. In this way we obtain $18$ or more digits.

The first starting point is a solution found with the method of section~\ref{sec:numerics}, which we evaluate on the real axis. This also selects the state. We then decrease $h$ in small steps of $\log h$, and extrapolate the values of $\mathrm{Im}\,\Phi_i$ from the previous solutions.

\paragraph{Tests.}
In the most precise solutions we have $k=5,\dots,9$, with $h$ down to $10^{-10}$ for $k=5$. Where we used two different discretisations, they agree to $18$ digits or more for $h<0.1$, for all these $k$. The two methods share the assumption that $G$ is constant and off-diagonal, but neither the unknowns nor the code. We compared
them at eleven points with $0.33\le h\le2.25$. They agree to $12$ digits or more at ten of them. At the last one, $k=5$ and $h=0.33$, the difference is $2\cdot10^{-9}$, which is the accuracy of the first method there. At smaller $h$ this independent check is not available.

The condition \eqref{eq:evenk} for even $k$ is used only for $B<0$, that is for $h<0.316$ at $k=6$ and $h<0.422$ at $k=8$, where we have no independent method. We therefore test it in a different way. For $B>0$ the equations are the same for odd and even $k$. We solved them for $k=6$
and $k=8$ on both sides of $B=0$ with $15$ or more digits, interpolated $\Delta$ for $B>0$ by a polynomial in $\log h$, and extrapolated it to $B<0$. If $\Delta(h)$ is analytic at $B=0$, it must agree there with the solutions. The difference is $3\cdot10^{-12}$ for $k=6$, $h=0.297$, and
$10^{-13}$ for $k=8$, $h=0.402$. It becomes larger further away from $B=0$, but decreases when we use more points. If we require instead that each of the two values of $\mathbf{P}_a$ satisfies \eqref{eq:realP}, we do not find a solution nearby.

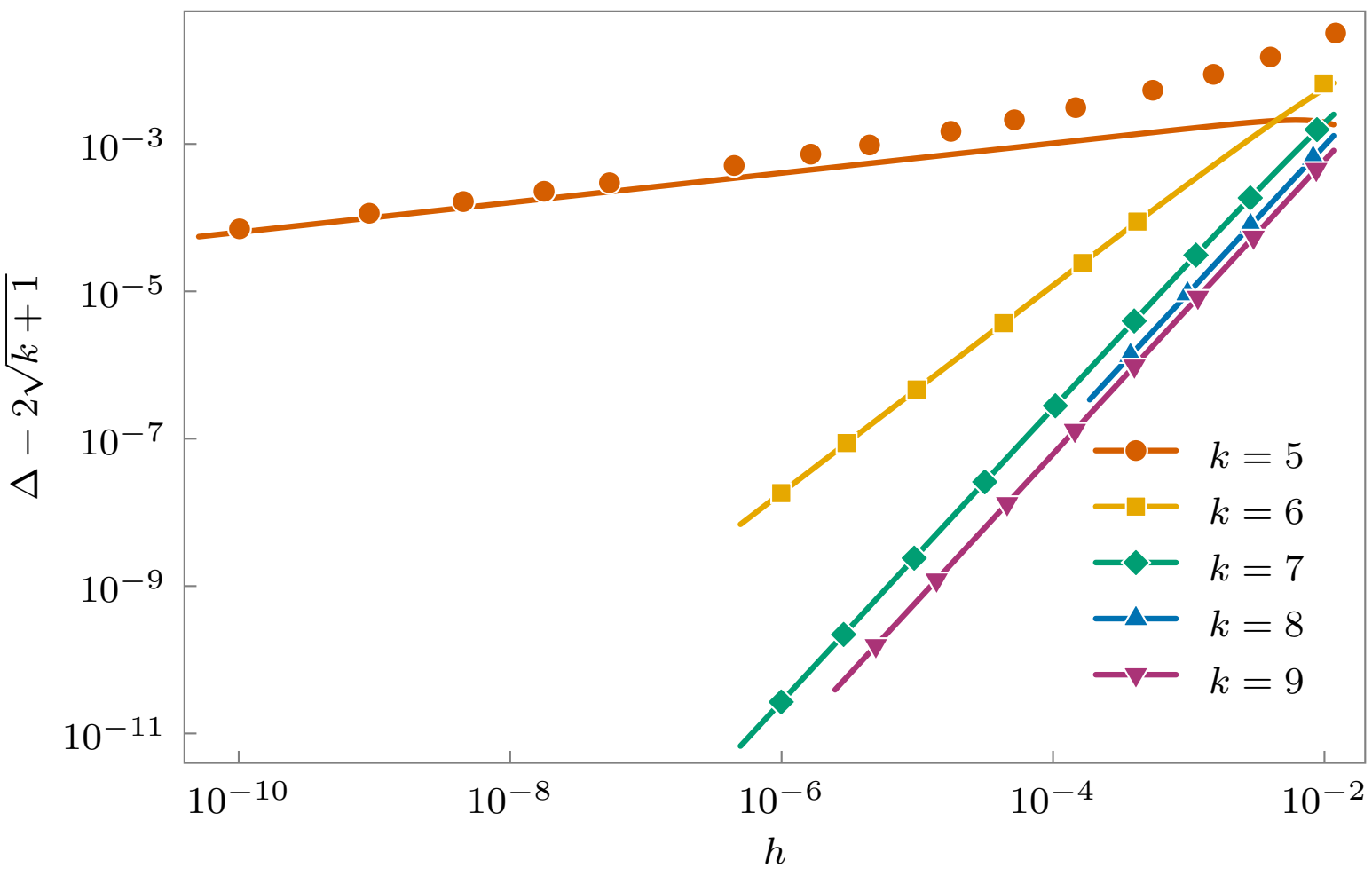
\begin{figure}[!htbp]
\centering
\begin{tikzpicture}[font=\scriptsize]
\node[inner sep=0,anchor=south west] at (0,0) {\includegraphics[width=8.8cm,height=5.6cm]{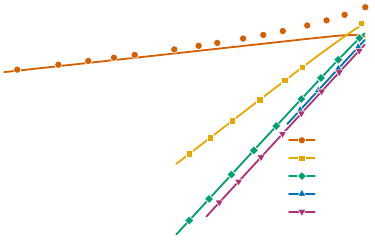}}; \draw[gray] (0,0) rectangle (8.8,5.6);
\foreach \v in {-10,-8,-6,-4,-2} {\draw[gray] ({8.8*(\v+10.4)/8.7},0)--++(0,.09); \node[below] at ({8.8*(\v+10.4)/8.7},0) {$10^{\v}$};}
\foreach \v in {-11,-9,-7,-5,-3} {\draw[gray] (0,{5.6*(\v+11.4)/10.2})--++(.09,0); \node[left] at (0,{5.6*(\v+11.4)/10.2}) {$10^{\v}$};}
\node at (4.4,-.65) {$h$}; \node[rotate=90] at (-1.2,2.8) {$\Delta-2\sqrt{k+1}$};
\node[right] at (7.5,2.30) {$k=5$}; \node[right] at (7.5,1.88) {$k=6$}; \node[right] at (7.5,1.46) {$k=7$}; \node[right] at (7.5,1.04) {$k=8$}; \node[right] at (7.5,0.62) {$k=9$};
\end{tikzpicture}
\caption{The energy of the state with $S=J=2$, $K=0$ near $h=0$. Points: numerical solutions of the curve. Lines: the sum of the corrections in \eqref{eq:twoterms} for non-integer $\sigma$, and $a_2h^2$ for $k=8$, with coefficients from table~\ref{tab:wzw}. Nothing is fitted.}
\label{fig:smallhE}
\end{figure}

\paragraph{Testing the small-$h$ expansion.}
For the $S=J=2$ P-state we compare the numerical shift $\Delta-2\sqrt{k+1}$ with \eqref{eq:twoterms} in table~\ref{tab:wzw} and figure~\ref{fig:smallhE}. At the smallest $h$ for each of $k=6,7,9$ the relative difference is less than $3\cdot10^{-6}$. For $k=5$ it is about $10\%$ at $h=10^{-10}$. The energy dependence of the exponent gives a logarithmic correction of order
$\frac{2k}{\sigma}\log\frac{k}{2\pi h}$ times the square of the leading shift. At this value of $h$ the estimate is about $13\%$ of the leading shift.

To test $C$ directly we measure the amplitudes of the two powers in the channel and extrapolate them to $h=0$. For $k=5$ we obtain $C=0.005910432208442941(4)$, in agreement with \eqref{eq:Cgen} in all quoted digits. The same procedure confirms $C$ to $15$ digits for $k=6,7$ and to $12$ digits for $k=9$.

\subsection{Fits for the leading Regge and pulsating states}\label{app:polefits}

To extrapolate $\Delta(0)$ in section~\ref{sec:poleresults}, we varied the number of points at the smallest $h$ from $8$ to $12$ for each state and each $k$. We fitted the constant term together with the two corrections displayed there. The bounds quoted for the relative differences from \eqref{eq:poleWZW} cover all five choices of fit range.

The extraction of $a_2$ in table~\ref{tab:polesmall} is more sensitive to higher orders. For example, for the leading Regge state at $k=7$ we fixed $\Delta(0)=\sqrt{29}$ and fitted $\Delta(h)-\sqrt{29}$ in powers of $h^2$ and $h^{2(7-\Delta(h))}$. Keeping the energy in the exponent accounts for logarithmic corrections. We varied both the number of terms and the upper end of the fit range, using high-precision solutions between $h=0.0005$ and $h=0.0301$.

At large $h$ we fitted $\Delta^2-4\sqrt\lambda$ for the leading Regge state at $k=1,3,5,7$ over $2\le h\le12$. We fixed the leading term $4\sqrt\lambda$, which we had used to identify the solution. We used terms $q^{2m}\lambda^{-n/2}$ with $0\le m\le\min(n+1,3)$. Since $q=k/\sqrt\lambda$, their order at fixed $k$ is $\lambda^{-(n+2m)/2}$. We varied the upper bound on $n+2m$ from $22$ to $24$. The four values of $k$ used in the fit allow us to distinguish at most four powers of $k^2$ at each order. We reserved the $k=9$ data for the comparison in section~\ref{sec:poleresults}.

For $\Xi$ we fitted $\Delta-2\lambda^{1/4}$ at $k=1,\dots,9$ to terms $q^j\lambda^{-n/4}$ with $0\le j\le n+1$ and $j$ of the same parity as $n+1$. We first left the coefficient of $q$ free and then fixed it to $-2$. In the second fit the coefficients of $\lambda^{-1/4}$ and $\lambda^{-1/2}$ in $\widehat\Delta$ are $f_0(q)/4$ and $f_1(q)/4$, respectively, by \eqref{eq:VSlarge}.

We weighted the squared residuals by the inverse squared errors of the numerical energies. The central values in table~\ref{tab:Xistrong} use $3\le h\le12$ and $n+2j\le11$. We repeated both fits with lower cutoffs $h=3$ and $3.5$ and with $n+2j$ bounded by $10$, $11$ or $12$. The quoted variations are upper bounds on the absolute shifts from the central values.

\section{Non-integer values of $k$}\label{app:nonint}

Here we explain in more detail what goes wrong for non-integer $k$, and why this is not visible at strong coupling. All results in this paper are for integer $k$.

\paragraph{What fails.}
We use the notation of appendix~\ref{app:GG} and define
\begin{equation}\label{eq:Tpm}
 T_\pm(u)=\mathcal M(u)\,\dot{\mathcal M}(u\mp\tfrac{ik}2) .
\end{equation}
$\mathcal M(u)$ has right cuts at $\mathrm{Im}\,u=n$ and left cuts at $\mathrm{Im}\,u=n-\frac k2$ with $n\in\mathbb Z$, and for $\dot{\mathcal M}(u)$ it is the opposite. Hence in $T_+$ only the right cuts of the two factors are at the same height, and in $T_-$ only the left ones. As in appendix~\ref{app:GG}, ${\rm tr}\,T_+$ therefore has no right cuts and ${\rm tr}\,T_-$ has no left cuts.
For integer $k$ we have $T_+=T_-$ because of the period of $\dot{\mathcal M}$. Then the trace has no cuts at all and is constant. For other $k$ each trace has cuts on one side.

\paragraph{The relation between $G$ and $\dot G$.}
The value of ${\rm tr}\,T_+$ at $u=B$ follows from the finite limit of the $\mathbf{P}$-functions, and its value at $\mathrm{Re}\,u\to+\infty$ from the gluing matrices. For $T_-$ the same holds at the other end. If the traces are not constant, we find instead of \eqref{eq:trG}
\begin{equation}\label{eq:GGR}
 \sum_{i,\dot j}G_i{}^{\dot j}\,e^{2\pi i\hat M_{\dot j}}\,G_{\dot j}{}^{i}=1+\det G\,\det\dot G+R_\pm ,
\end{equation}
where $R_+$ and $R_-$ are the changes of the two traces, up to the sign $\varepsilon$, and $\dot G$ is the matrix $G_{\dot i}{}^j$. The left-hand side is the same at both ends, since $G$ is off-diagonal and $S$ is an integer. With $G_1{}^{\dot2}e^{2\pi i\hat M_{\dot2}}G_{\dot2}{}^1=e^{i\delta_1}$ and
$G_2{}^{\dot1}e^{2\pi i\hat M_{\dot1}}G_{\dot1}{}^2=e^{i\delta_2}$ it becomes
\begin{equation}\label{eq:deltas}
 \big(1-e^{i\delta_1}\big)\big(1-e^{i\delta_2}\big)=-R_+=-R_- .
\end{equation}
For integer $k$ we have $R_\pm=0$, and with $\det G=1$ both phases vanish, which is \eqref{eq:GGdot}. For non-integer $k$ the two changes come from different cuts, and there is no reason for them to be equal. The cuts of ${\rm tr}\,T_+$ are at the distance $2B$ from the point $u=B$. As the trace is $i$-periodic, their effect there is of the order
\begin{equation}\label{eq:Rsize}
 R_\pm=O\big(e^{-4\pi B}\big) .
\end{equation}
This argument shows that the proof of \eqref{eq:GGdot} fails and that there is an additional condition $R_+=R_-$. It does not prove that solutions do not exist, and we tested this numerically.

\paragraph{Numerical test.}
We take the method of section~\ref{sec:numerics} with $\mathbf{P}$-functions which are finite at both branch points, that is we multiply the functions with $j=1$ in \eqref{eq:basis} by $1-v^2$. The nodes have to be dense near the branch points. Otherwise the error of the gluing is hidden between them. For $h=\frac12$, $k=1$ the error decreases
quickly with the size of the basis and is $5\cdot10^{-14}$ at $D=19$. For non-integer $k$ it does not decrease beyond
\begin{equation}\label{eq:floor}
 \text{relative error of the gluing}\ \simeq\ C\,e^{-4\pi B}\,|\sin\pi k| ,\qquad\qquad 3.5<C<5 ,
\end{equation}
which we checked for $D\le22$, $0.45\le k\le1.7$ and $0.5\le h\le0.55$. We found this form numerically. It has the exponent of \eqref{eq:Rsize} and vanishes at integer $k$. We also linearised the equations around the solution at $k=1$. They contain five more independent conditions than there are unknowns. All of them are satisfied at
$k=1$, but a small change of $k$ violates them. If we allow the $\mathbf{P}$-functions to diverge logarithmically at the branch points, three such conditions remain, and there is still no solution.

\paragraph{Strong coupling.}
For large $h$ at fixed $k/h$ the distance $2B$ grows linearly with $h$. For example, at $h=8$, $k=32$ we have $e^{-4\pi B}\sim10^{-83}$. The obstruction is smaller than any power of $\lambda^{-1/4}$ and far below our precision. In practice we can therefore solve the equations at non-integer $k$ and continue in $k$, although there is no exact solution. The expansion \eqref{eq:Dsq} does not distinguish integer
from non-integer $k$. As a check we solved the equations on the line $h/k=\frac14$ for $k=\frac{65}2$ and $\frac{67}2$ with $30$ digits. The interpolation of $\Delta$ from the $28$ nearest integer $k$ on this line reproduces both values up to $2\cdot10^{-22}$, which is the accuracy of the interpolation. These two points are not used anywhere else in this paper.

\clearpage
\section{Higher orders at strong coupling}\label{app:strong}

\subsection{The pure R-R input}
For $f_2$, ref.~\cite{ACNZ} used the pure R-R fit of~\cite{EGST},
\begin{equation}\label{eq:RRorder}
 \Delta\big|_{\lambda^{-3/4},\,q=0}=\frac{20J^2S^2-4J^4-21S^4+c_1J^2S+c_2S^2+c_3S^3}{32(2S)^{3/2}} ,
\end{equation}
with $c_1\simeq-16$, $c_2\simeq92-96\zeta_3$ and $c_3\simeq-2$. More precise data for seven states suggest
\begin{equation}\label{eq:RRcorrected}
 c_1=-16 ,\qquad c_2=-24 ,\qquad c_3=56-48\zeta_3 .
\end{equation}
For $S=2$ both sets give the same combination $c_2+2c_3$. The values \eqref{eq:RRcorrected} were derived very recently from the strong-coupling limit of the QSC in~\cite{Drukker:2026}.

\subsection{Reconstructing the coefficients for \texorpdfstring{$S=J=2$}{S=J=2}}
We fit \eqref{eq:Dsq} through $f_{13}$ separately on the three fixed-$q$ lines of appendix~\ref{app:numerics}. We reconstruct $f_4,\dots,f_7$ from products of zeta values with rational coefficients whose denominators are powers of two. The three lines determine the quadratics \eqref{eq:f345} in $q^2$. For the cubics we also use pure R-R data at $q=0$ and conjecture
\begin{align}
 f_6={}&-\frac{177}{32}+\frac{39}4\zeta_3-\frac{15}2\zeta_5-18\zeta_3^2+q^2\Big(\frac{155}{32}-\frac{363}4\zeta_3+\frac{1005}2\zeta_5+522\zeta_3^2\Big)\nonumber\\
 &+q^4\Big(\frac{1645}{32}+\frac{57}4\zeta_3-\frac{4725}2\zeta_5-1710\zeta_3^2\Big)\nonumber\\
 &+q^6\Big(\frac{105}{32}+\frac{507}4\zeta_3+\frac{4599}2\zeta_5+1350\zeta_3^2\Big)+18\,\zeta_7P_7'(q) ,\label{eq:f6}\\
 f_7={}&-\frac{151}{32}+\frac{27}4\zeta_3-\frac52\zeta_5+q^2\Big(-\frac{1265}{32}+\frac{315}4\zeta_3+\frac{615}2\zeta_5\Big)\nonumber\\
 &+q^4\Big(\frac{3355}{32}-\frac{2335}4\zeta_3-\frac{2695}2\zeta_5\Big)+q^6\Big(\frac{1045}{32}+\frac{2393}4\zeta_3+\frac{2373}2\zeta_5\Big) ,\label{eq:f7}
\end{align}
where $P_7'(q)=\frac1{16}(-35+945q^2-3465q^4+3003q^6)$. For $f_4,f_5$ the reconstruction uses at most ten of the $15$--$18$ available digits and reproduces the independent pure R-R values. For $f_6,f_7$ all eight polynomial coefficients agree with a free fit to $14$--$18$ digits. At nonzero $q$ the data do not uniquely fix the $\zeta_7$ term in $f_6$. We assume the pattern \eqref{eq:legendre} and test the sum at $q=1$ in section~\ref{sec:Plimits}.

On two lines excluded from the fits, $h/k=\frac38,\frac5{16}$, the $\lambda^{-7/4}$ and $\lambda^{-2}$ coefficients in $\Delta$ agree with \eqref{eq:f6} and \eqref{eq:f7} within $7\cdot10^{-8}$ and $4\cdot10^{-7}$, respectively. At $226$ other points outside the fit ($k=1,\dots,8$, $2\le h\le10$), the error in $\Delta$ through $f_7$ is at most $4\cdot10^{-5}$, or $8\cdot10^{-7}$ for $h\ge5$.

\subsection{Dependence on the charges}
For $S=2$ and any $J$ we find
\begin{align}
 f_4={}&\frac32\zeta_3+15\zeta_5+q^2\big(4J^2-39\zeta_3-210\zeta_5\big)+q^4\Big(2+\frac{115}2\zeta_3+315\zeta_5\Big) ,\label{eq:f4S2}\\
 f_5={}&J\bigg[-\frac{J^4}{64}-\frac{5J^2}{16}-\frac3{16}+3\zeta_3+q^2\Big(\frac{45J^2}{16}-\frac98-48\zeta_3\Big)+q^4\Big(\frac{117}{16}+65\zeta_3\Big)\bigg] ,\label{eq:f5S2}
\end{align}
and for $S=4$
\begin{equation}\label{eq:f45S4}
\begin{aligned}
 f_4={}&27-4J^2+45\zeta_3+120\zeta_5+q^2\big(38J^2-728-834\zeta_3-1680\zeta_5\big)\\
 &+q^4\big(1237+1165\zeta_3+2520\zeta_5\big) ,\\
 f_5={}&\sqrt2\,J\bigg[-\frac{J^4}{256}-\frac{5J^2}{16}+\frac98+\frac92\zeta_3+q^2\Big(\frac{49J^2}{16}-\frac{339}4-81\zeta_3\Big)+q^4\Big(\frac{1229}8+\frac{225}2\zeta_3\Big)\bigg] .
\end{aligned}
\end{equation}
For $S=2$ we fit $J=2,3$ and test $J=4$. The $\lambda^{-5/4}$ and $\lambda^{-3/2}$ coefficients in $\Delta$ agree within $2\cdot10^{-11}$ and $4\cdot10^{-9}$, respectively. For $S=4$ we use all data at $J=2,3$ on two lines, assuming the same powers of $J$ and $q^2$ as for $S=2$.

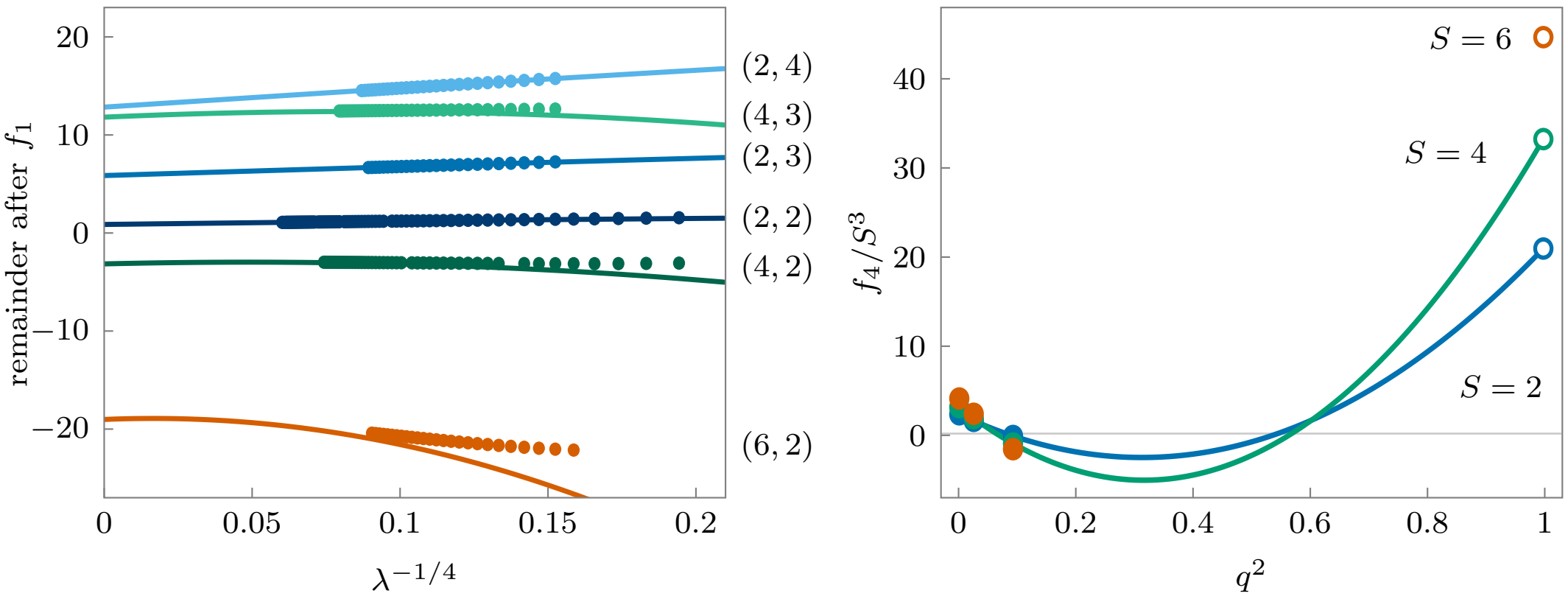
\begin{figure}[t]
\centering
\begin{tikzpicture}[font=\scriptsize,xscale=.9]
\begin{scope}
\node[inner sep=0,anchor=south west] at (0,0) {\includegraphics[width=5.58cm,height=4.4cm]{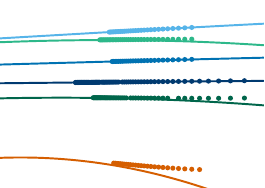}}; \draw[gray] (0,0) rectangle (6.2,4.4);
\foreach \v in {0,0.05,0.1,0.15,0.2} {\draw[gray] ({6.2*\v/.21},0)--++(0,.09); \node[below] at ({6.2*\v/.21},0) {$\v$};}
\foreach \v in {-20,-10,0,10,20} {\draw[gray] (0,{4.4*(\v+27)/50})--++(.09,0); \node[left] at (0,{4.4*(\v+27)/50}) {$\v$};}
\node at (3.1,-.7) {$\lambda^{-1/4}$}; \node[rotate=90] at (-.85,2.2) {remainder after $f_1$};
\foreach \y/\l in {3.86/{(2,4)},3.42/{(4,3)},3.05/{(2,3)},2.50/{(2,2)},2.06/{(4,2)},.46/{(6,2)}} {\node[right] at (6.2,\y) {$\l$};}
\end{scope}
\begin{scope}[xshift=8.35cm]
\node[inner sep=0,anchor=south west] at (0,0) {\includegraphics[width=5.58cm,height=4.4cm]{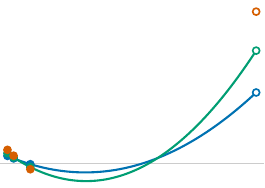}}; \draw[gray] (0,0) rectangle (6.2,4.4);
\foreach \v in {0,0.2,0.4,0.6,0.8,1} {\draw[gray] ({6.2*(\v+.03)/1.06},0)--++(0,.09); \node[below] at ({6.2*(\v+.03)/1.06},0) {$\v$};}
\foreach \v in {0,10,20,30,40} {\draw[gray] (0,{4.4*(\v+7)/55})--++(.09,0); \node[left] at (0,{4.4*(\v+7)/55}) {$\v$};}
\node at (3.1,-.7) {$q^2$}; \node[rotate=90] at (-.75,2.2) {$f_4/S^3$};
\node[left] at (5.85,4.13) {$S=6$}; \node[left] at (5.6,3.1) {$S=4$}; \node[left] at (6.15,1.0) {$S=2$};
\end{scope}
\end{tikzpicture}
\caption{Left: the remainder after subtracting the terms through $f_1$ in \eqref{eq:Dsq} at $h/k=\frac14$, normalised to approach $f_2$ as $\lambda\to\infty$. The curves include terms through $f_5$ for $S=2,4$ and $f_4$ for $S=6$. Right: $f_4/S^3$ for $J=2$. Filled circles show the numerical fits and open circles the values at $q=1$ from \eqref{eq:a2largek}. The curves from \eqref{eq:f345} and \eqref{eq:f45S4} were obtained independently of the open circles.}
\label{fig:strongstates}
\end{figure}

Figure~\ref{fig:strongstates} compares the strong-coupling expansion with the numerical energies of all six P-states at $h/k=\frac14$. The right panel illustrates the independent test of $f_4$ at $q=1$ described in section~\ref{sec:Plimits} for $J=2$.

\paragraph{General spin.}
At $q=1$, \eqref{eq:a2largek} gives the following pattern for even $S$ through $14$ at $J=2$ and for several states with larger $J$,
\begin{equation}\label{eq:fq1}
\begin{aligned}
 f_4(1)={}&\Big(\frac72S^2-6S+2\Big)J^2+6S^4-20S^3+\frac{37}2S^2-4S+\big(9S^3-12S^2-2S\big)\zeta_3+15S^3\zeta_5 ,\\
 f_5(1)={}&\frac J{\sqrt{2S}}\bigg[-\frac{J^4}{16S}+(3S-1)J^2+8S^3-16S^2+6S+\big(8S^2+4S\big)\zeta_3\bigg] .
\end{aligned}
\end{equation}
At the other end, $q=0$, the pure R-R data for $S=2,4,6$ give
\begin{equation}\label{eq:fq0}
\begin{aligned}
 f_4(0)={}&\Big(S-\frac{S^2}2\Big)J^2+\frac{31}{64}S^4-\frac{17}8S^3+\frac{41}{16}S^2-\frac S2+\Big(\frac98S^3-\frac32S^2-\frac34S\Big)\zeta_3+\frac{15}8S^3\zeta_5 ,\\
 f_5(0)={}&\frac J{\sqrt{2S}}\bigg[-\frac{J^4}{16S}-\frac{5S}{16}J^2+\frac{15}{64}S^3-\frac34S^2+\frac38S+\Big(\frac34S^2+\frac32S\Big)\zeta_3\bigg] .
\end{aligned}
\end{equation}
For $S=J=4$, excluded from this fit, the corresponding coefficients in $\Delta$ agree within $4\cdot10^{-6}$ and $5\cdot10^{-4}$. The classical folded string~\cite{ACNZ} gives numerically $\big(\frac{31}{64}-\frac{161}{16}q^2+\frac{997}{64}q^4\big)S^4$ in $f_4$, consistent with both endpoints.

Writing $g_n$ for the coefficient of $q^4$, we conjecture
\begin{equation}\label{eq:fgen}
 f_n=f_n(0)+\big[f_n(1)-f_n(0)\big]q^2-g_n\,q^2(1-q^2) ,\qquad n=4,5 .
\end{equation}
We assume that $g_4$ and $g_5/J$ are independent of $J$ and contain the same powers of $S$ as at the endpoints. We fix the classical $S^4$ term and use \eqref{eq:legendre} for the $\zeta_5$ term. The $S=2,4$ results then leave two coefficients in $g_4$ (rational and proportional to $\zeta_3$) and one rational coefficient in $g_5$. We infer all three from a single state, $S=6$, $J=2$,
\begin{equation}\label{eq:g45}
\begin{aligned}
 g_4={}&\frac{997}{64}S^4-\frac{453}8S^3+\frac{923}{16}S^2-\frac{25}2S+\Big(\frac{225}8S^3-\frac{75}2S^2-\frac{35}4S\Big)\zeta_3+\frac{315}8S^3\zeta_5 ,\\
 g_5={}&\frac J{\sqrt{2S}}\bigg[\frac{1247}{64}S^3-\frac{175}4S^2+\frac{135}8S+\Big(\frac{95}4S^2+\frac{35}2S\Big)\zeta_3\bigg] .
\end{aligned}
\end{equation}
For this state the fit gives $g_4=24395.6815(2)$ and, fixing $g_4=24395.68144$ from \eqref{eq:g45}, $g_5=2245.2285(2)$ compared with $2245.2284$. A fit excluding $q=1$ gives $f_4(1)=9628.7$, compared with $9628.731$ from \eqref{eq:fq1}. Data at $S=8$ would test the spin dependence.

Two patterns emerge without further assumptions. In $f_4$ the $S^3\zeta_3$, $S^2\zeta_3$ and rational $S$ terms share the factor $1-18q^2+25q^4$. The lowest powers of $S$ multiplying $\zeta_3$ involve $P_4$,
\begin{equation}\label{eq:legendre4}
 f_4\ni-2S\,\zeta_3\,P_4(q) ,\qquad\qquad f_5\ni\frac{J}{\sqrt{2S}}\,4S\,\zeta_3\,P_4(q) .
\end{equation}

\bibliographystyle{JHEP}
\bibliography{ref}

\end{document}